\documentclass[a4paper,11pt]{article}
\usepackage{jheppub}
\usepackage{amsmath}
\usepackage[T1]{fontenc}
\usepackage{bm}
\usepackage{braket}
\usepackage{booktabs}
\usepackage[frozencache=true, cachedir=./]{minted}  
\usepackage[colorinlistoftodos]{todonotes}
\usepackage[utf8]{inputenc}
\usepackage{slashed}
\graphicspath{{figures/}}
\usepackage{amsmath,amssymb}
\usepackage{axodraw2}
\usepackage{graphicx}
\usepackage{float}
\usepackage{soul}
\usepackage[export]{adjustbox}
\usepackage[utf8]{inputenc}
\usepackage{slashed}
\usepackage{tikz}
\usetikzlibrary{arrows,shapes}
\usepackage{subfig}
\usepackage[utf8]{inputenc}
\DeclareUnicodeCharacter{0394}{\ensuremath{\Delta}}
\title{Construction and integration of two-loop local subtraction counterterms for $q\bar{q}\to \gamma^*\gamma^*$}

\author[a]{John M. Campbell,}
\emailAdd{johnmc@fnal.gov}

\author[b]{R. Keith Ellis,}
\emailAdd{keith.ellis@durham.ac.uk}

\author[c]{and Rayan Haindl,}
\emailAdd{haindlr@phys.ethz.ch}

\affiliation[a]{Fermilab, PO Box 500, Batavia IL 60510-5011, USA}
\affiliation[b]{Institute for Particle Physics Phenomenology, Durham University, Durham, DH1 3LE, UK}
\affiliation[c]{Institute for Theoretical Physics, ETH Zurich, 8093 Zürich, Switzerland}

\preprint{FERMILAB-PUB-26-0818-T, IPPP/26/85}
\abstract{We present an analysis of the process, $q\bar{q}\to \gamma^*\gamma^*$ in QCD perturbation
  theory at one- and two-loop order using the local subtraction method. 
  Following the method of Anastasiou and Sterman~\cite{Anastasiou:2022eym}, we provide explicit results
  for our implementation of the local counterterms in accompanying files. Thereafter we perform analytic
  integration of the local counterterms, providing explicit results and demonstrating that the divergent  
  parts are in accord with Catani's formula~\cite{Catani:1998bh}. Full numerical results are provided for the integral of the
  local counterterm. The complete two-loop result for this process would become available once numerical
  integration of the subtracted amplitude is performed.
}
\newcommand\SG{S_\Gamma}
\newcommand\SGsq{S^2_\Gamma}
\newcommand\TadP{\text{TadP}}
\newcommand{\Mf}[1]{\widetilde{M}^{(#1)}}
\newcommand{\Rir}{R_{\mathrm{IR}}}
\newcommand{\Ruv}{R_{\mathrm{UV}}}

\def\balls{A_{2}^2}
\def\NF{N_f}
\def\triangle{A_{4}}
\def\sunsetons{\frac{A_{3}}{s}}
\def\ssqcladder{s^2 A_{6}}
\def\cdr{{\scriptscriptstyle\rm C\!.D\!.R\!.}}

\def\mUV{M}

\def\ddk{[d^dk]}
\def\ddl{[d^dl]}
\def\Order{{\mathcal O}}

\newcommand{\nn}{\nonumber}

\newcommand{\cM}{{\cal M}}
\newcommand{\cF}{{\cal F}}
\newcommand\boldP{{\mathbf P}}
\newcommand\boldT{{\mathbf T}}

\def\beeq{\begin{eqnarray}}
\def\eeeq{\end{eqnarray}}
\def\SG{{S_\Gamma}}

\def\as{\alpha_s}
\def\ep{\epsilon}

\def\cM{{\cal M}}

\def\bom#1{{\mbox{\boldmath $#1$}}}
\def\beq{\begin{equation}}
\def\eeq{\end{equation}}
\def\beqn{\begin{eqnarray}}
\def\bqa{\begin{eqnarray}}
\def\eeqn{\end{eqnarray}}
\def\eqa{\end{eqnarray}}
\def\slsh{\rlap{$\;\hspace{-0.4em}\not$}}

\def\phase{e^{- i \lambda_{ij} \pi}}
\def\phasot{e^{- i \lambda_{12} \pi}}

\newcommand{\ra}{\rangle}
\def\RS{{\scriptscriptstyle\rm R\!.S\!.}}
\def\aone{\Gamma_1[M^{(1)}_{\rm fin}]}
\def\atwothree{\Gamma_{23}[M^{(1)}_{\rm fin}]}
\begin{document}
\maketitle
\newcommand{\feynmanbox}[2]{\begin{axopicture}(120,100)(0,0)
\Line(10,80)(60,80)  \Line(60,20)(10,20)  \Line[arrow](60,80)(60,20)  \Photon(60,80)(110,80){3}{5} \Photon(60,20)(110,20){3}{5} \Text(15,86)[b]{${p_1}\rightarrow$}
    \Text(15,10)[t]{${p_2}\rightarrow$}
    \Text(110,86)[b]{${q_1}\rightarrow$}
    \Text(110,10)[t]{${q_2}\rightarrow$}
#1
\Text(50,-10)[t]{#2}
  \end{axopicture}}
\newcommand{\feynmanboxu}[2]{\begin{axopicture}(120,100)(0,0)
\Line(10,80)(60,80)  \Line(60,20)(10,20)  \Line[arrow](60,80)(60,50)  \Line(60,50)(60,20)  \Photon(60,80)(110,80){3}{5} \Photon(60,20)(110,20){3}{5} \Text(15,86)[b]{${p_1}\rightarrow$}
    \Text(15,10)[t]{${p_2}\rightarrow$}
    \Text(110,86)[b]{${q_1}\rightarrow$}
    \Text(110,10)[t]{${q_2}\rightarrow$}
#1
\Text(50,-10)[t]{#2}
  \end{axopicture}}
\newcommand{\feynmanboxur}[2]{\begin{axopicture}(120,100)(0,0)
\Line[arrow](10,80)(60,80)  \Line(60,20)(10,20)  \Line(60,80)(60,50)  \Line(60,50)(60,20)  \Photon(60,80)(110,80){3}{5} \Photon(60,20)(110,20){3}{5} \Text(15,86)[b]{${p_1}\rightarrow$}
    \Text(15,10)[t]{${p_2}\rightarrow$}
    \Text(110,86)[b]{${q_1}\rightarrow$}
    \Text(110,10)[t]{${q_2}\rightarrow$}
#1
\Text(50,-10)[t]{#2}
  \end{axopicture}}
\newcommand{\feynmanboxd}[2]{\begin{axopicture}(120,100)(0,0)
\Line(10,80)(60,80)  \Line(60,20)(10,20)  \Line(60,80)(60,50)  \Line[arrow](60,50)(60,20)  \Photon(60,80)(110,80){3}{5} \Photon(60,20)(110,20){3}{5} \Text(15,86)[b]{${p_1}\rightarrow$}
    \Text(15,10)[t]{${p_2}\rightarrow$}
    \Text(110,86)[b]{${q_1}\rightarrow$}
    \Text(110,10)[t]{${q_2}\rightarrow$}
#1
\Text(50,-10)[t]{#2}
  \end{axopicture}}
\newcommand{\feynmanboxdl}[2]{\begin{axopicture}(120,100)(0,0)
\Line(10,80)(60,80)  \Line[arrow](60,20)(10,20)  \Line(60,80)(60,50)  \Line(60,50)(60,20)  \Photon(60,80)(110,80){3}{5} \Photon(60,20)(110,20){3}{5} \Text(15,86)[b]{${p_1}\rightarrow$}
    \Text(15,10)[t]{${p_2}\rightarrow$}
    \Text(110,86)[b]{${q_1}\rightarrow$}
    \Text(110,10)[t]{${q_2}\rightarrow$}
#1
\Text(50,-10)[t]{#2}
  \end{axopicture}}
 \newcommand{\ffbox}[2]{\begin{axopicture}(120,130)(0,0)
\Line(20,105)(87,73)
    \Line(87,57)(20,25)
    \CArc(95,65)(12,0,360)
    \Text(95,65)[c]{$\mathcal{H}$}
\Text(12,110){$p_1$}
    \Text(12,20){$-p_2$}
#1
\Text(50,-10)[t]{#2}
  \end{axopicture}}

\section{Introduction}
The expected precision of the high-luminosity LHC provides a challenge for perturbative QCD. It requires the
calculation of hard processes at a precision commensurate with the expected
experimental precision. Often this
means calculation at next-to-next-to leading order (NNLO), necessitating the calculation of virtual corrections at two loop
order. As is well known, the individual contributions to an NNLO QCD calculation involve massless gluons and effectively massless quarks
and contain soft, collinear and ultra-violet singularities which are regulated using dimensional regularization.

There have been great advances in analytic calculations of two loop diagrams, primarily using canonical
differential equations and generalized polylogarithms.
Despite this great progress it is still of interest to investigate whether results can be achieved
using a fully numerical method. 
One of the appeals of a numerical method is that typically the presence of massive particles
in amplitudes is not expected to be a significant complication, in sharp contrast to the
analytic case. Two loop diagrams have already been calculated numerically using sector decomposition
in Feynman parameter space.
A review of both analytic and numerical approaches is given in ref.~\cite{Heinrich:2020ybq}.      

In this paper we pursue a technique of local subtraction in momentum space, first pioneered by Soper~\cite{Soper:1998ye}
and eventually realized for one-loop cases of phenomenological interest by
Becker et al.~\cite{Becker:2010ng,Becker:2011vg}.
We will focus on the proposal of Anastasiou and Sterman~\cite{Anastasiou:2022eym}
for performing two-loop calculations in QCD and follow their
construction of the local counterterm in detail. Indeed the current paper
should be considered as a companion paper to ref.~\cite{Anastasiou:2022eym}.
Further explorations of this method for performing local subtraction in momentum space can be found in subsequent
works~\cite{Haindl:2022hcb,Haindl:2025jte,Anastasiou:2024xvk,Anastasiou:2025cvy,Anastasiou:2026jta,Venkata:2026hox}.
The basic idea of the local counterterm is that it provides a simpler expression to
perform the analytic integration over than the full amplitude since it is based on form-factor counterterms.
Performing the local subtraction in momentum space also offers the possibility that
the virtual counterterms can be combined with the real subtraction terms coming from the 
real diagrams in a natural way~\cite{Anastasiou:2026kpm}
(see also Ref.~\cite{Capatti:2020xjc}).
But even before that is achieved, comparison with known two-loop virtual amplitudes may be fruitful.
This paper is written in that spirit, although we have not yet achieved that comparison. After a numerical integration
of the locally finite amplitude, (constructed in ref.~\cite{Anastasiou:2022eym} and this paper), a full comparison
with the analytic results~\cite{Anastasiou:2014nha,Gehrmann:2015ora} will be possible.
Numerical integrations of similar or greater complexity have been achieved in
refs.~\cite{Capatti:2019ypt,Capatti:2019edf,Kermanschah:2021wbk,Kermanschah:2024utt,Kermanschah:2025wlo,Kermanschah:2026dzb,Kermanschah:2026ptv}.

For the construction of locally finite two-loop counterterms,
diagrams with masses may indeed be simpler than massless diagrams in this method due to the fact
that fewer infrared singular regions occur.
In comparison with sector decomposition, on the face
of it that method does not appear to easily allow immediate combination with
real diagrams, because it is normally performed by operating on loop
amplitudes expressed as functions of Feynman parameters.
However, in order to establish itself as a viable method, the local subtraction
method which we examine in this paper will have to calculate a
quantity which has not been calculated by another method.  At the time
of writing this threshold has not been achieved for a full physical
process in the published literature.  However it has been achieved for
the parts of physical processes containing fermion loops in
refs.~\cite{Kermanschah:2024utt,Kermanschah:2025wlo,Kermanschah:2026dzb,Kermanschah:2026ptv},

In this paper we review the construction of a locally finite counterterms for quark-antiquark annihilation
into a pair of massive photons, $q(p_1) +\bar{q}(p_2) \to \gamma^*(q_1)+\gamma^*(q_2)$.
This process is a close relative of vector boson pair production and the results presented here
provide the ingredients for constructing such amplitudes, following for instance the procedure of
Ref.~\cite{Gehrmann:2015ora}.
We describe the construction of a local counterterm for this
process.
Although we closely the Anastasiou-Sterman construction~\cite{Anastasiou:2022eym},
the method is sufficiently complex that
we feel that a detailed description of it will be a valuable
addition to the literature.
In particular, the detailed result of this construction is given as
procedures for the symbolic manipulation program Form~\cite{Vermaseren:2000nd,Davies:2026cci}, which accompany
the arXiv version of this paper. Thereafter we explicitly show that
the so-constructed local counterterms render the one- and two-loop
amplitudes finite in all the relevant limits
by evaluation at a specific, arbitrarily chosen, phase space point.
This is also performed using a Form program.
Finally we integrate the local-counterterms analytically over
the loop momenta, making all the dimensional regularization poles
manifest, and show that the resulting pole structure is in accord with
the Catani formula~\cite{Catani:1998bh}, as it must be.
We have not performed the numerical integration of the subtracted finite
amplitude. We note however that other authors have made significant
progress in performing these numerical
integrations~\cite{Capatti:2019ypt,Capatti:2019edf,Kermanschah:2021wbk,Kermanschah:2024utt,Kermanschah:2025wlo,Xu:2026pnn}.

\section{Tree level and local subtractions for one-loop diagrams}
In this section we shall provide the key formula for the construction
of the local one-loop counterterm for the production of two off-mass shell photons,
\beq \label{basicprocesss}
q(p_1)+\bar{q}(p_2)\to \gamma^*(q_1)+\gamma^*(q_2),\;\;\; p_1+p_2=q_1+q_2\, .
\eeq
For simplicity, we shall retain fermion loops when they occur as vacuum polarization insertions
on the gluon propagators, but ignore them elsewhere. The other fermion loop contributions,
where the two produced photons attach to the fermion loop, form a gauge-invariant subset and
have been considered in
refs.~\cite{Anastasiou:2020sdt,Kermanschah:2024utt,Kermanschah:2025wlo,Kermanschah:2026ptv}.

The details of construction of the local counterterm for this QCD process, Eq.~(\ref{basicprocesss}),
have been considered in ref.~\cite{Anastasiou:2022eym} 
and in addition in refs.~\cite{Anastasiou:2020sdt,Haindl:2022hcb} for the analogous QED process $e^+ + e^- \to n \gamma^*$.
The intent in this section is not to repeat the derivation in those papers, but merely to present
results. This will serve to establish notation and to present results for the one-loop case.
Because the procedure of ref.~\cite{Anastasiou:2022eym} is a nested subtraction scheme,
the one-loop results will play a role in the two-loop construction.
We follow closely the notation of \cite{Anastasiou:2020sdt,Anastasiou:2022eym}.
In our version of QCD, in which the photons do not attach to a fermion loop,
the amplitude for the two-photon production process can be expanded
in a perturbative series,
\beq
M =  e^2 Q_f^2 \Big[ M^{(0)} + g^2 M^{(1)} + g^4 M^{(2)} + \ldots \Big]\, ,
\label{eq:pertexp}
\eeq
where $M^{(1)}$ is the one-loop contribution and $M^{(2)}$ is the two-loop contribution.
Note that we have factored out an overall factor representing the coupling of the
photons to the quark, ($Q_f$ is the quark charge).
Beyond tree level these amplitudes are integrals over the loop momenta.
We define an abbreviation for the integration measure in $d$-dimensions
\beq
\ddk = (\mu)^{4-d}\frac{d^dk}{(2 \pi)^d} \equiv  (\mu^2)^{\ep}\frac{d^dk}{(2 \pi)^d},\;\;d=4-2\ep\, .
\eeq
In the following the integrated contributions are denoted by $M$, whereas the virtual amplitudes before integration are $\cM$,
\beqn
M^{(0)} &=& \cM^{(0)}(p_1,q_1)\, ,\nn \\
M^{(1)} &=& \int \ddk \; \cM^{(1)}(k)\, ,\nn \\
M^{(2)} &=& \int \ddk \;\int \ddl\;\cM^{(2)}(k,l)\, .
\eeqn
\subsection{Tree level amplitude}
We shall only consider
one ordering of the virtual photon emission, for tree amplitudes as well as one-loop and two-loop amplitudes.
The full amplitude can be reconstructed by
imposing Bose symmetry. The tree level amplitude then has the simple form,
\beq  \label{Tree_amp}
{\cM}^{(0)}(p_1, q_1) = -i \, \bar{v}(p_2) \gamma^\beta \, \frac{1}{(\slsh{p}_1-\slsh{q}_1)}\, \gamma^\alpha u(p_1)\, .
\eeq
The indices $\alpha,\beta$ will eventually be contracted with the polarization vectors of the photons with
momenta $q_1$ and $q_2$ respectively.
This expression, stripped of its external spinors, will also be useful in the following,
\beq \label{M0tilde}
\widetilde{\cM}^{(0)}(p_1, q_1) = -i \,\gamma^\beta \frac{1}{(\slsh{p}_1-\slsh{q}_1)} \gamma^\alpha \, .
\eeq
\subsection{One loop amplitude}
\begin{figure}
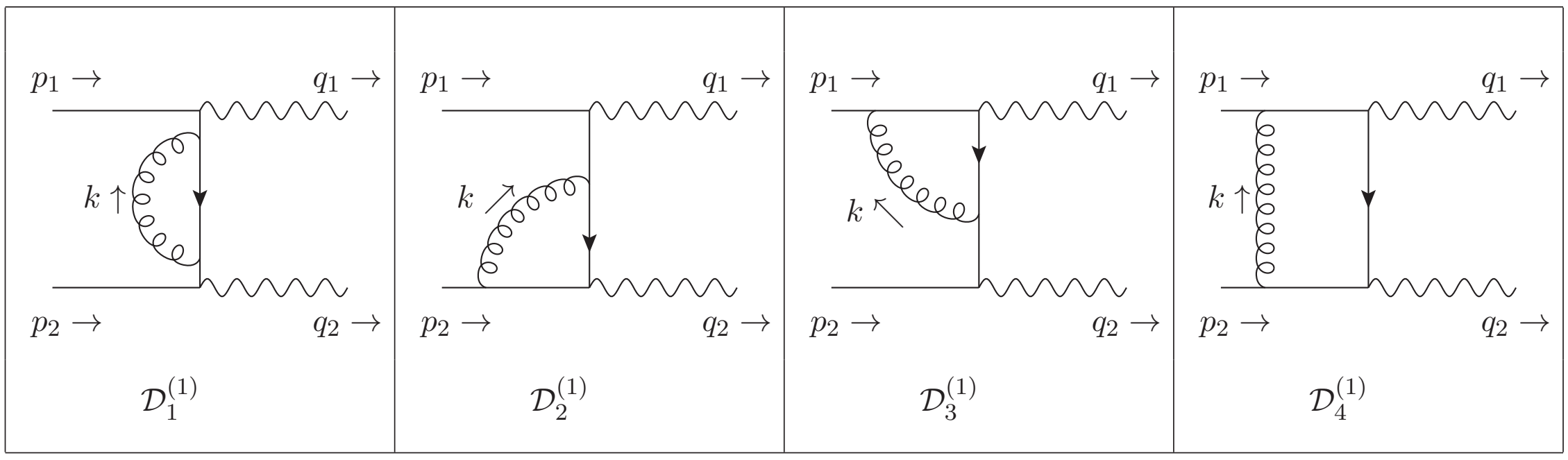

\centering
\scalebox{0.8}{\begin{tabular}{|c|c|c|c|}
\hline
& & & \\
\feynmanbox{
  \GluonArc(60,50)(20,90,270){3}{7}
  \Text(35,50)[r]{$k\uparrow$}
}{$\mathcal{D}_1^{(1)}$} 
&
\feynmanboxd{
  \GluonArc(60,20)(35,90,180){3}{7}
  \Text(35,50)[r]{$k\nearrow$}
}{$\mathcal{D}_2^{(1)}$} 
&
\feynmanboxu{
  \GluonArc(60,80)(35,180,270){3}{7}
  \Text(35,50)[rt]{$k\nwarrow$}
}{$\mathcal{D}_3^{(1)}$} 
&
\feynmanbox{
  \Gluon(25,20)(25,80){3}{8}
  \Text(20,50)[r]{$k\uparrow$}
}{$\mathcal{D}_4^{(1)}$} \\
& & & \\[1.5em]
\hline
\end{tabular}
}
\caption{One-loop diagrams for $q\overline{q}\rightarrow\gamma^*\gamma^*$}
\label{fig:table1}
\end{figure}

The one-loop amplitude integrand is given by the four diagrams shown in Fig.~\ref{fig:table1}.
 These diagrams are written down with a fixed momentum routing, as shown in the figure, with the
resulting amplitude given by,
\begin{equation}
  g^2 \cM^{(1)} (k)= \sum_{i=1}^4 {\cal D}_i^{\left( 1 \right)}\left( k \right) \, .
\end{equation}

The aim of this section is to construct a local counterterm for $\cM^{(1)}$ constructed with the following
sign convention,
\beqn
\cM^{(1)}&=&\cM^{(1)}_{\text{singular}}+ \cM^{(1)}_{\text{finite}} \, , \nn \\
\cM^{(1)}_{\text{finite}}&=& \cM^{(1)} + \Ruv\cM^{(1)} -\big(R_{\rm IR}\cM^{(1)}+\Ruv R_{\rm IR} \cM^{(1)}\big) \, .
\eeqn
$R_{\rm IR}\cM^{(1)}$ subtracts the infra-red behaviour of the full amplitude, and
$\Ruv\cM^{(1)},\Ruv R_{\rm IR} \cM^{(1)}$ remove the ultraviolet behaviour of $\cM^{(1)}$ and $R_{\rm IR} \cM^{(1)}$.
So the local IR counterterm is really a subtraction, whereas the UV counterterms are additive.
Hence we have that,
\beq
\cM^{(1)}_{\text{singular}} =-\Ruv\cM^{(1)} +R_{\rm IR}\cM^{(1)}+\Ruv R_{\rm IR} \cM^{(1)}\, .
\eeq
\subsubsection{One-loop IR counterterms}
The soft divergence is due to ${\cal D}_4^{(1)}$, the fourth diagram in Fig.~\ref{fig:table1}.
A suitable expression for the soft divergence of $\cM^{(1)}(k)$ is
\cite{Anastasiou:2020sdt,Anastasiou:2022eym},
\begin{equation}
R_{\rm soft}\, \cM^{(1)}(k) =
-i C_F g^{\mu \nu} \frac{\bar v(p_2)\, \gamma_\mu (\slsh{k}-\slsh{p}_2)\,
\widetilde{\cM}^{(0)}(p_1, q_1)\,
(\slsh{p}_1 + \slsh{k}) \gamma_\nu\, u(p_1)}
{k^2 (p_1+k)^2 (p_2-k)^2} \, ,
\label{RM1soft}
\end{equation}
where $\widetilde{\cM}^{(0)}(p_1, q_1)$ is given by Eq.~(\ref{M0tilde}) and the colour factor is $C_F=(N^2-1)/(2N),\, N=3$.
This expression can be generalized to combine both soft and collinear singularities.

\begin{figure}
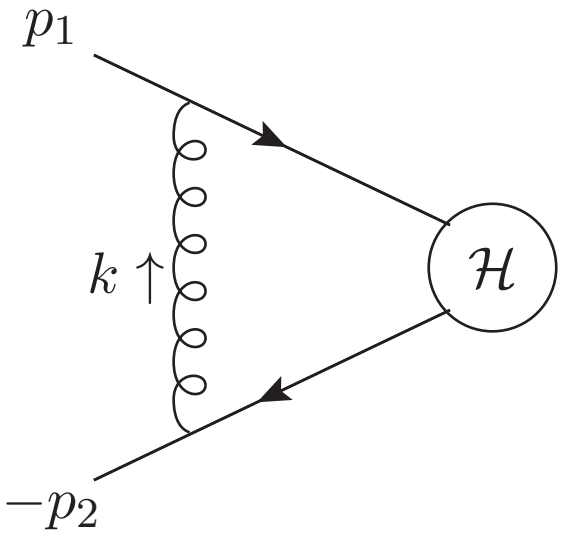

  \begin{center}
    \ffbox{
    \ArrowLine(20,105)(87,73)
    \Gluon(38,34)(38,96){3}{6}
   \ArrowLine(87,57)(20,25)
  \Text(26,63){$k\uparrow$}
}{} 
   \end{center}
  \caption{Form-factor style one-loop counterterm for IR singularities}
  \label{fig:formfac1}
\end{figure}

The collinear singularity for $k \parallel p_1$ is present only in diagrams ${\cal D}^{(1)}_3$ and ${\cal D}^{(4)}_4$.
In the limit $k \parallel p_1$ we can replace the numerator of the gluon propagator in these diagrams by,
\beq
g^{\mu\nu} \to  -\frac{2 k^\nu p_2^\mu}{(k-p_2)^2}\, .
\eeq
Thereafter, with this collinear approximation of the gluon propagator and
using standard Ward identity techniques we can express the sum of ${\cal D}^{(1)}_3$ and ${\cal D}^{(4)}_4$ by,
\beqn
{\cal D}^{(1)}_3+ {\cal D}^{(4)}_4 & \to & -i \frac{g^2 C_F}{k^2 (k+p_1)^2 (k-p_2)^2} 
  \bar{v}(p_2)\gamma^\mu (-\slsh{p}_2) \gamma^\beta \frac{-i}{\slsh{p}_1-\slsh{q}_2} \gamma^\alpha (\slsh{k}+\slsh{p}_1) \gamma_\mu u(p_1) \, \nn \\
&\equiv & -i g^2 C_F
  \frac{\bar{v}(p_2)\gamma^\mu (\slsh{k}-\slsh{p}_2) \boldP_1  \widetilde{\cM}^{(0)}(p_1,q_1)\boldP_1 (\slsh{k}+\slsh{p}_1) \gamma_\mu u(p_1)}
  {k^2 (k+p_1)^2 (k-p_2)^2} \, .
\eeqn
The projector $\boldP_1$ is,
\beq
\boldP_1 = \frac{\slsh{p}_1\slsh{p}_2}{2 p_1 \cdot p_2}\, ,\;\;\; \boldP_1^2=\boldP_1\, .
\eeq
It is easy to see that the insertion of the projectors $\boldP_1$ does not change the expressions in the soft
$k \to 0$ or $k \parallel p_1$ limits, acting as the identity operator on on-shell lines:
\begin{align}
R_{\rm IR}\, \cM^{(1)} &\equiv
\cF^{(1)} \Big[\boldP_1\, \widetilde{\cM}^{(0)}(p_1,q_1)\, \boldP_1 \Big]=\nn \\
&= i C_F
\frac{\bar v(p_2)\, \gamma_\nu (\slsh{p}_2-\slsh{k})\,
\boldP_1\, \widetilde{\cM}^{(0)}(p_1,q_1)\, \boldP_1 \,
(\slsh{p}_1+\slsh{k})\gamma^\nu\, u(p_1)}{k^2 (p_2-k)^2 (p_1+k)^2} \, ,
\label{RM1soft+collinear}
\end{align}
where we have renamed $R_{\rm IR}\, \cM^{(1)} \to \cF^{(1)}$ to emphasize the form-factor structure.
Fig.~\ref{fig:formfac1} gives a graphical representation of the one-loop IR counterterm. The limit $k \parallel -p_2$ follows in a similar way.
Without the insertion of the projectors, $\boldP_1$, QED gauge invariance for the virtual photons
would be broken. For a detailed discussion of the 2-loop case
see Appendix I.1 in ref.~\cite{Haindl:2022hcb}.

Now let us consider the integral over Eq.~(\ref{RM1soft+collinear}) where we replace
$\boldP_1\, \widetilde{\cM}^{(0)}(p_1,q_1)\, \boldP_1$ with an arbitrary ($k$-independent) gamma string denoted by $\boldT$.
The one-loop form-factor counterterm after integration is,
\beq
F^{(1)}[ \boldT ] =\int \, \ddk \, \cF^{(1)}(\boldT) 
= i C_F
\int \, \ddk \, \frac{\bar v(p_2)\,\gamma^\nu(\slsh k - \slsh p_2)\, \boldT \, (\slsh p_1+\slsh k)\gamma_\nu\, u(p_1)}
{k^2 (p_2-k)^2 (p_1+k)^2} \, .
\label{}
\eeq
As before calligraphic symbols denote integrands, whereas roman symbols denote the corresponding integrated quantities.
After performing the integration the result is,
\beqn \label{F1ofTintegrated}
F^{(1)} [\boldT ]&=& i C_F 
 \Big( \frac{2}{\ep} \Gamma_1[\boldT]
  -\frac{1}{4 (1-\ep)}\Gamma_2[\boldT]+\frac{\ep}{2 (1-\ep)}\Gamma_3[\boldT] \Big)\, A_2 \nn \\
  &=& C_F  \SG \left( \frac{\mu^2}{-s-i \varepsilon}\right)^{\ep} \frac{\Gamma(1+\ep)\Gamma(1-\ep)^3}{\Gamma(2-2\ep)} \nn \\
 &\times&\Big( -\frac{2}{\ep^2} \Gamma_1[\boldT]
  +\frac{1}{4 \ep (1-\ep)}\Gamma_2[\boldT]-\frac{1}{2 (1-\ep)}\Gamma_3[\boldT] \Big) \\
  &=& C_F  \SG \left(\frac{\mu^2}{-s-i \varepsilon}\right)^{\ep} \nn \\
  &\times & \Big(\Gamma_1[\boldT] \left(-\frac{2}{\ep^2}-\frac{4}{\ep}-8\right)
  +\frac{1}{4} \Gamma_2[\boldT] \left(\frac{1}{\ep}+3\right)
 -\frac{1}{2} \Gamma_3[\boldT]+\Order(\ep)\Big) \nn \, ,
  \eeqn
where $A_2$ is the one-loop integral
\beq \label{A2first}
A_{2} = \int \ddk \frac{1}{k^2 (k - p_1 - p_2)^2}
= i \SG \left(\frac{\mu^2}{-s-i \varepsilon}\right)^{\ep}
\frac{\Gamma(1+\ep)\Gamma(1-\ep)^3}{\Gamma(2-2\ep)} \frac{1}{\ep} \,,
\eeq
$s = (p_1 + p_2)^2$ and $\Gamma_i$ are the spinor strings,
\beqn \label{diracstrings1}
\Gamma_{1}[ \boldT ] &=& \bar{v}(p_2) \,  \boldT  \, u(p_1), \nn \\
\Gamma_{2}[ \boldT ] &=& \bar{v}(p_2) \, \gamma^\mu \gamma^\nu  \, \boldT \,  \gamma_\nu \gamma_\mu\, u(p_1), \nn \\
\Gamma_{3}[ \boldT ] &=& \frac{1}{s}\, \bar{v}(p_2) \, \slsh{p}_1 \gamma^\mu  \, \boldT \,  \gamma_\mu \slsh{p}_2 \, u(p_1) \,.
\eeqn
We have also introduced a one-loop normalization factor,
\beq
S_\Gamma = \frac{1}{16\pi^2} \, \frac{(4\pi)^\epsilon}{\Gamma(1-\epsilon)} \,.
\eeq

\subsection{Ultra-violet finiteness}
Having constructed a local IR-finite expression, we must now consider the ultra-violet limit.
\subsubsection{General procedure for creating UV counterterms}
\label{sec:uvfinite}
To construct the ultra-violet counterterms, we
proceed as in Refs.~\cite{Anastasiou:2020sdt,Anastasiou:2022eym}, Taylor expanding in the
ratios of external momenta to loop momenta and screening infrared
singularities by replacing massless propagators with massive ones. For
example, 
\begin{eqnarray}
R_{l,k \to \infty}: \quad  \frac{1}{(l+k+r)^2} &\to& - \Big[\frac{1}{(l+k)^2} + \frac{2 (l+k) \cdot
  r}{\left((l+k)^2\right)^2} + \ldots \Big] \nonumber \\
&\to &
-\Big[\frac{1}{(l+k)^2-\mUV^2} + \frac{2 (l+k) \cdot r}{\left((l+k)^2-\mUV^2\right)^2}\Big] 
\, .
\label{eq:uvlimit} 
\end{eqnarray}

The ultraviolet divergence of one loop amplitudes are removed as follows,
\begin{equation}
  \label{eq:Ampl1R}
\cM^{( 1 ),  {\rm R}} (k ) =\cM^{( 1)}(k) + R_{k \to \infty} \cM^{( 1)}(k),  
\end{equation}
so that $R_{k \to \infty}$ contains the limit specified in Eq.~\eqref{eq:uvlimit}
multiplied by a factor of $(-1)$.  A replacement of $\cM^{( 1 )} (k )$
by $\cM^{( 1 ),  {\rm R}} (k )$ thus represents that the amplitude has
been rendered UV-finite.
At two loops (as required in the next section), the ultraviolet divergence in $\cM^{(2)}$ is removed by 
\begin{eqnarray}
  \label{eq:Ampl2R}
\cM^{( 2 ),  {\rm R}} (k,l ) &=& \cM^{(2)}(k,l)
    + R_{k \to \infty} \cM^{(2)}(k,l)
    + R_{l \to \infty} \cM^{(2)}(k,l) \\[2mm]
&& +R_{k,l \to \infty }\left\{\cM^{(2)}(k,l)
    +R_{k \to \infty} \cM^{(2)}(k,l)
    + R_{l \to \infty} \cM^{(2)}(k,l)\right\} \nonumber \\
&\equiv& \left(  1 +  R_{UV}^{{\rm double}}+R_{UV}^{{\rm single}} \right)
 \cM^{(2)}(k,l) \,,
  \label{eq:Ampl2Rbis}
\end{eqnarray} 
where $R_{UV}^{{\rm double}} \equiv {\cal R}_{k,l\to \infty}$ and
$R_{UV}^{{\rm single}}$ collects the remaining terms in Eq.~\eqref{eq:Ampl2Rbis}.

\subsubsection{UV counterterm for one-loop diagrams}
\label{sec:uvfiniteoneloop}
Although the ultraviolet pole is unambiguous, different organization of
terms can lead to different finite pieces.  We describe a variety of
strategies here in order to illustrate the differences that may
arise.
\paragraph{Strategy 1:}
 We first display the strategy
followed at one-loop order in section~3.3 of ref.~\cite{Anastasiou:2020sdt} and chapter 8 of ref.~\cite{Haindl:2022hcb}.
We note that both these references are focussed on QED corrections.
The UV singular part of the one-loop diagrams can be removed by the operation,
\begin{equation}
\cM^{(1)}_{\mathrm{UV\text{-}finite}} = \cM^{(1)} + \Ruv \cM^{(1)} \,.
\end{equation}
After integration, ultra-violet divergences that occur in the vertex and self-energy diagrams are
related by the Ward identity. In this strategy we take care to establish that after integration
the local UV counterterms satisfy a similar relation.  
The vertex correction function for the emission of a virtual photon of momentum $q$
leads to the following local counterterm, $\Gamma^{\nu}_{\mathrm{UV}}(l)$,
\beq \label{GammaUVoneloop}
  e \Gamma^{\nu}(l) =
  -e C_F \frac{\gamma^\mu (\slsh{l}+\slsh{p}-\slsh{q})
  \gamma^\nu (\slsh{l}+\slsh{p}) \gamma_\mu}{(l+p-q)^2\, (l+p)^2 \, l^2}
\longrightarrow 
\Gamma^{\nu}_{\mathrm{UV}}(l)=  C_F \frac{\gamma^\mu \slsh{l}\, \gamma^\nu\, \slsh{l}\,\gamma_\mu}{(l^2-\mUV^2)^3} \, .
\eeq
Performing the integral over the virtual momentum $l$ we obtain
\begin{equation}
\int \ddl \,\Gamma^{\nu}_{\mathrm{UV}}(l) = -\widetilde{Z}_1^{(1)}\, (-i \gamma^\nu) \, ,
\label{eq:vertexstrat1}
\end{equation}
where 
\begin{equation}
\widetilde{Z}_1^{(1)} = C_F \SG \left(\frac{\mu^2}{\mUV^2}\right)^{\ep} (1-\ep)^2 \Gamma(\ep)\Gamma(1-\ep) \, .
\label{Z1tilde}
\end{equation}

The local counterterm for the self-energy $\Sigma_{\mathrm{UV}}(p,l)$ contains both linear and logarithmic divergences,
\beqn
\Sigma(p,l) &=& - C_F \frac{\gamma^\mu (\slsh{l}+\slsh{p}) \gamma_\mu}{l^2 \, (l+p)^2} \nn \\
& = & - C_F \left(\gamma^\mu (\slsh{l}+\slsh{p}) \gamma_\mu\right) \left(\frac{1}{l^4}-\frac{2 p\cdot l}{l^6} + {\rm UV~finite}\right) \nn \\
& = & - C_F \left(\frac{\gamma^\mu \slsh{l} \gamma_\mu}{l^4}-\frac{\gamma^\mu \slsh{l}(\slsh{l}\slsh{p}+\slsh{p}\slsh{l})\gamma_\mu}{l^6} + \frac{\gamma^\mu \slsh{p} \gamma_\mu}{l^4} + {\rm UV~finite}\right)\nn \\\
   &\longrightarrow  &
\Sigma_{\mathrm{UV}}(p,l) = C_F \Big[\frac{\gamma^\mu \slsh{l} \gamma_\mu}{(l^2-\mUV^2)^2}
      - \frac{\gamma^\mu \slsh{l}\, \slsh{p}\, \slsh{l} \gamma_\mu}{(l^2-\mUV^2)^3} \Big] \nn \\
  &=& C_F \Big[\frac{\gamma^\mu \slsh{l} \gamma_\mu}{(l^2-\mUV^2)^2} - p_\nu \Gamma^\nu_{\mathrm{UV}}(l) \Big]\, ,
\label{eq:se}
\eeqn
where we have systematically dropped pieces which  are not UV divergent. $\Gamma^\nu_{\mathrm{UV}}(l)$ is
the expression in Eq.~(\ref{GammaUVoneloop}).
Therefore integrating we get,
\beq
\int \ddl \,\Sigma_{\mathrm{UV}}(p,l)= \widetilde{Z}_1^{(1)} (-i \slsh{p}) \, .
\eeq
The integrated vertex correction and the self-energy cancel pair-wise. Independent of the number of produced photons,
there is always one more vertex than self-energy,
so the net integrated
contribution is given by the contribution of one vertex alone,
\beq \label{RuvM1bis}
\Ruv M^{(1)} = -\widetilde{Z}_1^{(1)} M^{(0)}\, .
\eeq

\paragraph{Strategy 2:}
A different strategy, leading to different finite terms, can be found in section~6 of ref.~\cite{Anastasiou:2022eym}.
In this reference the procedure for identifying counterterms in UV limits has
evolved in order to address 2-loop QCD rather than QED corrections.
The vertex correction function for the emission of a virtual photon of momentum $q$
leads to the following local counterterm, $\Gamma^{\nu}_{\mathrm{UV}}(l)$,
\beq \label{GammaUVoneloop2}
  e \Gamma^{\nu}(l) =
  -e C_F \frac{\gamma^\mu (\slsh{l}+\slsh{p}-\slsh{q})
  \gamma^\nu (\slsh{l}+\slsh{p}) \gamma_\mu}{(l+p-q)^2\, (l+p)^2 \, l^2}
\longrightarrow 
\Gamma^{\nu}_{\mathrm{UV}}(l)=  C_F \Big[\frac{2 l^\nu \gamma^\mu \, \slsh{l}\,\gamma_\mu}{(l^2-\mUV^2)^3}
  -\frac{\gamma^\mu \gamma^\nu \gamma_\mu}{(l^2-\mUV^2)^2}\Big]
\eeq
Performing the integral over the virtual momentum $l$ we obtain
\begin{equation}
\int \ddl \,\Gamma^{\nu}_{\mathrm{UV}}(l) = -\overline{Z}_1^{(1)}\, (-i \gamma^\nu) \, ,
\end{equation}
where 
\begin{equation}
\overline{Z}_1^{(1)} = C_F \SG \left(\frac{\mu^2}{\mUV^2}\right)^{\ep} (1-\ep) \Gamma(\ep)\Gamma(1-\ep) \, ,
\label{Z1tilde2}
\end{equation}
so that $\widetilde{Z}_1^{(1)} = (1-\ep) \overline{Z}_1^{(1)}$.
The local counterterm for the self-energy $\Sigma_{\mathrm{UV}}(p,l)$ contains both linear and logarithmic divergences,
\beqn
\Sigma(p,l) &=& - C_F \frac{\gamma^\mu (\slsh{l}+\slsh{p}) \gamma_\mu}{l^2 \, (l+p)^2} \nn \\
& = & - C_F \left(\gamma^\mu (\slsh{l}+\slsh{p}) \gamma_\mu\right) \left(\frac{1}{l^4}-\frac{2 p\cdot l}{l^6} + {\rm UV~finite}\right) \nn \\
& = & - C_F \left(\frac{(\gamma^\mu \slsh{l} \gamma_\mu)}{l^4}-\frac{2 l\cdot p\,\gamma^\mu \slsh{l} \gamma_\mu}{l^6} + \frac{\gamma^\mu \slsh{p} \gamma_\mu}{l^4} + {\rm UV~finite}\right)\nn \\
   &\longrightarrow  &
\Sigma_{\mathrm{UV}}(p,l) = C_F \Big[\frac{\gamma^\mu \slsh{l} \gamma_\mu}{(l^2-\mUV^2)^2}
  - \frac{2 l\cdot p\,\gamma^\mu \slsh{l} \gamma_\mu}{(l^2-\mUV^2)^3}+\frac{\gamma^\mu \slsh{p} \gamma_\mu}{(l^2-\mUV^2)^2}
  \Big] \nn \\
  &=& C_F \Big[\frac{\gamma^\mu \slsh{l} \gamma_\mu}{(l^2-\mUV^2)^2} - p_\nu \Gamma^\nu_{\mathrm{UV}}(l) \Big]\, ,
\label{eq:se2}
\eeqn
where $\Gamma^\nu_{\mathrm{UV}}(l)$ is given by the expression in Eq.~(\ref{GammaUVoneloop2}). Therefore also in this
case the Ward identity is satisfied. Following the same argument as before, the
net integrated contribution is,
\beq \label{RuvM1strat2}
\Ruv M^{(1)} = -\overline{Z}_1^{(1)} M^{(0)}\, .
\eeq
This strategy is also explicitly extended to the case of QCD by specifying
the form of the UV limit of the QCD vertex correction that involves
a triple gluon vertex, c.f. Eq. (6.12) of ref.~\cite{Anastasiou:2022eym}.
Although not relevant at one loop, it becomes important in the calculation
of the 2-loop corrections.
 
\paragraph{Strategy 3:}
In our treatment of the 2-loop diagrams, in view of the large number of diagrams involved, we did not follow a detailed
approach where divergences of graphs and 1-loop sub-graphs are identified at intermediate stages.
Instead, we used an automatic procedure where
the Taylor expansion of denominators is performed directly on the complete
diagrams, UV finite pieces are dropped and then denominators
are promoted by the replacement $l^2 \to l^2-M^2$.

Following this approach at the one-loop level, the derivation of the vertex
correction described above proceeds as in strategy 1, giving the result
in Eqs.(\ref{eq:vertexstrat1},\ref{Z1tilde}).  However the result for the UV limit of the self-energy
is given by the penultimate line of Eq.\eqref{eq:se2}
and therefore, as in strategy 2, upon integration we have,
\beq
\int \ddl \,\Sigma_{\mathrm{UV}}(p,l) =  \overline{Z}_1^{(1)} (-i \slsh{p})
 = \left( \frac{2}{d-2} \right) \widetilde{Z}_1^{(1)} (-i \slsh{p}) \,.
\eeq
For an amplitude with $n$ photons we can follow a similar argument as before and find,
\beqn
\Ruv M^{(1)}_{n-\text{photons}} &=& \left[ (n-1) \left( \frac{2}{d-2} \right) - n \right] \widetilde{Z}_1^{(1)} M^{(0)}_{n-\text{photons}}\, ,
\nn \\
&=& - \left( \frac{2}{d-2} \right) \left[ 1+ \frac{n}{2}(d-4) \right] \widetilde{Z}_1^{(1)} M^{(0)}_{n-\text{photons}}\, .
\eeqn
i.e. a result that coincides with the previous one for $d=4$ but contains additional terms beyond that.
In particular, for $n=2$ we have,
\beq
\Ruv M^{(1)} = - \left( \frac{2(d-3)}{d-2} \right) \widetilde{Z}_1^{(1)} M^{(0)}\, ,
\eeq
where $M^{(0)}$ is the
lowest order matrix element for the production of two photons.
With this procedure the Ward identity is not respected at the one-loop level
since we have,
\beqn
\Sigma_{\mathrm{UV}}(p,l) &=& C_F \Big[\frac{\gamma^\mu \slsh{l} \gamma_\mu}{(l^2-\mUV^2)^2}
  - \frac{\gamma^\mu \slsh{l} (\slsh{l}\slsh{p}+\slsh{p}\slsh{l})\,\gamma_\mu}{(l^2-\mUV^2)^3}+\frac{\gamma^\mu \slsh{p} \gamma_\mu}{(l^2-\mUV^2)^2}
  \Big] \nn \\
  &=& C_F \Big[\frac{\gamma^\mu \slsh{l} \gamma_\mu}{(l^2-\mUV^2)^2}
   - p_\nu \Gamma^\nu_{\mathrm{UV}}(l)
   -\frac{M^2 \gamma^\mu \slsh{p} \gamma_\mu}{(l^2-\mUV^2)^3}
  \Big]
\label{eq:brokenward}
\eeqn
where $\Gamma^\nu_{\mathrm{UV}}(l)$ is the one defined in strategy 1,
Eq.~\eqref{GammaUVoneloop}.  The Ward identity is broken by the final
term in Eq.~\eqref{eq:brokenward} that is UV-finite.

\paragraph{Choice of strategy:}
Since we choose not to identify subgraphs and instead operate on the
diagrams in an automated fashion, it is convenient to follow strategy 3.
Although the Ward identity is broken, we have found that
the counterterms are still sufficient to render the 
one- and two-loop amplitudes finite in all potentially-divergent limits,
as we have explicitly tested numerically for the process at hand (see section~\ref{sec:scaling}).

Despite this, we prefer to follow a strategy that respects the Ward
identity at one loop, for both QED and QCD.  Therefore our final choice of
strategy uses an automatic procedure as in strategy 3, with subsequent
manipulation of diagrams (again automated) to ensure that the one-loop
QED and QCD vertices are treated in a fashion that respects the Ward
identity, as in strategy 2.  This retains
a closer correspondence of our approach to that of the existing literature.
Given the inherent ambiguity in generating the UV counterterms, the only way to completely specify our procedure
is to identify the integrand itself.  We choose to do this by providing
it through the ancillary files submitted with this manuscript.

\subsubsection{UV counterterm for IR subtraction (form-factor piece)}
At one-loop the UV singular part of $\cF^{(1)}[\boldT]$ can be removed by adding,
\begin{equation}
\Ruv \cF^{(1)}\big[\boldT\big] =
i \,C_F \frac{\bar v(p_2)\,\gamma^\mu \slsh{l}\, \boldT \, \slsh{l}\, \gamma_\mu\, u(p_1)}{(l^2-\mUV^2)^3}\, .
\end{equation}
Upon integration this gives the result,
\beq \label{eq:UVF1}
\Ruv F^{(1)}\big[\boldT\big] =
i \,C_F \int \ddl
\frac{\bar v(p_2)\,\gamma^\mu \slsh l\, \boldT \, \slsh l\, \gamma_\mu\, u(p_1)}{(l^2-\mUV^2)^3} 
=  \widetilde{Z}_1^{(1)}\, \frac{\Gamma_2[\boldT]}{4 (1-\ep)^2} \, ,
\eeq
with $\widetilde{Z}_1^{(1)}$ from Eq.~(\ref{Z1tilde}).
\subsection{The full integrated one-loop singular part}
The full local counterterm at one loop is,
\begin{equation}
\begin{aligned}
\cM^{(1)}_{\mathrm{finite}} &= (1+\Ruv)\, \cM^{(1)}_{\mathrm{IR\text{-}finite}} \\
&= \cM^{(1)} + \Ruv \cM^{(1)} - \Rir \cM^{(1)} - \Ruv \Rir \cM^{(1)} \, ,
\end{aligned}
\end{equation}
\begin{equation}
\cM^{(1)}_{\mathrm{singular}}(l) = -\Ruv \cM^{(1)} + \cF^{(1)}[\boldT ] + \Ruv \cF^{(1)}[\boldT] \, ,
\label{singular}
\end{equation}
where for the physical two-photon case we replace $\boldT \to \boldP_1\Mf{0}\boldP_1$,
but for the moment we keep $\boldT$ arbitrary to make other substitutions below.  Collecting the
results in Eqs.~\eqref{F1ofTintegrated},~\eqref{eq:vertexstrat1} and~\eqref{eq:UVF1} we have,
for strategy 1 outlined above,
\beqn
M^{(1)}_{\mathrm{singular}} &=& C_F \SG 
\Bigg[\Gamma_1[\boldT] \left(-\frac{2}{\ep^2}-\frac{4}{\ep} -8\right)
  +\frac{1}{4}\Gamma_2[\boldT] (\frac{1}{\ep}+3)
   -\frac{1}{2}\Gamma_3[\boldT] \Bigg]
  \left(\frac{\mu^2}{-s-i\varepsilon}\right)^\ep \nn \\
&-&  \widetilde{Z}_1^{(1)} M^{(0)} + \widetilde{Z}_1^{(1)}\frac{1}{4 (1-\ep)^2}\Gamma_2[\boldT] \, ,
\eeqn
where the $\Gamma_i$ are defined in Eq.~(\ref{diracstrings}).
As a check we set $\boldT=\gamma^\beta$, so that
$\Gamma_2(\boldT) = 4(1-\ep)^2 \Gamma_1(\boldT)$ and $\Gamma_3(\boldT) = 2(1-\ep) \Gamma_1(\boldT)$.
Then we have,
\beqn
M^{(1)}_{\mathrm{singular}} &\to & C_F \SG \bar{v}(p_2) \gamma^\beta u(p_1)\left(\frac{\mu^2}{-s-i\varepsilon}\right)^\ep \nn\\
&\times& 
\Big[\left(-\frac{2}{\ep^2}-\frac{4}{\ep} -8\right)
  +(\frac{1}{\ep}+3) (1-\ep)^2 -(1-\ep) \Big] \nn \\
&=& C_F \SG \bar{v}(p_2) \gamma^\beta u(p_1)\left(\frac{\mu^2}{-s-i\varepsilon}\right)^\ep
 \Big[-\frac{2}{\ep^2}-\frac{3}{\ep} -8+\Order(\ep)\Big] \,,
\label{eq:1Lresult}
\eeqn
where the UV counterterms have cancelled between the diagrams and the form-factor.  This is a result
of the complete cancellation of integrands between the expression in
Eq.~\eqref{GammaUVoneloop} and the middle expression in Eq.~\eqref{eq:UVF1}, such that
$M^{(1)}_{\text{finite}}=0$ .
The result in Eq.~\eqref{eq:1Lresult} thus yields the complete and correct result
for the one-loop vertex function~\cite{Altarelli:1979ub}.
We see that following strategy 2 would lead to different UV counterterms and an incomplete cancellation,
resulting in an additional $\ep \widetilde{Z}_1^{(1)} = {\cal O}(\ep^0)$ contribution to Eq.~\eqref{eq:1Lresult}.
This would of course be compensated by the now non-zero value of $M^{(1)}_{\text{finite}}$ resulting
from the incomplete cancellation between the integrands in 
Eq.~\eqref{GammaUVoneloop2} and the middle expression in Eq.~\eqref{eq:UVF1}.

\section{Local subtractions for two-loop diagrams}
\subsection{Two-loop amplitude}
The construction of a locally finite integrand from the two-loop amplitude
is based entirely on Eq.~(7.3) of ref.~\cite{Anastasiou:2022eym},
\begin{eqnarray}
  \label{eq:Ampl2}
  g^4 {\cal M}^{\left( 2 \right)} \left(k,l \right)
  &=&
\sum_{i=1}^{4} {\overline{{\cal D}}}^{(2)}_{i}\left(k, l\right)                       
+  \sum_{i=5}^{46}
 {\cal D}_i^{\left(2\right)}\left(k, l \right)
  \nonumber  \\ && \hspace{-2cm}
  +\sum_{i=1}^{4} {\cal D}^{(2)}_{{\rm LP},i}\left(k, l\right)
 +  \frac{C_A}{2 C_F} \, \sum_{i=13}^{20}
  \left[
    {\cal D}_i^{\left( 2 \right)}\left(  k, l-k \right)
    -{\cal D}_i^{\left( 2 \right)}\left( k , l\right)
\right] \, .
\end{eqnarray}
The terms on the second line of Eq.~\eqref{eq:Ampl2} remove the
contribution of loop polarizations\footnote{
Loop polarizations, as explained in
Refs.~\cite{Anastasiou:2020sdt,Anastasiou:2022eym}, would otherwise spoil local
factorization.}.
It QCD it is necessary to add both loop-polarization counterterms
(${\cal D}^{(2)}_{{\rm LP},i}$) and additional contributions from the difference
of planar diagrams with different momentum flows~\cite{Anastasiou:2022eym}.
The net contribution of these diagrams is zero after integration but crucial
to ensure local factorization in collinear limits.

\begin{figure}[h!]
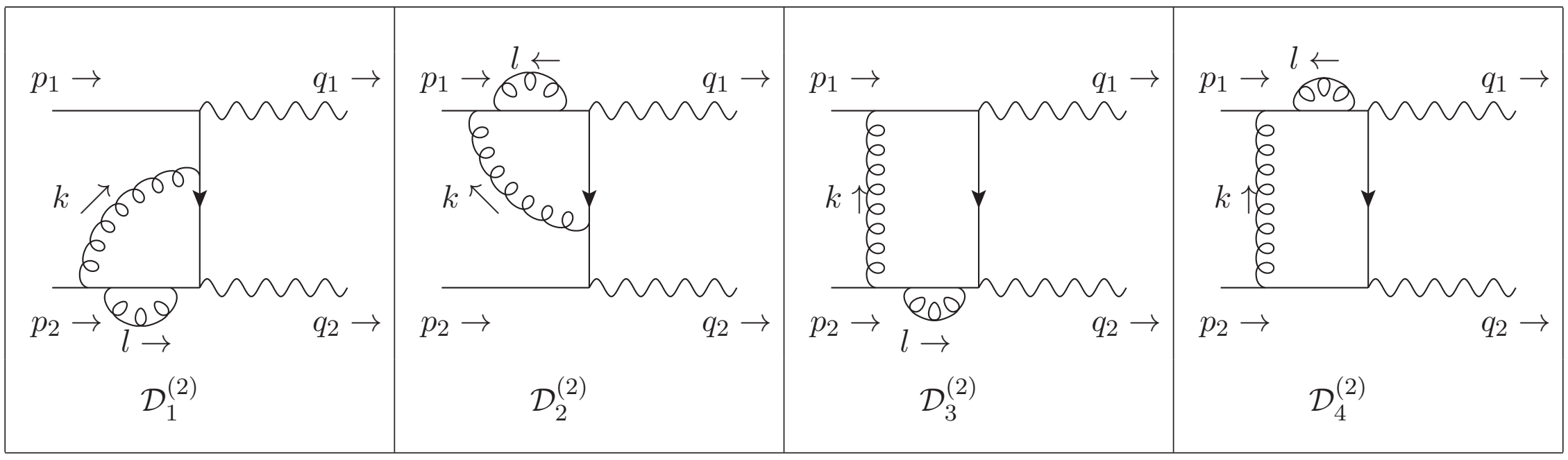

\centering
\scalebox{0.8}{\begin{tabular}{|c|c|c|c|}
\hline
& & & \\
\feynmanbox{
  \GluonArc(60,20)(38,90,180){3}{7}
  \GluonArc(40,20)(10,180,360){3}{3}
  \Text(20,50){$k\nearrow$}
  \Text(42,2){$l\rightarrow$}
}{$\mathcal{D}_1^{(2)}$} 
&
\feynmanbox{
  \GluonArc(60,80)(38,180,270){3}{7}
  \GluonArc(40,80)(10,0,180){3}{3}
  \Text(20,50){$k\nwarrow$}
  \Text(42,98){$l\leftarrow$}
}{$\mathcal{D}_2^{(2)}$} 
&
\feynmanbox{
  \Gluon(25,20)(25,80){3}{8}
  \GluonArc(45,20)(8,180,360){3}{3}
  \Text(15,50){$k\uparrow$}
  \Text(42,2){$l\rightarrow$}
}{$\mathcal{D}_3^{(2)}$} 
&
\feynmanbox{
  \Gluon(25,20)(25,80){3}{8}
  \GluonArc(45,80)(8,0,180){3}{3}
  \Text(15,50){$k\uparrow$}
  \Text(42,98){$l\leftarrow$}
}{$\mathcal{D}_4^{(2)}$} \\
& & & \\[1.5em]
\hline
\end{tabular}}
\caption{Two-loop S-type diagrams for $q\overline{q}\rightarrow\gamma^*\gamma^*$}
\label{fig:table2}
\end{figure}

\begin{figure}[h!]
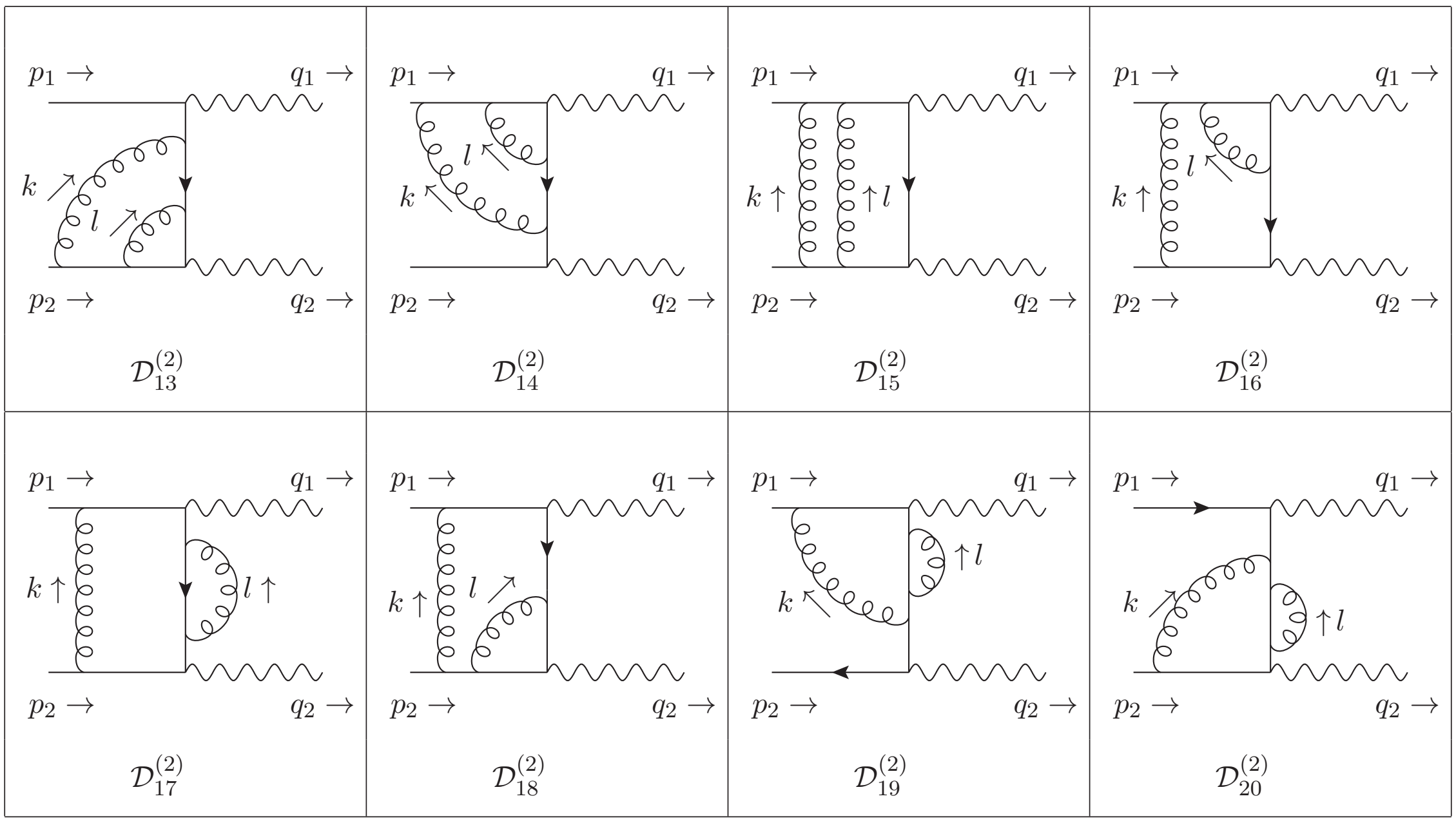

\centering
\scalebox{0.8}{\begin{tabular}{|c|c|c|c|}
\hline
& & & \\
\feynmanbox{
  \GluonArc(60,20)(45,90,180){3}{7}
  \GluonArc(60,20)(20,90,180){3}{3}
  \Text(10,49){$k\nearrow$}
  \Text(34,36){$l\nearrow$}
}{$\mathcal{D}_{13}^{(2)}$} 
&
\feynmanbox{
  \GluonArc(60,80)(45,180,270){3}{7}
  \GluonArc(60,80)(20,180,270){3}{3}
  \Text(38,60){$l\nwarrow$}
  \Text(16,45){$k\nwarrow$}
}{$\mathcal{D}_{14}^{(2)}$} 
&
\feynmanbox{
  \Gluon(23,20)(23,80){3}{7}
  \Text(15,45)[r]{$k\uparrow$}
  \Gluon(37,20)(37,80){3}{7}
  \Text(43,45)[l]{$\uparrow$ \!$l$}
}{$\mathcal{D}_{15}^{(2)}$} 
&
\feynmanboxd{
  \Gluon(23,20)(23,80){3}{7}
  \GluonArc(60,80)(23,180,270){3}{4}
  \Text(38,56){$l\nwarrow$}
  \Text(9,45){$k\uparrow$}
}{$\mathcal{D}_{16}^{(2)}$} \\
& & & \\[1.2em]
\hline
& & & \\
\feynmanbox{
  \GluonArc(60,50)(16,-90,90){3}{5}
  \Gluon(23,20)(23,80){3}{7}
  \Text(9,50){$k\uparrow$}
  \Text(87,50){$l\uparrow$}
}{$\mathcal{D}_{17}^{(2)}$} 
&
\feynmanboxu{
  \Gluon(23,20)(23,80){3}{7}
  \GluonArc(60,20)(25,90,180){3}{4}
  \Text(9,45){$k\uparrow$}
  \Text(40,50){$l\nearrow$}
}{$\mathcal{D}_{18}^{(2)}$} 
&
\feynmanboxdl{
  \GluonArc(60,80)(40,180,270){3}{7}
  \GluonArc(60,60)(10,-90,90){3}{3}
  \Text(22,45){$k\nwarrow$}
  \Text(82,62){$\uparrow$ \!$l$}
}{$\mathcal{D}_{19}^{(2)}$} 
&
\feynmanboxur{
  \GluonArc(60,20)(40,90,180){3}{7}
  \GluonArc(60,40)(10,-90,90){3}{3}
  \Text(16,45){$k\nearrow$}
  \Text(82,38){$\uparrow$ \!$l$}
}{$\mathcal{D}_{20}^{(2)}$} \\
& & & \\[1.2em]
\hline
\end{tabular}}
\caption{Two-loop ``abelian'' planar diagrams (excluding S-type) for $q\overline{q}\rightarrow\gamma^*\gamma^*$ with a collinear singularity in $k\parallel p_1$ or $k\parallel p_2$}
\label{fig:table4}
\end{figure}

\begin{figure}[h!]
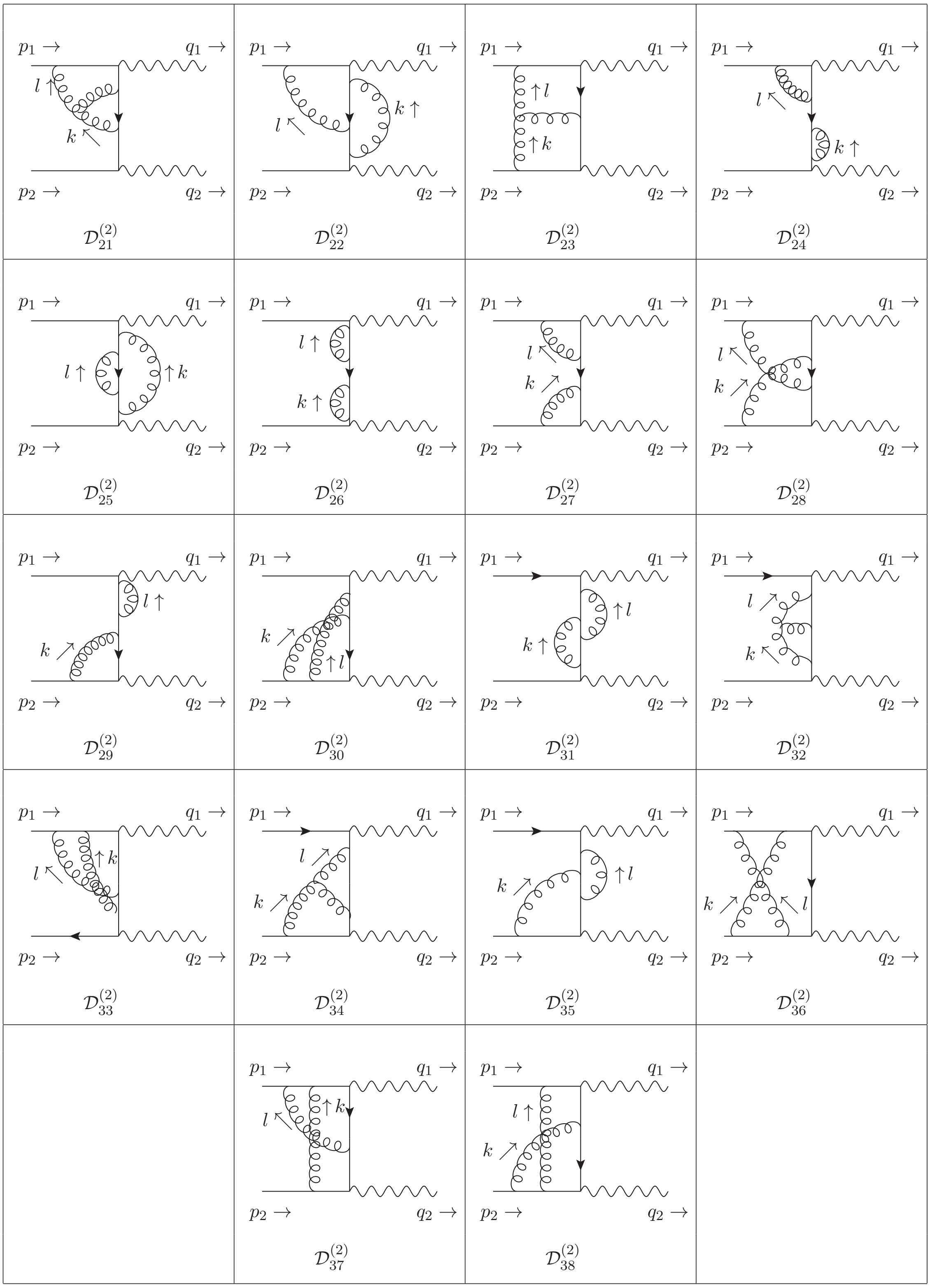

\centering
\scalebox{0.8}{\begin{tabular}{|c|c|c|c|}
\hline
& & & \\
\feynmanbox{
  \GluonArc(60,80)(35,180,270){3}{7}
  \GluonArc(60,40)(27,150,90){3}{4}
  \Text(18,63)[b]{$l\uparrow$}
  \Text(40,34)[b]{$k\nwarrow$}
}{$\mathcal{D}_{21}^{(2)}$} 
&
\feynmanbox{
  \GluonArc(60,80)(35,180,270){3}{6}
  \GluonArc(60,50)(20,-90,90){3}{6}
  \Text(35,50)[rt]{$l\nwarrow$}
  \Text(100,60)[rt]{$k\uparrow$}
}{$\mathcal{D}_{22}^{(2)}$} 
&
\feynmanboxu{
  \Gluon(25,20)(25,80){3}{7}
  \Gluon(25,50)(60,50){3}{3}
  \Text(37,60)[b]{$\uparrow$ \!$l$}
  \Text(37,30)[b]{$\uparrow$ \!$k$}
}{$\mathcal{D}_{23}^{(2)}$} 
&
\feynmanbox{
  \GluonArc(60,80)(18,180,270){3}{6}
  \GluonArc(60,35)(7,-90,90){3}{3}
  \Text(37,55)[b]{$l\nwarrow$}
  \Text(80,28)[b]{$k\uparrow$}
}{$\mathcal{D}_{24}^{(2)}$} \\
& & & \\[1.0em]
\hline
& & & \\
\feynmanbox{
  \GluonArc(60,50)(10,90,270){3}{3}
  \GluonArc(60,50)(21,-90,90){3}{7}
  \Text(35,50){$l\uparrow$}
  \Text(93,50){$\uparrow$ \!$k$}
}{$\mathcal{D}_{25}^{(2)}$} 
&
\feynmanbox{
  \GluonArc(60,67)(8,90,270){3}{3}
  \GluonArc(60,33)(8,90,270){3}{3}
  \Text(37,67){$l\uparrow$}
  \Text(37,33){$k\uparrow$}
}{$\mathcal{D}_{26}^{(2)}$} 
&
\feynmanbox{
  \GluonArc(60,80)(20,180,270){3}{4}
  \GluonArc(60,20)(20,90,180){3}{4}
  \Text(38,56)[b]{$l\nwarrow$}
  \Text(38,39)[b]{$k\nearrow$}
}{$\mathcal{D}_{27}^{(2)}$} 
&
\feynmanbox{
  \GluonArc(60,80)(37,180,270){3}{6}
  \GluonArc(60,20)(37,90,180){3}{6}
  \Text(15,55)[b]{$l\nwarrow$}
  \Text(14,37)[b]{$k\nearrow$}
}{$\mathcal{D}_{28}^{(2)}$} \\
& & & \\[1.0em]
\hline
& & & \\
\feynmanboxd{
  \GluonArc(60,67)(8,-90,90){3}{3}
  \GluonArc(60,20)(25,90,180){3}{7}
  \Text(80,65){$l\uparrow$}
  \Text(25,37){$k\nearrow$}
}{$\mathcal{D}_{29}^{(2)}$} 
&
\feynmanboxd{
  \GluonArc(60,20)(35,90,180){3}{7}
  \GluonArc(110,20)(70,135,180){3}{9}
  \Text(19,45){$k\nearrow$}
  \Text(52,30){$\uparrow$ \!$l$}
}{$\mathcal{D}_{30}^{(2)}$} 
&
\feynmanboxur{
  \GluonArc(60,58)(12,-90,90){3}{4}
  \GluonArc(60,42)(12,90,270){3}{4}
  \Text(84,60){$\uparrow$ \!$l$}
  \Text(34,40){$k\uparrow$}
}{$\mathcal{D}_{31}^{(2)}$} 
&
\feynmanboxur{
  \GluonArc(60,50)(20,270,90){3}{6}
  \Gluon(42,50)(60,50){3}{2}
  \Text(32,60)[b]{$l\nearrow$}
  \Text(32,30)[b]{$k\nwarrow$}
}{$\mathcal{D}_{32}^{(2)}$} \\
& & & \\[1.0em]
\hline
& & & \\
\feynmanboxdl{
  \GluonArc(60,80)(35,180,270){3}{7}
  \GluonArc(110,80)(70,222,180){3}{9}
  \Text(53,64){$\uparrow$ \!$k$}
  \Text(20,55){$l\nwarrow$}
}{$\mathcal{D}_{33}^{(2)}$} 
&
\feynmanboxur{
  \GluonArc(60,20)(35,120,180){3}{5}
  \Gluon(40,50)(60,70){3}{3}
  \Gluon(40,50)(60,30){3}{3}
  \Text(40,65){$l\nearrow$}
  \Text(15,39){$k\nearrow$}
}{$\mathcal{D}_{34}^{(2)}$} 
&
\feynmanboxur{
  \GluonArc(60,20)(35,90,180){3}{5}
  \GluonArc(60,55)(12,-90,90){3}{3}
  \Text(22,48){$k\nearrow$}
  \Text(85,55){$\uparrow$ \!$l$}
}{$\mathcal{D}_{35}^{(2)}$} 
&
\feynmanbox{
  \Gluon(15,80)(46,20){3}{7}
  \Gluon(15,20)(46,80){3}{7}
  \Text(8,33)[b]{$k\nearrow$}
  \Text(50,33)[b]{$\nwarrow$ \!$l$}
}{$\mathcal{D}_{36}^{(2)}$} \\
& & & \\[1.0em]
\hline
& & & \\
&
\feynmanboxu{
  \GluonArc(60,80)(35,180,270){3}{7}
  \Gluon(40,20)(40,80){3}{8}
  \Text(19,55)[b]{$l\nwarrow$}
  \Text(51,63)[b]{$\uparrow$ \!$k$}
}{$\mathcal{D}_{37}^{(2)}$} 
&
\feynmanboxd{
  \GluonArc(60,20)(37,90,180){3}{7}
  \Gluon(40,20)(40,80){3}{8}
  \Text(27,60)[b]{$l\uparrow$}
  \Text(14,38)[b]{$k\nearrow$}
}{$\mathcal{D}_{38}^{(2)}$}
&\\
& & & \\[1.2em]
\hline
\end{tabular}
}\caption{Additional two-loop topologies for $q\overline{q}\rightarrow\gamma^*\gamma^*$}
\label{fig:table6}
\end{figure}

\begin{figure}
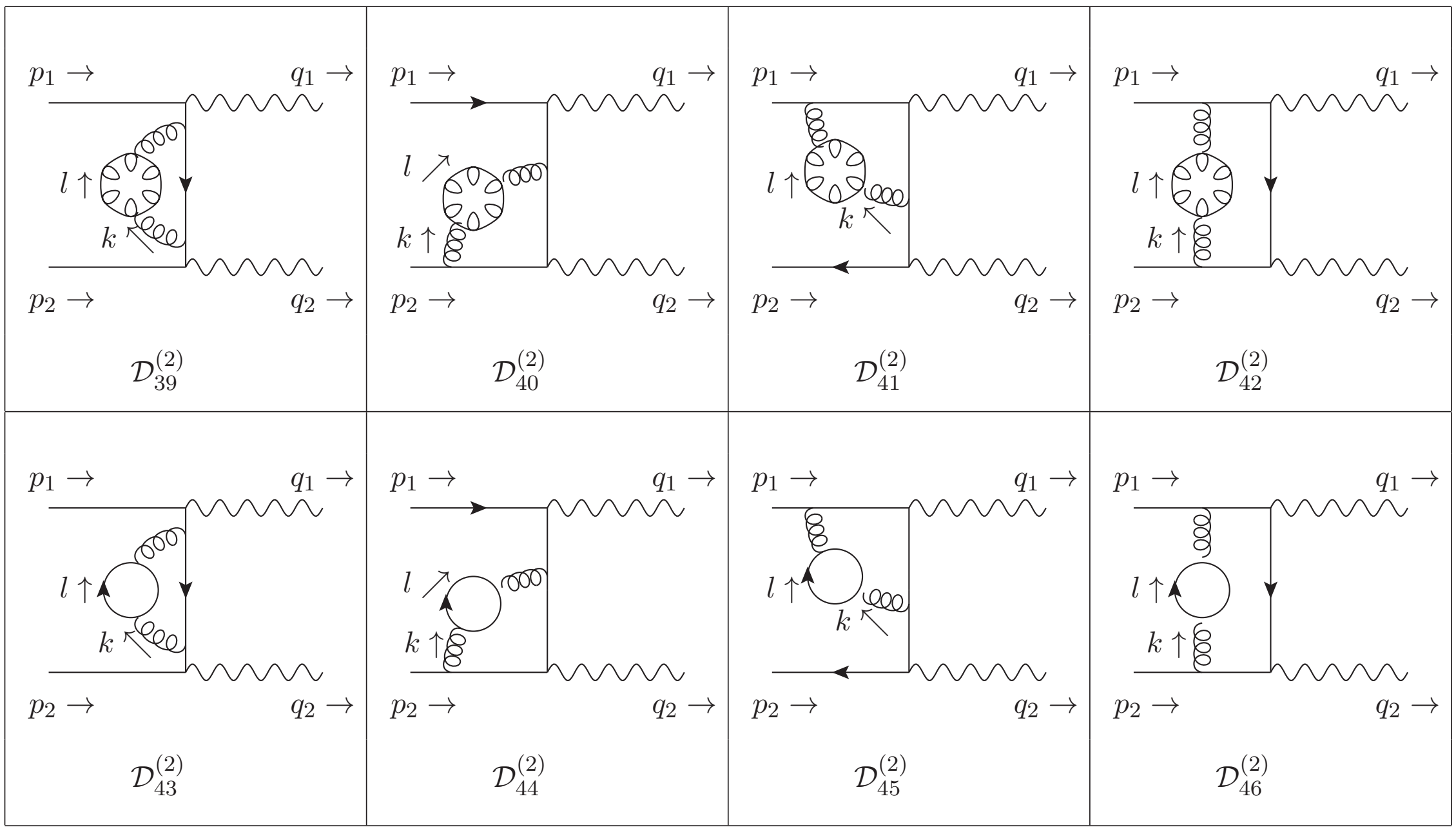

\centering
\scalebox{0.8}{\begin{tabular}{|c|c|c|c|}
\hline
& & & \\
\feynmanbox{
  \GluonArc(60,50)(20,90,150){3}{3}
  \GluonArc(60,50)(20,210,270){3}{3}
  \GluonCirc(40,50)(8,0){3}{6}
  \Text(20,50){$l\uparrow$}
  \Text(39,30){$k\nwarrow$}
}{$\mathcal{D}_{39}^{(2)}$} 
&
\feynmanboxur{
  \GluonArc(60,20)(35,90,117){3}{3}
  \GluonArc(60,20)(35,153,180){3}{3}
  \GluonCirc(33,45)(8,0){3}{6}
  \Text(16,56){$l\nearrow$}
  \Text(12,30){$k\uparrow$}
}{$\mathcal{D}_{40}^{(2)}$} 
&
\feynmanboxdl{
  \GluonArc(60,80)(35,180,207){3}{3}
  \GluonArc(60,80)(35,243,270){3}{3}
  \GluonCirc(33,55)(8,0){3}{6}
  \Text(14,50){$l\uparrow$}
  \Text(44,37){$k\nwarrow$}
}{$\mathcal{D}_{41}^{(2)}$} 
&
\feynmanbox{
  \Gluon(35,20)(35,38){3}{3}
  \Gluon(35,80)(35,62){3}{3}
  \GluonCirc(35,50)(8,0){3}{6}
  \Text(15,50){$l\uparrow$}
  \Text(22,30){$k\uparrow$}
}{$\mathcal{D}_{42}^{(2)}$} \\
& & & \\[1.2em]
\hline
& & & \\
\feynmanbox{
  \GluonArc(60,50)(20,90,150){3}{3}
  \GluonArc(60,50)(20,210,270){3}{3}
  \ECirc(40,50){10}
  \Line[arrow, arrowpos=0.5](30,50)(30,51)
  \Text(20,50){$l\uparrow$}
  \Text(38,30){$k\nwarrow$}
}{$\mathcal{D}_{43}^{(2)}$} 
&
\feynmanboxur{
  \GluonArc(60,20)(35,90,118){3}{3}
  \GluonArc(60,20)(35,153,180){3}{3}
  \ECirc(33,45){10}
  \Line[arrow, arrowpos=0.5](23,45)(23,46)
  \Text(16,52){$l\nearrow$}
  \Text(15,30){$k\uparrow$}
}{$\mathcal{D}_{44}^{(2)}$} 
&
\feynmanboxdl{
  \GluonArc(60,80)(35,180,207){3}{3}
  \GluonArc(60,80)(35,242,270){3}{3}
  \ECirc(33,55){10}
  \Line[arrow, arrowpos=0.5](23,55)(23,56)
  \Text(14,50){$l\uparrow$}
  \Text(43,38){$k\nwarrow$}
}{$\mathcal{D}_{45}^{(2)}$} 
&
\feynmanbox{
  \Gluon(35,20)(35,38){3}{3}
  \Gluon(35,80)(35,62){3}{3}
  \ECirc(35,50){10}
  \Line[arrow, arrowpos=0.5](25,50)(25,51)
  \Text(15,50){$l\uparrow$}
  \Text(22,30){$k\uparrow$}
}{$\mathcal{D}_{46}^{(2)}$} \\
& & & \\[1.5em]
\hline
\end{tabular}
}
\caption{Two-loop diagrams involving the vacuum polarization of the gluon. The inclusion of the appropriate
ghost diagrams to accompany the gluon loop diagrams is understood.}  
\label{fig:table7}
\end{figure}

However our equation has a slight modification compared to Eq.~(7.3)
of ref.~\cite{Anastasiou:2022eym}.  Eq.~(7.3) of
ref.~\cite{Anastasiou:2022eym} does not include two-loop diagrams with
vacuum polarization corrections to a gluon propagator or two-loop
diagrams with fermion loops since these can be treated analogously to the
previously-considered QED case~\cite{Anastasiou:2020sdt}.  Our Eq.~(\ref{eq:Ampl2}) on the other
hand includes an extra eight diagrams having vacuum polarization
insertions on gluon lines, coming from fermion and gluon (and ghost, not shown)
loops.  This explains the 46 diagrams which are shown in
Figs.~\ref{fig:table2}--\ref{fig:table7}.  We note that the vacuum polarization
diagrams were subsequently also considered in the form-factor calculation
of Ref.~\cite{Haindl:2025jte} and fermion loop contributions have been computed in
Refs.~\cite{Kermanschah:2024utt,Kermanschah:2025wlo,Kermanschah:2026ptv}.
All diagrams are calculated in the Feynman gauge.
 \begin{figure}[h!]
\centering
\scalebox{0.8}{\begin{tabular}{|c|c|c|c|}
\hline
& & & \\
\feynmanboxu{
  \GluonArc(60,20)(25,90,180){3}{3}
  \GluonArc(35,20)(10,180,360){3}{3}
  \Text(38,50)[r]{$l\nearrow$}
  \Text(35,4)[t]{$k\rightarrow$}
}{$\mathcal{D}_5^{(2)}$} 
&
\feynmanbox{
  \Gluon(35,20)(35,80){3}{7}
  \Text(22,45)[r]{$l\uparrow$}
  \GluonArc(35,20)(10,180,360){3}{3}
  \Text(35,4)[t]{$k\rightarrow$}
}{$\mathcal{D}_6^{(2)}$} 
&
\feynmanbox{
  \Gluon(35,20)(35,80){3}{7}
  \GluonArc(35,80)(10,0,180){3}{3}
  \Text(22,45)[r]{$k\uparrow$}
  \Text(30,96)[b]{$l\leftarrow$}
}{$\mathcal{D}_7^{(2)}$} 
&
\feynmanboxd{
  \GluonArc(60,80)(25,180,270){3}{4}
  \GluonArc(30,80)(10,0,180){3}{3}
  \Text(42,48)[r]{$k\nwarrow$}
  \Text(30,96)[b]{$l\leftarrow$}
}{$\mathcal{D}_8^{(2)}$} \\
& & & \\[1.2em]
\hline
& & & \\
\feynmanbox{
  \GluonArc(60,50)(20,90,180){3}{3}
  \Gluon(28,20)(40,50){3}{3}
  \Gluon(52,20)(40,50){3}{3}
  \Text(36,61)[r]{$l\nearrow$}
  \Text(20,28)[rb]{$k\nearrow$}
}{$\mathcal{D}_9^{(2)}$} 
&
\feynmanbox{
  \Gluon(35,50)(35,80){3}{5}
  \Gluon(20,20)(35,50){3}{3}
  \Gluon(50,20)(35,50){3}{3}
  \Text(26,61)[r]{$l\uparrow$}
  \Text(20,28)[rb]{$k\nearrow$}
}{$\mathcal{D}_{10}^{(2)}$} 
&
\feynmanbox{
  \Gluon(35,20)(35,58){3}{5}
  \Gluon(20,80)(35,58){3}{3}
  \Gluon(50,80)(35,58){3}{3}
  \Text(20,62){$l\nwarrow$}
  \Text(22,39){$k\uparrow$}
}{$\mathcal{D}_{11}^{(2)}$} 
&
\feynmanboxu{
  \Gluon(20,80)(35,56){3}{3}
  \Gluon(50,80)(35,56){3}{3}
  \GluonArc(60,80)(35,225,270){3}{4}
  \Text(27,65)[rt]{$l\nwarrow$}
  \Text(50,45)[rt]{$k\nwarrow$}
}{$\mathcal{D}_{12}^{(2)}$} \\
& & & \\[1.2em]
\hline
\end{tabular}}
\caption{Two-loop V-type diagrams for $q\overline{q}\rightarrow\gamma^*\gamma^*$}
\label{fig:table3}
\end{figure}

\subsection{Treatment of fermion self energy diagrams}
The diagrams ${\cal D}_i^{(2)}$, $i=1,4$ contain an apparent double pole due to the two fermion propagators with the
same momentum. Consider diagram ${\cal D}_2^{(2)}$ where the double pole has  momentum $k+p_1$.
By performing a symmetrization of the diagram under the transformation $l \to -(l+k+p_1), l+k+p_1 \to -l$ this
apparent double pole can be seen to be absent.
Thus 
\beqn 
\Sigma(k+p_1)&=& -g^2 \, \int \ddl
 \frac{\gamma^\mu (\slsh{l}+\slsh{k}+\slsh{p}_1) \gamma_\mu}{l^2 \, (l+k+p_1)^2} \nn \\
 &\equiv& -g^2 \,  \int \ddl
  \frac{1}{2} \Big[\frac{\gamma^\mu \Big((\slsh{l}+\slsh{k}+\slsh{p}_1)-\slsh{l} \Big) \gamma_\mu}{l^2 \, (l+k+p_1)^2}\Big]\nn\\
&=& g^2 \, \frac{d-2}{2}\, \int \ddl \frac{\slsh{k}+\slsh{p}_1}{l^2 \, (l+k+p_1)^2} 
\eeqn
This modification of ${\cal D}_i^{(2)}$ for $i=1,4$ is indicated by $\overline{{\cal D}}_i^{(2)}$ in Eq.~(\ref{eq:Ampl2}).
\subsection{Treatment of gluon vacuum polarization diagrams}
The two-loop diagrams involving the gluon vacuum polarization shown in Fig.~\ref{fig:table7}
are obtained by replacing the gluon propagator of the one-loop diagrams
by its one-loop expression. The contribution of gluon vacuum polarization in the Feynman gauge (comprising fermion loop, ghost loop and
gluon loop with statistical factor) can be evaluated by the Passarino-Veltman method.
After this reduction, the contribution of the one-loop gluon propagator reads,
\beq
\Pi_{\mu \nu}^{AB}= \delta^{AB} \left( g_{\mu \nu}    - \frac{ k_\mu k_\nu }{k^2} \right) \Big[\frac{4 T_R n_f (d-2)-N (3d-2)}{2 (d-1)}\Big]
\int\,  \ddl  \frac{1}{l^2 (l-k)^2}\, ,
\eeq
where $A,B$ are color indices, $n_f$ is the number of light fermion flavours and $T_R=1/2,N=3$.

\subsection{Implementing local subtractions for two-loop diagrams}
Ref.~\cite{Anastasiou:2022eym} gives a recipe for constructing Eq.~(\ref{eq:Ampl2}). We follow that recipe
in detail, subject however to the caveats mentioned explicitly below. 
In addition in the ancillary files we present a Form program which implements this recipe.
\begin{figure}
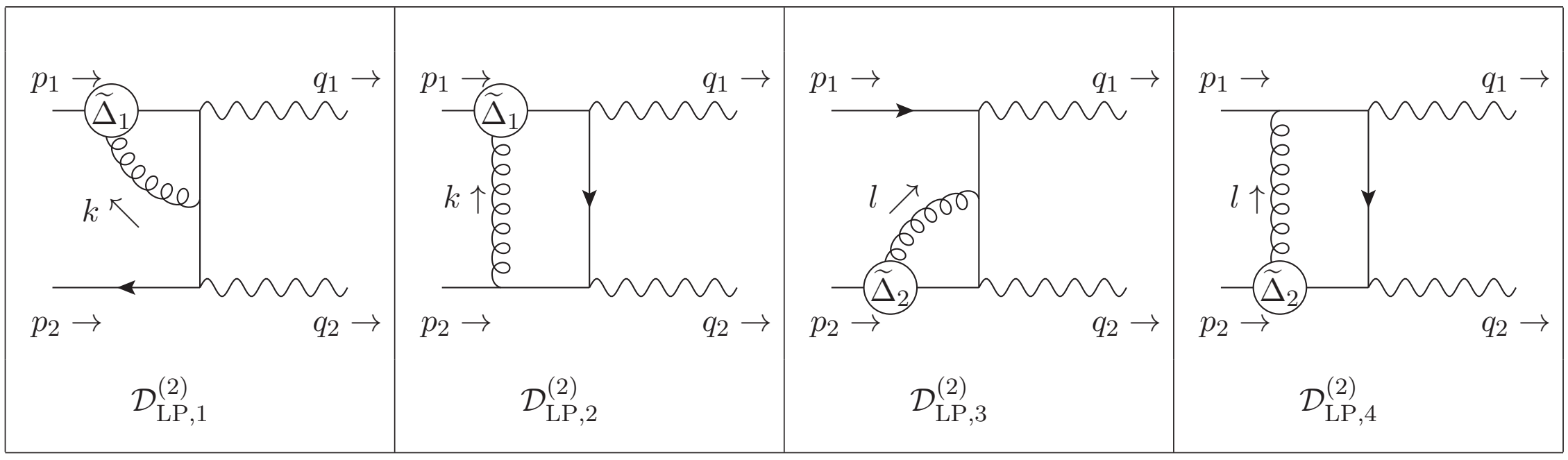

\centering
\scalebox{0.8}{\begin{tabular}{|c|c|c|c|}
\hline
& & & \\
\feynmanboxdl{
  \GluonArc(60,80)(30,180,270){3}{7}
  \BCirc(30,80){9}
  \Text(30,80)[c]{$\widetilde{\Delta}_1$}
  \Text(40,50)[rt]{$k\nwarrow$}
}{$\mathcal{D}_{\text{LP},1}^{(2)}$} 
&
\feynmanbox{
  \Gluon(30,20)(30,80){3}{8}
  \BCirc(30,80){9}
  \Text(30,80)[c]{$\widetilde{\Delta}_1$}
  \Text(25,50)[r]{$k\uparrow$}
}{$\mathcal{D}_{\text{LP},2}^{(2)}$} 
&
\feynmanboxur{
  \GluonArc(60,20)(30,90,180){3}{7}
  \BCirc(30,20){9}
  \Text(30,20)[c]{$\widetilde{\Delta}_2$}
  \Text(40,50)[r]{$l\nearrow$}
}{$\mathcal{D}_{\text{LP},3}^{(2)}$} 
&
\feynmanbox{
  \Gluon(30,20)(30,80){3}{8}
  \BCirc(30,20){9}
  \Text(30,20)[c]{$\widetilde{\Delta}_2$}
  \Text(25,50)[r]{$l\uparrow$}
}{$\mathcal{D}_{\text{LP},4}^{(2)}$} \\
& & & \\[1.5em]
\hline
\end{tabular}
}
\caption{Two-loop diagrams that remove loop polarization contributions
in the $q\overline{q}\rightarrow\gamma^*\gamma^*$ amplitude.
Note that in the original presentation of ref.~\cite{Anastasiou:2022eym},
the contributions in $\mathcal{D}_{\text{LP},1}^{(2)}$ and
$\mathcal{D}_{\text{LP},3}^{(2)}$ only involved $\Delta_1$ and
$\Delta_2$ respectively (rather than $\widetilde{\Delta}_1$
and $\widetilde{\Delta}_2$).}
\label{fig:table8}
\end{figure}
 
In implementing the procedure of ref.~\cite{Anastasiou:2022eym} we have 
identified two corrections that should be made in order to arrive at a locally finite
two-loop integrand.  First, there is a small error in Eq. (4.38) of that reference.  We find that
it should be,
\beq
\Delta_1 {\cal J}_c^\mu(k,l) = g_s^3 T_c^{(q)} \left[
\frac{C_A}{2} \left\{V_k^\mu(k,-l-p_1)-V_k^\mu(k,l)\right\}
+ C_A \delta{\cal J}^\mu(k,-l-p_1)-C_F \delta{\cal J}^\mu(k,l) \right] \,,
\eeq
i.e. the penultimate term on the RHS should have a positive sign.
This sign change is inherited from errors in Eq. (4.33) of ref.~\cite{Anastasiou:2022eym} -- where there should
be a minus sign on the LHS -- and in Eq. (4.35), where the sign
of the $\delta{\cal J}^\mu(k,-l-p_1)$ term should be flipped\footnote{This sign error in ref.~\cite{Anastasiou:2022eym} has been previously noted in appendix B of ref.~\cite{Haindl:2025jte}}.

Second, the implementation of terms that remove the contribution from loop polarizations
must be slightly changed.  Ref.~\cite{Anastasiou:2022eym} introduces additional counterterms
that apply only in diagrams where the two incoming legs are connected, resulting in Feynman
rules involving factors $\widetilde{\Delta}_i$ (rather than ${\Delta}_i$).
However, we find that following this procedure, exactly as written in
Ref.~\cite{Anastasiou:2022eym}, does not produce a locally finite integrand. 
However, applying these counterterms
to all vertices in which an incoming leg is connected to the hard diagram does in fact
produce an integrand that is locally finite.\footnote{We are indebted to Babis Anastasiou 
and George Sterman for illuminating discussions leading to this conclusion.}
This modification is reflected in the diagrams shown in Fig.~\ref{fig:table8}.

Finally, we note that an alternative procedure can be followed to eliminate
loop polarizations.  As originally suggested in Ref.~\cite{Anastasiou:2020sdt}, the entire
amplitude may be symmetrized with the operation $(k \leftrightarrow \tilde k, l \leftrightarrow \tilde l)$,
in which case the diagrams in Fig.~\ref{fig:table8} may be replaced by ones in which 
$\widetilde{\Delta}_i \to {\Delta}_i$. We have checked that this procedure also leads to a finite
result, sometimes approaching the limit in a different way.

\subsection{Locally-finite integrand}

\begin{figure}[htbp]
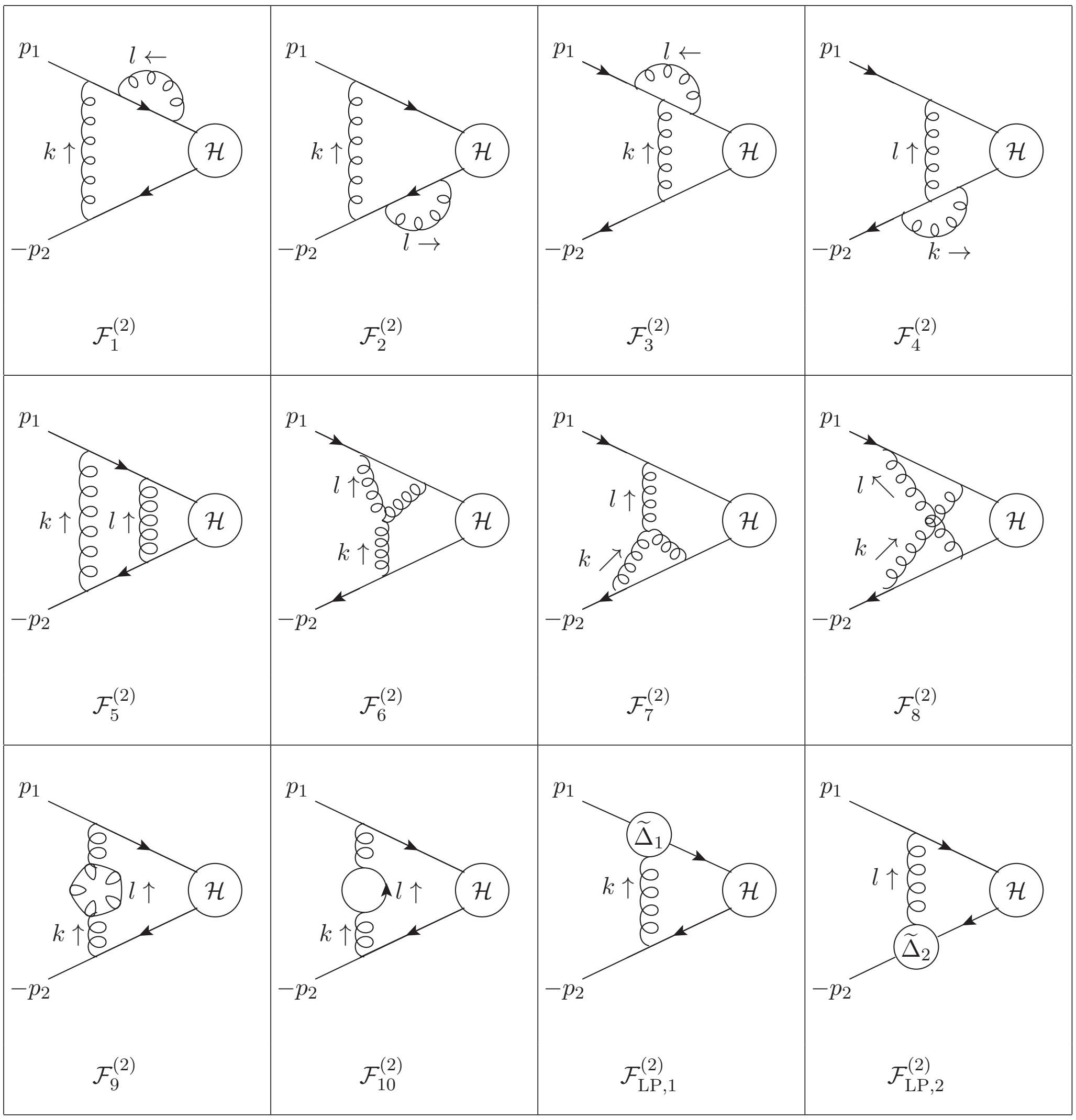

\centering
\scalebox{0.8}{
\setlength{\tabcolsep}{0pt}
\begin{tabular}{|c|c|c|c|}
\hline
\ffbox{
    \Gluon(38,34)(38,96){3}{6}
    \GluonArc(65,85)(13,-30,160){3}{4}
    \ArrowLine(40,95.5)(87,73)
    \ArrowLine(87,57)(40,34.6)
    \Text(65,108){$l\leftarrow$}
    \Text(25,64){$k\uparrow$}
}{$\mathcal{F}_1^{(2)}$} 
&
\ffbox{
    \Gluon(38,34)(38,96){3}{6}
    \GluonArc(65,45)(13,-160,30){3}{4}
    \ArrowLine(40,95.5)(87,73)
    \ArrowLine(87,57)(40,34.6)
    \Text(25,64){$k\uparrow$}
    \Text(68,24){$l\rightarrow$}
}{$\mathcal{F}_2^{(2)}$} 
&
\ffbox{
    \ArrowLine(20,105)(40,95.3)
    \ArrowLine(40,34.4)(20,25)
    \GluonArc(57,88)(13,-30,160){3}{4}
    \Gluon(57,42)(57,88){3}{5}
    \Text(65,110){$l\leftarrow$}
    \Text(45,64){$k\uparrow$}
}{$\mathcal{F}_3^{(2)}$} 
&
\ffbox{
    \ArrowLine(20,105)(40,95.3)
    \ArrowLine(40,34.4)(20,25)
    \Gluon(57,42)(57,88){3}{5}
    \GluonArc(57,42)(13,-160,30){3}{4}
    \Text(45,64){$l\uparrow$}
    \Text(65,20){$k\rightarrow$}
}{$\mathcal{F}_4^{(2)}$}\\ 
& & & \\[1.5em]
\hline
\ffbox{
    \Gluon(38,33)(38,96){4}{6}
    \Gluon(65,46)(65,84){4}{5}
    \ArrowLine(20,105)(87,73)
    \ArrowLine(87,57)(20,25)
    \Text(23,64){$k\uparrow$}
    \Text(53,64){$l\uparrow$}
}{$\mathcal{F}_5^{(2)}$} 
&
\ffbox{
    \ArrowLine(20,105)(40,95.3)
    \ArrowLine(40,34.4)(20,25)
    \Gluon(40,94)(50,65){3}{4}
    \Gluon(69,82)(50,65){3}{4}
    \Gluon(50,65)(50,40){3}{4}
    \Text(34,80){$l\uparrow$}
    \Text(37,50){$k\uparrow$}
}{$\mathcal{F}_6^{(2)}$} 
&
\ffbox{
    \ArrowLine(20,105)(40,95.3)
    \ArrowLine(40,34.4)(20,25)
    \Gluon(50,60)(50,91){3}{4}
    \Gluon(35,33.5)(50,60){3}{4}
    \Gluon(50,60)(66,47){3}{3}
    \Text(38,74){$l\uparrow$}
    \Text(28,47){$k\nearrow$}
}{$\mathcal{F}_7^{(2)}$} 
&
\ffbox{
    \ArrowLine(20,105)(40,95.3)
    \ArrowLine(40,34.4)(20,25)
    \Gluon(35,96.5)(70,47.5){3}{7}
    \Gluon(70,81)(35,34.7){3}{7}
    \Text(32,52){$k\nearrow$}
    \Text(32,80){$l\nwarrow$}
}{$\mathcal{F}_8^{(2)}$} \\
& & & \\[1.5em]
\hline
\ffbox{
    \Gluon(42,35)(42,55){4}{2}
    \Gluon(42,75)(42,95){4}{2}
    \GluonCirc(42,65)(8,0){3}{5}
    \ArrowLine(40,95.5)(87,73)
    \ArrowLine(87,57)(40,34.6)
    \Text(62,64){$l\uparrow$}
    \Text(29,45){$k\uparrow$}
}{$\mathcal{F}_9^{(2)}$} 
&
\ffbox{
    \Gluon(42,35)(42,55){4}{2}
    \Gluon(42,75)(42,95){4}{2}
    \ECirc(42,65){10}
    \ArrowLine(52,65)(52,65.4)
    \ArrowLine(40,95.5)(87,73)
    \ArrowLine(87,57)(40,34.8)
    \Text(62,64){$l\uparrow$}
    \Text(29,45){$k\uparrow$}
}{$\mathcal{F}_{10}^{(2)}$}
&
\begin{axopicture}(120,130)(0,0)
\Line(20,105)(41.5,95.3)
   \Line(87,57)(20,25)
    \CArc(95,65)(12,0,360)
    \Text(95,65)[c]{$\mathcal{H}$}
\CArc(50,90)(10,0,360)
    \Text(50,90)[c]{$\widetilde{\Delta}_1$}
    \Gluon(50,40)(50,80){4}{4}
    \Text(12,110){$p_1$}
    \Text(12,20){$-p_2$}
    \Text(36,66){$k\uparrow$}
    \Text(50,-10)[t]{$\mathcal{F}_{\text{LP},1}^{(2)}$}
    \ArrowLine(59,85.9)(87,73)
    \ArrowLine(87,57)(40,34.6)
  \end{axopicture}
&
  \begin{axopicture}(120,130)(0,0)
   \Line(20,105)(87,73)
\Line(40.6,34.9)(20,25)
    \CArc(95,65)(12,0,360)
    \Text(95,65)[c]{$\mathcal{H}$}
\CArc(50,39.5)(10,0,360)
    \Text(50,39.5)[c]{$\widetilde{\Delta}_2$}
    \Gluon(50,49.5)(50,90.7){4}{4}
    \Text(12,110){$p_1$}
    \Text(12,20){$-p_2$}
    \Text(36,70){$l\uparrow$}
    \ArrowLine(40,95.5)(87,73)
    \ArrowLine(87,57)(59.6,44)
    \Text(50,-10)[t]{$\mathcal{F}_{\text{LP},2}^{(2)}$}
  \end{axopicture} \\
& & & \\[1.5em]
\hline
\end{tabular}
}
\caption{Two-loop form-factor style counterterms for IR singularities.}
\label{fig:formfac}
\end{figure}

The master formulae for understanding the structure of the counterterms
are equations (7.12) and (7.13) of ref.~\cite{Anastasiou:2022eym},
which give the recipe for constructing integrands (${\cal H}^{(n)}$)
that are free of all ultraviolet and infrared singularities.
At one loop we have, 
\begin{eqnarray}
 {\cal H}^{(1)} &=& {\cal M}^{(1),R}  - {\cal F}^{(1),R} \left[ \mathbf P_1 \widetilde {\cal M}^{(0)} \mathbf P_1] \right](k)\\
 &=& (1 + R_{UV}) {\cal M}^{(1)}
 - (1 + R_{UV}) {\cal F}^{(1)} \left[ \mathbf P_1 \widetilde {\cal M}^{(0)} \mathbf P_1] \right](k) \;,
\label{eq:oneloopmaster}
\end{eqnarray}
where we have implicitly defined quantities with `R' superscripts, denoting
ones that have been rendered UV-finite by adding appropriate applications of
$R_{UV}$ operators.
The result for the two-loop case is, 
\begin{eqnarray}
 2{\cal H}^{(2)} &=& {\cal M}^{(2),R}
 - {\cal F}^{(2),R} \left[ \mathbf P_1 \widetilde {\cal M}^{(0)} \mathbf P_1] \right] (k,l)
 - {\cal F}^{(1),R} \left[ \mathbf P_1 \widetilde {\cal H}^{(1)}(k) \mathbf P_1] \right] (l)
 + (k \leftrightarrow l)
\nonumber
\\
 &\equiv & \Big\{(1 + R_{UV}) {\cal M}^{(2)}
 - (1 + R_{UV}) {\cal F}^{(2)} \left[ \mathbf P_1 \widetilde {\cal M}^{(0)} \mathbf P_1] \right](k,l)
\nonumber
\\
 &&- (1 + R_{UV}) {\cal F}^{(1)} \left[ \mathbf P_1 \widetilde {\cal H}^{(1)}(k) \mathbf P_1] \right] (l)\Big\}
 + \Big\{ k \leftrightarrow l\Big\} \;,
\label{eq:twoloopmaster}
\end{eqnarray}
where we have explicitly performed the symmetrization operation $k \leftrightarrow l$ and accounted for it with
a factor of two on the left-hand side.  Note that the quantity $\widetilde {\cal H}^{(1)}(k)$
appearing in Eq.~\eqref{eq:twoloopmaster} is defined through 
${\cal H}^{(1)}(k) = \bar{v}(p_2) \widetilde {\cal H}^{(1)}(k) u(p_1)$, i.e.
analogously to the relationship between Eqs.~\eqref{Tree_amp} and~\eqref{M0tilde}.
The calculation of the 2-loop form factor ${\cal F}^{(2)}$ includes
contributions from the diagrams shown in Fig.~\ref{fig:formfac}.
Analogously to Eq.~\eqref{eq:Ampl2}, and following Eq.~(7.8) of
Ref.~\cite{Anastasiou:2022eym}, the two-loop form-factor contribution
is constructed according to,
\begin{eqnarray}
  \label{eq:AmplF2}
  g^4 {\cal F}^{\left( 2 \right)} \left(k,l \right)
  &=&
\sum_{i=1}^{2} {\overline{{\cal F}}}^{(2)}_{i}\left(k, l\right)                       
+  \sum_{i=3}^{10}
 {\cal F}_i^{\left(2\right)}\left(k, l \right)
  \nonumber  \\ && \hspace{-2cm}
  +\sum_{i=1}^{2} {\cal F}^{(2)}_{{\rm LP},i}\left(k, l\right)
 +  \frac{C_A}{2 C_F} \, 
  \left[
    {\cal F}_5^{\left( 2 \right)}\left(  k, l-k \right)
    -{\cal F}_5^{\left( 2 \right)}\left( k , l\right)
\right]  \, .
\end{eqnarray}

\subsection{Scaling behaviour in soft, collinear and UV limits}
\label{sec:scaling}
Following ref.~\cite{Anastasiou:2022eym}
we can test the finiteness in the local expression by choosing a specific point.
We fix external momenta, the spinors (in the Weyl representation) and the polarization
vectors to have the same values as in ref.~\cite{Anastasiou:2022eym}.
In the notation,
\begin{equation}
  p_i,\epsilon_i = \left(\begin{array}{c}E \\ p_x \\ p_y \\ p_z \end{array}\right) \,, 
\end{equation}
these values are,
\begin{equation}
  p_1 = \left(\begin{array}{c}1 \\ 0 \\ 0 \\ 1 \end{array}\right), \,
  p_2 = \left(\begin{array}{c}1 \\ 0 \\ 0 \\ -1 \end{array}\right), \,
  q_1 = \left(\begin{array}{c}1 \\ 0 \\  {1}/{3} \\  {1}/{7}\end{array}\right), \,
  q_2 = \left(\begin{array}{c}1 \\ 0 \\ -{1}/{3} \\ -{1}/{7} \end{array}\right)\, ,
\end{equation}
and
\begin{equation}
\epsilon(q_1) = \left(\begin{array}{c}4 \\ -4 \\ 9 \\   7 \end{array}\right), \, 
\epsilon(q_2) = \left(\begin{array}{c}2 \\ -1 \\ -3 \\ -7 \end{array}\right), \,
u(p_1) = \left[\begin{array}{c}0 \\ -7 \\  3 \\ 0 \end{array}\right], \, 
\overline{v}(p_2)^T = \left[\begin{array}{c}0 \\ 13 \\ -9 \\ 0 \end{array}\right]\, .
\end{equation}
We also construct the loop momenta from  vectors $K_+, L_+$ parallel to  $p_1$,
vectors $K_-, L_-$ parallel to  $p_2$ and vectors $K_\perp, L_\perp$
perpendicular to both  $p_1, p_2$ with values,\footnote{Note that the values chosen in ref.~\cite{Anastasiou:2020sdt} have a different value for $K^-$.},

\begin{equation}
K_+ = \left(\begin{array}{c}\frac{33}{17} \\ 0 \\ 0 \\ \frac{33}{17} \end{array}\right), \,
K_- = \left(\begin{array}{c} -\frac{48}{19} \\ 0 \\ 0 \\ \frac{48}{19}      \end{array}\right), \,
K_\perp =\left(\begin{array}{c}0 \\ \frac{21}{23} \\ \frac{21}{41} \\ 0 \end{array}\right)  \, , 
\end{equation}
\begin{equation}L_+ =\left(\begin{array}{c}\frac{47}{23} \\ 0 \\ 0 \\ \frac{47}{23} \end{array}\right), \, 
 L_- =\left(\begin{array}{c}-\frac{7}{61} \\ 0 \\ 0 \\ \frac{7}{61} \end{array}\right), \,
 L_\perp =  \left(\begin{array}{c}0 \\ -\frac{37}{73} \\ -\frac{39}{67} \\ 0 \end{array}\right)\, .
\end{equation}
We then test the scaling behaviour of the amplitude by parametrizing the loop momenta as,
\beq
k = \delta^{n_+} K_+ + \delta^{n_-} K_- + \delta^{n_\perp} K_\perp \,, \qquad 
l = \delta^{m_+} L_+ + \delta^{m_-} L_- + \delta^{m_\perp} L_\perp \,.
\eeq
By picking values for the exponents we can probe all of the various limits.
Doing so we find that the amplitude is locally finite in all limits with
the scaling behaviour indicated in Table~\ref{tab:scaling}.

With this procedure we can directly
compare the result for our amplitude, constructed following the strategy
of Ref.~\cite{Anastasiou:2022eym}, with the findings of Ref.~\cite{Anastasiou:2020sdt}.
The scaling of the terms proportional to $C_F^2$ and $N C_F$ is in agreement
with the findings reported in Table 1 of Ref.~\cite{Anastasiou:2020sdt},
except for the soft-collinear limit ($k$ soft, $l \parallel p_1$), for which
we find $\delta^2$ scaling rather than $\delta^3$.
For the vacuum polarization contributions we are largely in agreement
with Table 2 of Ref.~\cite{Anastasiou:2020sdt}, except that we find a stronger
($\delta^2$) scaling for the double-soft and single-collinear limits.
Interestingly, we find that this scaling behaviour is slightly different when
following the overall symmetrization procedure suggested in Ref.~\cite{Anastasiou:2020sdt}.
In particular, as indicated in Table~\ref{tab:scaling}, in this case the scaling
in the two-loop collinear and double-soft limits is slightly stronger (in the latter case,
only for the $N C_F$ component of the amplitude).  \begin{table}
\centering
\renewcommand{\arraystretch}{1.2}
\begin{tabular}{l|c|c|c|c|c|c|ccc}
\hline
Limit & $n_+$ & $n_-$ & $n_\perp$ & $m_+$ & $m_-$ & $m_\perp$ & \multicolumn{3}{c}{amplitude scaling}  \\
 & & & & & & & $C_F^2$ & $N C_F$ & vac. pol  \\
\hline
$k$, $l$ soft                        & 1 & 1 & 1 & 1 & 1 & 1 & $\delta^2$ & $\delta$ ($\delta^2$) & $\delta^2$   \\
$k$ soft, $l \parallel p_1$          & 1 & 1 & 1 & 0 & 2 & 1 & $\delta^2$ & $\delta^2$ & -   \\
$k \parallel p_1$, $l \parallel p_1$ & 0 & 2 & 1 & 0 & 2 & 1 & $\delta$ ($\delta^2$) & $\delta$ ($\delta^2$) & $\delta$   \\
$k \parallel p_1$, $l \parallel p_2$ & 0 & 2 & 1 & 2 & 0 & 1 & $\delta^2$ & $\delta^2$ & -   \\
$k$ soft			     & 1 & 1 & 1 & 0 & 0 & 0 & $\delta$   & $\delta$ & $\delta$  \\
$k \parallel p_1$		     & 0 & 2 & 1 & 0 & 0 & 0 & $\delta$   & $\delta$ & $\delta^2$   \\
$k \to \infty$  		     &-1 &-1 &-1 & 0 & 0 & 0 & $\delta$   & $\delta$ & $\delta$   \\
$k, l \to \infty$		     &-1 &-1 &-1 &-1 &-1 &-1 & $\delta$   & $\delta$ & $\delta$ \\
\hline
\end{tabular}
\renewcommand{\arraystretch}{1.0}
\caption{Amplitude scaling in limits using the modified procedure from Ref.~\cite{Anastasiou:2022eym}.
In parentheses are the results from the alternative procedure that symmetrizes over the whole amplitude,
c.f. Ref.~\cite{Anastasiou:2020sdt}.\label{tab:scaling}}
\end{table}

 \section{Overview of integration}
Having established that the subtracted amplitude is locally finite, we now perform the integration
of the counterterm.
\subsection{Definition of spinor strings}
It will be convenient to introduce a shorthand for the spinor matrices
that appear in the analytic integration of the
counterterms~\cite{Haindl:2022hcb}. We supplement, $\Gamma_1,\Gamma_2,\Gamma_3$
already introduced in Eq.~(\ref{diracstrings1}) with $\Gamma_4$ and $\Gamma_5$,
\beqn \label{diracstrings}
\Gamma_{1}[ \boldT ] &=& \bar{v}(p_2) \,  \boldT  \, u(p_1)\, , \nn \\
\Gamma_{2}[ \boldT ] &=& \bar{v}(p_2) \, \gamma^\mu \gamma^\nu  \, \boldT \,  \gamma_\nu \gamma_\mu\, u(p_1)\, , \nn \\
\Gamma_{3}[ \boldT ] &=& \frac{1}{s}\, \bar{v}(p_2) \, \slsh{p}_1 \gamma^\mu  \, \boldT \,  \gamma_\mu \slsh{p}_2 \, u(p_1)\, ,  \\
\Gamma_{4}[ \boldT ] &=& \bar{v}(p_2) \, \gamma^\mu \gamma^\nu \gamma^\rho \gamma^\sigma  \, \boldT \,  \gamma_\sigma \gamma_\rho \gamma_\nu \gamma_\mu \, u(p_1)\, ,  \nn \\
\Gamma_{5}[ \boldT ] &=& \frac{1}{s}\, \bar{v}(p_2) \, \slsh{p}_1 \gamma^\mu \gamma^\nu \gamma^\rho  \, \boldT \,  \gamma_\rho \gamma_\nu \gamma_\mu \slsh{p}_2\, u(p_1)\, ,\nn
\eeqn
where $\boldT$ represents a completely arbitrary gamma matrix string.
If we further specify the generic gamma matrix string $\boldT$ by sandwiching it between the projectors $\boldP_1$, we can
remove the projectors $\boldP_1$ by anti-commuting $p_2$, ($p_1$) towards the Dirac spinor $\bar{v}(p_2)$, ($u(p_1)$) of the external fermions.
This gives the following set of relations, valid for all dimensionalities of the gamma matrices,
\beqn
\Gamma_{1}[\boldP_1 \, \boldT \, \boldP_1] &=& \Gamma_{1}[\boldT]\, , \nn \\
\Gamma_{2}[\boldP_1 \, \boldT \, \boldP_1] &=& 8 \, \Gamma_{1}[\boldT] + \Gamma_{2}[\boldT] - 4 \, \Gamma_{3}[\boldT]\, , \nn \\
\Gamma_{3}[\boldP_1 \, \boldT \, \boldP_1] &=& 2 \, \Gamma_{1}[\boldT]\, , \label{eq:P1TP1decomp} \\
\Gamma_{4}[\boldP_1 \, \boldT \, \boldP_1] &=& 128 \, \Gamma_{1}[\boldT] + 48 \, \Gamma_{2}[\boldT] - 128 \, \Gamma_{3}[\boldT] + \Gamma_{4}[\boldT] - 8 \, \Gamma_{5}[\boldT]\, , \nn \\
\Gamma_{5}[\boldP_1 \, \boldT \, \boldP_1] &=& 32 \, \Gamma_{1}[\boldT] + 6 \, \Gamma_{2}[\boldT] - 24 \, \Gamma_{3}[\boldT]\, .\nn
\eeqn

\subsection{Reduction to master integrals}
The reduction to master integrals at one and two loops follows a standard path.
The first step is to reduce the tensor loop integrals to a standard form involving
only negative or positive powers of the scalar propagators.
Since we have encoded the locally finite amplitude in Form~\cite{Vermaseren:2000nd,Davies:2026cci},
it is natural to use the Form procedure Opiter~\cite{Goode:2024cfy} to reduce the tensor integrals
to scalar propagators. Thereafter we use Kira~\cite{Maierhofer:2017gsa,Klappert:2020nbg} to reduce to a basis
set of master integrals.

\subsection{One- and two-loop master integrals}
Our basis set of master integrals is shown in Fig.~\ref{fig:masters}.
\begin{figure}
  \centering
  \Large
  \scalebox{0.8}{\begin{tabular}{|c|c|l|}
  \hline
  $\vcenter{\hbox{\begin{axopicture}(60,60)(0,0)
\Line(0,35)(10,30)
    \Line(0,25)(10,30)
    \Arc(30,30)(20,0,360)
    \Line(60,35)(50,30)
    \Line(60,25)(50,30)
  \end{axopicture}}}$ & $A_{2}$ & $\int \ddk \frac{1}{k^2 (k - p_1 - p_2)^2}$  \\
  \hline
  $\vcenter{\hbox{\begin{axopicture}(60,60)(0,0)
\Line(0,35)(10,30)
    \Line(0,25)(10,30)
    \Arc(20,30)(10,0,360)
    \Arc(40,30)(10,0,360)
    \Line(60,35)(50,30)
    \Line(60,25)(50,30)
  \end{axopicture}}}$ & $A_{2}^2$ & $\int \ddk \frac{1}{k^2 (k - p_1 - p_2)^2}\int \ddl \frac{1}{l^2 (l - p_1 - p_2)^2}
  $  \\
  \hline
  $\vcenter{\hbox{\begin{axopicture}(60,60)(0,0)
\Arc(30,30)(20,0,360)
    \Line(10,30)(50,30)
    \Line(0,35)(10,30)
    \Line(0,25)(10,30)
    \Line(60,35)(50,30)
    \Line(60,25)(50,30)
  \end{axopicture}}}$ & $A_3$ & $\int \ddk\, \int\ddl \frac{1}{k^2 l^2 (k - l - p_1 - p_2)^2}$\\
  \hline
  $\vcenter{\hbox{\begin{axopicture}(60,60)(0,0)
\Arc(30,30)(20,0,360)
    \Line(30,50)(30,10)
    \Line(30,50)(60,52)
    \Line(30,10)(60,8)
    \Line(0,30)(10,30)
  \end{axopicture}}}$ & $A_4$ & $\int \ddk \int \ddl \frac{1}{k^2 l^2 (k - p_1 - p_2)^2 (k - l - p_1)^2} $\\
  \hline
  $\vcenter{\hbox{\begin{axopicture}(60,60)(0,0)
\Line(0,45)(30,45)
        \Line(0,15)(30,15)
\Line(10,45)(30,15)
    \Line(10,15)(30,45)
\Line(60,35)(50,30)
    \Line(60,25)(50,30)
    \Line(30,45)(50,30)
    \Line(30,15)(50,30)
  \end{axopicture}}}$ & $A_6$ &
  $\int \ddk \,\int \ddl \frac{1}{k^2 l^2 (k-p_1-p_2)^2 (k-l)^2 (k-l-p_2)^2 (l-p_1)^2} $ \\
  \hline
  \SetWidth{2.0}
  $\vcenter{\hbox{\begin{axopicture}(60,60)(0,0)
    \Arc(30,30)(20,0,360)
  \end{axopicture}}}$ & ${\rm TadP}_1$ & $\int \ddk \frac{1}{k^2-M^2}$ \\
  \hline
  \SetWidth{2.0}
  $\vcenter{\hbox{\begin{axopicture}(60,60)(0,0)
    \Arc(30,30)(20,0,360)
    \Line(10,30)(50,30)
  \end{axopicture}}}$ & ${\rm TadP}_2$ & $\int \ddk \int \ddl \frac{1}{l^2-M^2}\frac{1}{(l+k)^2-M^2} \frac{1}{k^2-M^2} $\\
  \hline
\end{tabular}
  }
\caption{List of master integrals. The thicker lines indicate the presence of a cutoff mass, $M$.}
\label{fig:masters}
\end{figure}
 The virtual two-loop vertex master integrals were first derived to order $\ep^0$ in refs.~\cite{Gonsalves:1983nq,vanNeerven:1985xr,Kramer:1986sr}.
We adopt the convenient forms given in \cite{Gehrmann:2005pd}.
The causality $i \varepsilon$ is understood in the following expressions for the integrands.
All but the crossed triangle graph $A_6$ can be expressed in terms of
Euler $\Gamma$-functions to all orders in $\ep$.
We recall the common factor,
\begin{equation}
\SG = \frac{(4\pi)^\ep}{16\pi^2 \, \Gamma(1-\ep)} \,,
\end{equation}
and the $d$-dependent measures,
\beq
\ddk = (\mu^2)^{\ep}\frac{d^dk}{(2 \pi)^d}\, ,\;\;\;
\ddl = (\mu^2)^{\ep}\frac{d^dl}{(2 \pi)^d}\, .
\eeq

\subsubsection{One-loop integrals}
At one loop we need
\beqn
    \label{eq:tadpole-1L}
    \frac{{\rm TadP}_1(\mUV^2)}{\mUV^2}
    &=& \frac{1}{\mUV^2} \int \ddk \frac{1}{k^2-\mUV^2} 
    = i \SG \left(\frac{\mu^2}{\mUV^2}\right)^{\ep}
    \frac{\Gamma(1+\ep)\Gamma(1-\ep)}{\ep (1-\ep)} \, , 
\eeqn
and    
\beq \label{A2}
A_{2} = \int \ddk \frac{1}{k^2 (k - p_1 - p_2)^2} 
= i \SG \left(\frac{\mu^2}{-s-i \varepsilon}\right)^{\ep}
\frac{\Gamma(1+\ep)\Gamma(1-\ep)^3}{\Gamma(2-2\ep)} \frac{1}{\ep} \,,
\eeq
where  $s = (p_1 + p_2)^2$.

\subsubsection{Two-loop integrals}
The first two-loop integral is~\cite{Davydychev:1995mq},
\begin{align}
\frac{{\rm TadP}_2(\mUV^2)}{\mUV^2}
    &= \frac{1}{\mUV^2} \int \ddk \int \ddl
        \frac{1}{l^2-\mUV^2}\frac{1}{(l+k)^2-\mUV^2} \frac{1}{k^2-\mUV^2}\nn\\
&= \SGsq \frac{\Gamma (1+\ep)^2 \Gamma (1-\ep)^2}{(1-\ep)(1-2 \ep)} \left(\frac{\mu^2}{\mUV^2}\right)^{2\ep} \Big[-\frac{3}{2\ep^2}-4 \zeta_2+\psi^\prime\left(\frac{1}{3}\right)+\Order(\ep)\Big] \, ,
\label{eq:tadp2-master-integral}
\end{align}
where the constant is obtained from the first derivative of the digamma
function, $\psi^\prime(\frac{1}{3})=10.0956$. Other two-loop integrals are taken from ref.~\cite{Gehrmann:2005pd}:
\begin{align}
\frac{1}{s} A_3 &= \frac{1}{s} \int \ddk \int \ddl 
\frac{1}{k^2 l^2 (k - l - p_1 - p_2)^2} \nn \\
&= \SGsq \left(\frac{\mu^2}{-s-i \varepsilon}\right)^{2\ep}
\frac{\Gamma(1+2\ep)\Gamma(1-\ep)^5}{\Gamma(3-3\ep)}
\frac{1}{2(1-2\ep)\ep} \,,
\label{A3}
\\
  A_4 &= \int \ddk \int \ddl
  \frac{1}{k^2 l^2 (k - p_1 - p_2)^2 (k - l - p_1)^2} \nn \\
&= \SGsq \left(\frac{\mu^2}{-s-i \varepsilon}\right)^{2 \ep}
\frac{\Gamma(1-2\ep)\Gamma(1+\ep)\Gamma(1-\ep)^4\Gamma(1+2\ep)}{\Gamma(2-3\ep)}
\frac{-1}{2(1-2\ep)\ep^2} \, ,
\label{A4}
\\
s^2 A_6 &= \int \ddk \,\int \ddl \frac{1}{k^2 l^2 (k-p_1-p_2)^2 (k-l)^2 (k-l-p_2)^2 (l-p_1)^2}\, .
\end{align}
An exact expression for $A_6$ to all orders in $\ep$ is given in ref.~\cite{Gehrmann:2005pd}.
In appendix \ref{Integralvalues} we give the expansion of all these integrals to the requisite order.

\subsection{Integrals of counterterms}
In the following sections we will provide explicit results for the
integrals of the counterterms present in the last two lines of
Eq.~\eqref{eq:twoloopmaster}, i.e. all terms except ${\cal M}^{(2)}$. 
We will decompose the UV counterterms into components according to the
number of UV limits that are taken,
$R_{UV}=R_{UV}^{{\rm double}}+R_{UV}^{{\rm single}}$, 
where the double and single UV operators have been described in
Section~\ref{sec:uvfinite}.
A guide mapping the elements of Eq.~\eqref{eq:twoloopmaster} to the following sections is shown in Table~\ref{tab:guide}.

\begin{table}
\centering
\renewcommand{\arraystretch}{1.5}
\begin{tabular}{|r|l|}
\hline
Contribution & Section \\
\hline
  ${\cal F}^{(2)} \left[ \mathbf P_1 \widetilde {\cal M}^{(0)} \mathbf P_1] \right]$ & \ref{sec:intf2} \\
 $R_{UV}^{{\rm double}} {\cal F}^{(2)} \left[ \mathbf P_1 \widetilde {\cal M}^{(0)} \mathbf P_1] \right]$ & \ref{sec:intf2doubleuv} \\
 $R_{UV}^{{\rm single}} {\cal F}^{(2)} \left[ \mathbf P_1 \widetilde {\cal M}^{(0)} \mathbf P_1] \right]$ & \ref{sec:intf2singleuv} \\
  $R_{UV}^{{\rm double}} {\cal M}^{(2)}$ & \ref{sec:intm2doubleuv}\\
  $R_{UV}^{{\rm single}} {\cal M}^{(2)}$ & \ref{sec:intm2singleuv} \\
  $(1 + R_{UV}) {\cal F}^{(1)} \left[ \mathbf P_1 \widetilde {\cal H}^{(1)} \mathbf P_1] \right]$ & \ref{sec:intiterated} \\
\hline
\end{tabular}
\renewcommand{\arraystretch}{1.0}
\caption{Sections where the integration of the integrands in Eq.~\eqref{eq:twoloopmaster} are presented.
\label{tab:guide}}
\end{table}
 \section{Integrated form-factor diagrams}
\subsection{$F^{(2)}$ diagrams}
\label{sec:intf2}
We perform the integration of the form-factor contributions diagram-by-diagram
in order to compare directly with the results in Ref.~\cite{Haindl:2022hcb},
as a cross-check of our procedure.  We leave the hard vertex function,
${\cal H}$, entirely arbitrary at this stage and denote it below by the
symbol $\boldT$.
Note that after integration we have the obvious symmetry relations, (c.f.~Fig.~\ref{fig:formfac}),
\beqn
F^{(2)}_2 = F^{(2)}_1,\;\;
F^{(2)}_4 = F^{(2)}_3,\;\;
F^{(2)}_7 = F^{(2)}_6.\;\;
\eeqn

Results for individual diagrams that appear in the Abelian theory are
given in Appendix~\ref{sec:f2}.
For the genuinely new non-Abelian diagram we find,  
\beqn
{F}_6^{(2)}[\boldT] &=& C_F N \Bigg\{
\Bigg[
  \left(\frac{1}{\ep^3}-\frac{15}{2\ep^2}+\frac{6}{\ep}-\frac{3}{2}-\ep+\Order(\ep^2)\right)
  \sunsetons  \nn \\
  &+&  \left(-\frac{1}{2\ep}-\frac{1}{2}+\Order(\ep^3)\right)  \triangle
\Bigg]\Gamma_1 [ \boldT ]
\nn\\
&+&\Bigg[\left(\frac{1}{\ep}+\frac{1}{2}+\ep+\Order(\ep^2)\right)\sunsetons
+\left(\frac{1}{8}+\frac{3}{16}\ep+\frac{9}{32}\ep^2+\Order(\ep^3)\right)\triangle\Bigg]\Gamma_2 [ \boldT ]\nn\\
&+&\Bigg[\left(-4-2\ep+\Order(\ep^2)\right)\sunsetons
+\left(-\frac{1}{2}\ep-\frac{3}{4}\ep^2+\Order(\ep^3)\right)\triangle\Bigg]\Gamma_3 [ \boldT ]
\Bigg\}\, ,
\eeqn
where $A_3$ and $A_4$ are the two-loop integrals, see Eqs.~\eqref{A3}
and~\eqref{A4}. The results for the gluon vacuum polarization diagrams are,
\beqn
{F}_9^{(2)}[\boldT] &=& C_F N \Bigg\{
\left(\frac{5}{3\ep}+\frac{16}{9}+\frac{5}{27}\ep+\frac{10}{81}\ep^2\right)\Gamma_1 [ \boldT ]\nn \\
&+&\left(-\frac{5}{12}-\frac{47}{72}\ep-\frac{431}{432}\ep^2\right)\Gamma_2 [ \boldT ]
+\left(\frac{5}{3}\ep+\frac{47}{18}\ep^2\right)\Gamma_3 [ \boldT ]+\Order(\ep^3)\Bigg\}\triangle\, , \\
{F}_{10}^{(2)}[\boldT] &=& C_F T_R \NF \Bigg\{
\left(-\frac{4}{3\ep}-\frac{8}{9}+\frac{20}{27}\ep+\frac{40}{81}\ep^2\right)\Gamma_1 [ \boldT ] \nn \\
&+&\left(\frac{1}{3}+\frac{7}{18}\ep+\frac{55}{108}\ep^2\right)\Gamma_2 [ \boldT ]
+\left(-\frac{4}{3}\ep-\frac{14}{9}\ep^2\right)\Gamma_3 [ \boldT ]+\Order(\ep^3)\,\Bigg\}\triangle\, .
\eeqn

Summing all the diagrams and inserting expressions for the loop integrals
yields the following decomposition for the form factor result,
\begin{align}\label{eq:ourF2}
\int \, \ddk \, \ddl \, F^{(2)}[\boldT]
&= \SGsq \left( -\frac{s}{\mu^2} \right)^{-2\ep}
\sum_{i=1}^{5} C^{F^{(2)}}_i(\ep)\,\Gamma_i [\boldT] + \mathcal{O}(\ep) \,,
\end{align}
where the $\ep$-dependent singular coefficients $C^{F^{(2)}}_i$ are
\begin{align}
C^{F^{(2)}}_1 =\;&
C_F^2 \Bigg[\frac{2}{\ep^4}+\frac{8}{\ep^3}+\frac{24}{\ep^2}
+\frac{1}{\ep}\left(68+6\zeta_2-20\zeta_3\right)+\frac{550}{3}+24\zeta_2- 78\zeta_3
-\frac{68}{5}\zeta_2^2\Bigg]\nn\\
&+
C_F N \Bigg[-\frac{11}{6\ep^3}+\frac{1}{\ep^2}\left(-\frac{199}{18}+\zeta_2\right)
+\frac{1}{\ep}\left(-\frac{1225}{27}-\frac{11}{3}\zeta_2+13\zeta_3\right)\nn\\
&\hspace{3cm}-\frac{12899}{81}-\frac{217}{9}\zeta_2+\frac{194}{3}\zeta_3+\frac{49}{5}\zeta_2^2\Bigg]\nn \\
&+C_F T_R \NF \Bigg[\frac{2}{3\ep^3}+\frac{34}{9\ep^2}
  +\frac{1}{\ep}\left(\frac{392}{27}+\frac{4}{3}\zeta_2\right)
+\left(\frac{4024}{81}+\frac{68}{9}\zeta_2-\frac{16}{3}\zeta_3\right)\Bigg], \\
C^{F^{(2)}}_2 =\;&
C_F^2 \Bigg[-\frac{1}{2\ep^3}-\frac{5}{2\ep^2}-\frac{10}{\ep}
-\frac{859}{24}-\frac{\zeta_2}{2}+7\zeta_3\Bigg] \nn\\
&+C_F N \Bigg[\frac{11}{24\ep^2}+\frac{539}{144\ep}+\frac{16403}{864}-4\zeta_3+\frac{17}{12}\zeta_2\Bigg]\nn\\
&+C_F T_R \NF \Bigg[-\frac{1}{6\ep^2}-\frac{37}{36\ep}-\frac{949}{216}-\frac{1}{3}\zeta_2\Bigg],\\[1em]
C^{F^{(2)}}_3 =\;&
C_F^2\Bigg[\frac{1}{\ep^2}+\frac{5}{\ep}+20+4\zeta_2\Bigg]
+C_F N\Bigg[-\frac{11}{6\ep}-\frac{503}{36}-2\zeta_2\Bigg]
+C_F T_R \NF \Bigg[\frac{2}{3\ep}+\frac{37}{9}\Bigg],
\end{align}
\begin{align}
C^{F^{(2)}}_4 =\;&
C_F^2\Bigg[\frac{1}{32\ep^2}+\frac{17}{64\ep}+\frac{557}{384}-\frac14\zeta_3-\frac{1}{16}\zeta_2\Bigg]
+C_F N\Bigg[-\frac{1}{32\ep}-\frac{59}{192}+\frac18\zeta_3\Bigg],
\\[1em]
C^{F^{(2)}}_5 =\;&
C_F^2\Bigg[-\frac{1}{8\ep}-\frac{17}{16}\Bigg]
+C_F N\Bigg[\frac{1}{8}\Bigg].
\end{align}
The $C_F^2$ portions of these results agree with Ref.~\cite{Haindl:2022hcb}, after accounting for the different overall
normalization in our Eq.~\eqref{eq:ourF2}.  Note that we can trade between the
different overall normalization factors according to,
\beqn
S_\Gamma &=& \frac{(4\pi)^\epsilon}{16\pi^2}
 \, e^{-\epsilon \gamma_E} \, \frac{e^{\epsilon \gamma_E}}{\Gamma(1-\epsilon)} \nn \\
 &=& \frac{(4\pi)^\epsilon}{16\pi^2}
 \, e^{-\epsilon \gamma_E} \left( 1 - \frac{\zeta_2}{2} \epsilon^2
  - \frac{\zeta_3}{3} \epsilon^3  + \frac{\zeta_2^2}{40} \epsilon^4
  + {\cal O}(\epsilon^5) \right) \,.
\label{eq:normfactor}
\eeqn
This factor represents a consistent overall normalization difference between our results and those of
Ref.~\cite{Haindl:2022hcb}.

Replacing the gamma string $\boldT$ with $\gamma^\mu$ we recover the standard unrenormalized two-loop QCD form factor
for the quark~\cite{Gehrmann:2005pd}.
For the final result of our calculation we compute the quantity
${\cal F}^{(2)} [ \mathbf P_1 \widetilde {\cal M}^{(0)} \mathbf P_1 ]$ by using the above expression and
replacing the spinor strings $\Gamma_i[\mathbf P_1 \widetilde {\cal M}^{(0)} \mathbf P_1]$ with combinations of
$\Gamma_j[\widetilde {\cal M}^{(0)}]$ according to Eq.~\eqref{eq:P1TP1decomp}. We do not report the results of this
exercise here.

\subsection{Double-UV limit of $F^{(2)}$}
\label{sec:intf2doubleuv}
\newcommand{\Tad}[1]{\ensuremath{\mathrm{Tadp}_{#1}}}

Summing all the diagrams, given individually in Appendix~\ref{sec:doubleuvf2}, we find,
\begin{eqnarray}
\mathcal{R}_{\mathrm{UV}}^{\mathrm{double}}F^{(2)} [\boldT]
&=&  \left(\frac{\mUV^2}{\mu^2}\right)^{-2\ep} S_\Gamma^2 \, \Biggl\{ \Gamma_1[\boldT]\, \Biggl[ \frac{C_F}{N} \left(
-\frac{2}{3} + \frac{2}{\ep} + \frac{64}{9}\zeta_2 - \frac{16}{9}\psi^\prime\!\left(\frac{1}{3}\right)
\right) + \frac{C_F N}{3} \Biggr] \nonumber\\
&+&\Gamma_2[\boldT]\, \Biggl[ C_F T_R \NF \left(
-\frac{1}{6\ep^2} + \frac{5}{36\ep} + \frac{11}{216}
- \frac{5}{27}\zeta_2 - \frac{1}{27}\psi^\prime\!\left(\frac{1}{3}\right)
\right) \nonumber\\
&+& \frac{C_F}{N} \left(
-\frac{19}{48} - \frac{3}{4\ep}
- \frac{8}{3}\zeta_2 + \frac{2}{3}\psi^\prime\!\left(\frac{1}{3}\right)
\right) \\
&+& C_F N \left(
-\frac{79}{864} + \frac{11}{24\ep^2} - \frac{31}{144\ep}
+ \frac{55}{108}\zeta_2 + \frac{11}{108}\psi^\prime\!\left(\frac{1}{3}\right)
\right) \Biggr] \nonumber\\
&+&\Gamma_4[\boldT]\, \Biggl[ \frac{C_F}{N} \left(
\frac{13}{256} - \frac{1}{64\ep^2} + \frac{5}{128\ep}
+ \frac{3}{32}\zeta_2 - \frac{1}{32}\psi^\prime\!\left(\frac{1}{3}\right)
\right) \nonumber\\
&+& C_F N \left(
-\frac{1}{256} + \frac{1}{64\ep^2} - \frac{1}{128\ep}
+ \frac{5}{288}\zeta_2 + \frac{1}{288}\psi^\prime\!\left(\frac{1}{3}\right)
\right) \Biggr]
+\Order(\ep)\Biggr\} \,.\nn
\end{eqnarray}
For the integrated counterterms we evaluate this with
$\boldT = \mathbf P_1 \widetilde {\cal M}^{(0)} \mathbf P_1$, as before.
Taking the limit $C_F N \to 0, C_F T_R\to 0, C_F/N \to -2 \times 1/4 = -1/2$ allows a comparison
with the double UV terms specified in Eq.~(I.68) of ref.~\cite{Haindl:2022hcb}. Apart from
an overall sign, we reproduce Eqs.~(I.74)--(I.78).

\subsection{Single-UV limit of $F^{(2)}$}
\label{sec:intf2singleuv}

Summing the results for all the diagrams, given individually in Appendix~\ref{sec:singleuvf2},
and expanding the integrals appropriately we find,
\begin{eqnarray} \label{SingleF2integrated}
\mathcal{R}_{\mathrm{UV}}^{\mathrm{single}}F^{(2)} [\boldT]
&=&  \left(\frac{\mUV^2}{\mu^2}\right)^{-\ep}\left(-\frac{s}{\mu^2}\right)^{-\ep} S_\Gamma^2 \, \Biggl\{ \nonumber \\
&+& \Gamma_1[\boldT] \Biggl[ C_F N \left(\frac{4856}{81}+\frac{22}{3\epsilon^3}+\frac{134}{9\epsilon^2}+\frac{808}{27\epsilon}-\frac{44}{3} \zeta_3+\frac{22 \zeta_2}{3\epsilon}+\frac{134}{9} \zeta_2\right) \nonumber \\
&+& C_F T_R \NF \left(-\frac{1312}{81}-\frac{8}{3\epsilon^3}-\frac{40}{9\epsilon^2}-\frac{224}{27\epsilon}+\frac{16}{3} \zeta_3-\frac{8 \zeta_2}{3\epsilon}-\frac{40}{9} \zeta_2\right) \Biggr] \nonumber \\
&+&\Gamma_2[\boldT] \Biggl[ \frac{C_F}{N} \left(-2-\frac{1}{4\epsilon^3}-\frac{1}{2\epsilon^2}-\frac{1}{\epsilon}+\frac{1}{2} \zeta_3-\frac{\zeta_2}{4\epsilon}-\frac{1}{2} \zeta_2\right) \nonumber \\
&+& C_F N \left(-\frac{122}{27}+\frac{1}{4\epsilon^3}-\frac{5}{12\epsilon^2}-\frac{16}{9\epsilon}-\frac{1}{2} \zeta_3+\frac{\zeta_2}{4\epsilon}-\frac{5}{12} \zeta_2\right) \nonumber \\
&+& C_F T_R \NF \left(\frac{52}{27}+\frac{1}{3\epsilon^2}+\frac{8}{9\epsilon}+\frac{1}{3} \zeta_2\right) \Biggr] \nonumber \\
&+&\Gamma_3[\boldT] \Biggl[ 
   C_F N \left(\frac{50}{9}+\frac{11}{6\epsilon}\right)
 + C_F T_R \NF \left(-\frac{16}{9}-\frac{2}{3\epsilon}\right) \Biggr] \nonumber \\
&+&\Gamma_4[\boldT] C_F^2 \left(-\frac{7}{16}-\frac{1}{16\epsilon^2}-\frac{3}{16\epsilon}-\frac{1}{16} \zeta_2\right) \nonumber \\
&+&\Gamma_5[\boldT] C_F^2 \left(\frac{3}{8}+\frac{1}{8\epsilon}\right) \Biggr\} \, .
\end{eqnarray}
For the integrated counterterms we evaluate this with
$\boldT = \mathbf P_1 \widetilde {\cal M}^{(0)} \mathbf P_1$, as before.
Again we can take the limit $C_F N \to 0, C_F T_R\to 0, C_F/N \to -2 \times 1/4 = -1/2, C_F^2 \to 1/4$ to compare
with the single UV terms specified in Eq.~(I.68) of ref.~\cite{Haindl:2022hcb}. Apart from
an overall sign, we reproduce Eqs.~(I.69)--(I.73) up to a constant term in Eq.~(I.70) which we find should be
$-1$ instead of $+1$.
 \section{Integrated UV counterterms for diagrams}

\subsection{Double-UV contributions}
\label{sec:intm2doubleuv}

The double UV limit of the diagrams is simple to compute
diagram-by-diagram, using the expansions in Eq.~(\ref{eq:uvlimit}).
It factorizes onto the leading order amplitude.  We find,
\beqn
\mathcal{R}_{\mathrm{UV}}^{\mathrm{double}}M^{(2)} &=& C_F M^{(0)} \Biggl\{ \nn \\
      &&C_F\left[\frac{\TadP_2}{\mUV^2}\left(-\frac{65}{27}+\frac{3511}{162}\epsilon-\frac{18205}{324}\epsilon^2\right)
            +\frac{\TadP_1^2}{\mUV^4} \left(\frac{28}{9}-\frac{1493}{54}\epsilon+\frac{7513}{108}\epsilon^2\right)\right] \nn \\ 
      &+&N\left[\frac{\TadP_2}{\mUV^2}\left(-\frac{5}{27}-\frac{665}{162}\epsilon+\frac{16273}{972}\epsilon^2\right)
            +\frac{\TadP_1^2}{\mUV^4} \left(-\frac{14}{9}+\frac{817}{54}\epsilon-\frac{13493}{324}\epsilon^2\right)\right] \nn \\ 
      &+&T_R N_f\left[\frac{\TadP_2}{\mUV^2}\left(-\frac{20}{27}+\frac{194}{81}\epsilon-\frac{449}{243}\epsilon^2\right)
                +\frac{\TadP_1^2}{\mUV^4} \left(\frac{16}{9}-\frac{154}{27}\epsilon+\frac{493}{81}\epsilon^2\right)\right]
      \Biggr\}\, . \nn \\
\eeqn
Inserting the results for the integrals this becomes,
\beqn
\mathcal{R}_{\mathrm{UV}}^{\mathrm{double}}M^{(2)} &=&
 C_F S_\Gamma^2 \left(\frac{\mUV^2}{\mu^2}\right)^{-2\ep} M^{(0)} \Biggl\{
 C_F \left[\frac{1}{2\epsilon^2}-\frac{1}{4\epsilon}-\frac{833}{72}+\frac{287}{27} \zeta_2-\frac{65}{27} \psi^\prime\left(\frac{1}{3}\right) \right]
\nn \\ 
 &+&N \left[\frac{11}{6\epsilon^2}-\frac{181}{36\epsilon}+\frac{2453}{216}+\frac{119}{27} \zeta_2-\frac{5}{27} \psi^\prime\left(\frac{1}{3}\right) \right]
\nn \\
 &+&T_R N_f \left[-\frac{2}{3\epsilon^2}+\frac{17}{9\epsilon}-\frac{13}{54}+\frac{44}{27} \zeta_2-\frac{20}{27} \psi^\prime\left(\frac{1}{3}\right) \right]
+\Order(\ep)      \Biggr\} \, .
\eeqn

\subsection{Single-UV contributions}
\label{sec:intm2singleuv}

As discussed extensively in Section~\ref{sec:uvfiniteoneloop}, at 1-loop we find,
\beq
\Ruv M^{(1)} = - \widetilde{Z}_1^{(1)} \left( \frac{2}{d-2}\right) M^{(0)}
 = - \bar{Z}_1^{(1)} M^{(0)} \, ,
\eeq
where $\widetilde{Z}_1^{(1)}$ and $\bar{Z}_1^{(1)}$ have been given in Eqs.~\eqref{Z1tilde}
and~\eqref{Z1tilde2} respectively.
At 2-loop the result factorizes onto the 1-loop amplitude and we have,
\beqn
\Ruv^{{\rm single}} M^{(2)} &=& - \frac{\bar{Z}_1^{(1)}}{C_F} 
 \Biggl[ C_F + \frac{(11 N-4 T_R \NF)}{(d-1)} - \frac{4N(d-4)}{(d-1)(d-2)} \Biggr] M^{(1)} \\
 &=& - \frac{\bar{Z}_1^{(1)}}{C_F} 
 \Biggl[ C_F + \frac{(11 N-4 T_R \NF)}{3} \nn \\
 && \qquad \quad + \frac{(d-4)\left( N(10-11d) + 4(d-2) T_R \NF \right)}{3(d-1)(d-2)} \Biggr] M^{(1)} \, .
\label{eq:singleuvM2}
\eeqn
The final expression contains pure pole terms multiplying $M^{(1)}$, in a form that will immediately
combine with other contributions. The remainder does not contribute additional pole
terms beyond those already present in $M^{(1)}$.

 \section{Integrated iterated piece}
\label{sec:intiterated}

We write the result for the iterated term in the spirit of Appendix I.3.2
of Ref.~\cite{Haindl:2022hcb} as,\footnote{Note that this equation corrects
a sign error in Eq. (I.91) of Ref.~\cite{Haindl:2022hcb}, with 
the sign of the first set of terms on the right-hand side flipped.}
\beqn
(1 + R_{UV}) F^{(1)} \left[ \mathbf P_1 \widetilde H^{(1)} \mathbf P_1] \right]
 &=& - 4 C_F^2 \SGsq \sum_{i=1}^5 \Biggl[
 \left(\frac{\mUV^2}{\mu^2}\right)^{-2\ep} C_{1,i}^{(0)}(\ep)
+\left(-\frac{s}{\mu^2}\right)^{-2\ep} C_{2,i}^{(0)}(\ep) \nn \\
&&+\left(\frac{\mUV^2}{\mu^2}\right)^{-\ep} \left(-\frac{s}{\mu^2}\right)^{-\ep} C_{3,i}^{(0)}(\ep)
 \Biggr] \Gamma_i[\widetilde M^{(0)}] \label{eq:iterated}\\
 &-& 2 C_F \SG  \sum_{i=1}^3 \Biggl[
 \left(\frac{\mUV^2}{\mu^2}\right)^{-\ep} C_{1,i}^{(1)}(\ep)
+\left(-\frac{s}{\mu^2}\right)^{-\ep} C_{2,i}^{(1)}(\ep)
 \Biggr] \Gamma_i[\widetilde M^{(1)}] \nn
  \eeqn
The coefficients in these equations that multiply tree-level spinor strings are,
\beqn
C_{1,1}^{(0)}(\ep) &=& \frac{1}{\ep^2}+2 \zeta_2 +\left[\frac{3}{2\ep}\right] +{\cal O}(\ep) \, ,\\
C_{1,2}^{(0)}(\ep) &=& \frac{1}{2\ep^2}+\zeta_2 +\left[-\frac{3}{16 \ep^2}+\frac{1}{16 \ep}\right]+{\cal O}(\ep) \, ,\\
C_{1,3}^{(0)}(\ep) &=& -\frac{1}{\ep^2}-2 \zeta_2 +\left[-\frac{1}{\ep}+\frac{1}{2}\zeta_2-\frac{3}{4}\right]+{\cal O}(\ep) \, , \\
C_{1,4}^{(0)}(\ep) &=& \frac{1}{64\ep^2}+\frac{1}{32} \zeta_2 +\left[-\frac{3}{32} \zeta_2 + \frac{1}{32}\right]+{\cal O}(\ep) \, , \\
C_{1,5}^{(0)}(\ep) &=& -\frac{1}{8\ep^2}-\frac{1}{4} \zeta_2 +\left[\frac{1}{16 \ep^2}+\frac{1}{16 \ep}\right]+{\cal O}(\ep) \, , \\
C_{2,1}^{(0)}(\ep) &=& \frac{1}{\ep^4}+\frac{2}{\ep^3}+\frac{4}{\ep^2}+\frac{1}{\ep} (8-4 \zeta_3)-\frac{12}{5} \zeta_2^2-8 \zeta_3+\frac{65}{4}+{\cal O}(\ep) \, , \\
C_{2,2}^{(0)}(\ep) &=& -\frac{1}{4\ep^3}-\frac{3}{4 \ep^2}-\frac{11}{8\ep}+\zeta_3-\frac{3}{2}+{\cal O}(\ep) \, , \\
C_{2,3}^{(0)}(\ep) &=& \frac{1}{\ep^3}+\frac{4}{\ep^2}+\frac{23}{2\ep}-4 \zeta_3+29+{\cal O}(\ep) \, , \\
C_{2,4}^{(0)}(\ep) &=& \frac{1}{64\ep^2}+\frac{3}{32 \ep}+\frac{23}{64}+{\cal O}(\ep) \, , \\
C_{2,5}^{(0)}(\ep) &=& -\frac{1}{8\ep^2}-\frac{3}{4 \ep}-\frac{23}{8}+{\cal O}(\ep) \, , \\
\eeqn\beqn
C_{3,1}^{(0)}(\ep) &=&  \frac{2}{\ep^3}+\frac{2}{\ep^2}+(3+2 \zeta_2)\frac{1}{\ep}+2 \zeta_2-4 \zeta_3+5 \nn \\
                       && +\left[-\frac{1}{2\ep^3}-(1+2 \zeta_2)\frac{1}{4\ep}+\frac{3}{2} \zeta_2+\zeta_3\right]+{\cal O}(\ep) \, , \\
C_{3,2}^{(0)}(\ep) &=&  \frac{1}{4\ep^3}-\frac{1}{2 \ep^2}-(15-2 \zeta_2)\frac{1}{8\ep}-\frac{1}{2} \zeta_2-\frac{1}{2}\zeta_3-\frac{37}{8} \nn \\
                       && +\left[\frac{1}{16 \ep^2}+\frac{1}{8\ep}-\frac{3}{8} \zeta_2+\frac{1}{16} \zeta_2+\frac{1}{8}\right]+{\cal O}(\ep) \, , \\
C_{3,3}^{(0)}(\ep) &=&  -\frac{1}{\ep^3}+\frac{\left(3-2 \zeta_2\right)}{2\ep}+2 \zeta_3+\frac{9}{2}\ \nn \\
                       && +\left[-\frac{1}{4\ep^2}-\frac{1}{2\ep}-\frac{1}{4} \zeta_2 -1 \right] +{\cal O}(\ep) \, ,\\
C_{3,4}^{(0)}(\ep) &=&  -\frac{1}{32\ep^2}-\frac{3}{32\ep}-\frac{7}{32}-\frac{1}{32} \zeta_2 +{\cal O}(\ep) \, ,\\
C_{3,5}^{(0)}(\ep) &=&  \frac{1}{4\ep^2}+\frac{3}{4\ep}+\frac{7}{4}+\frac{1}{4} \zeta_2+{\cal O}(\ep) \, .
\eeqn
After compensating for the different overall normalization factor (c.f. Eq.~\eqref{eq:normfactor}) in Eq.~\eqref{eq:iterated},
the above results for $C_{2,i}^{(0)}(\ep)$ are in agreement with those of ref.~\cite{Haindl:2022hcb}.
However, in our treatment,
$C_{1,i}^{(0)}(\ep)$ and $C_{3,i}^{(0)}(\ep)$ contain additional contributions --
originating from the UV limit of the diagrams in $\widetilde H^{(1)}$ -- that have been
accounted for in a different way in Ref.~\cite{Haindl:2022hcb}.  These terms are separated out, appearing in square
brackets, in the above expressions. 

The coefficients of one-loop spinor structures in Eq.~(\ref{eq:iterated}) are given by,
\beqn
C_{1,1}^{(1)}(\ep) &=& \frac{1}{\ep}+\zeta_2 \ep +{\cal O}(\ep^3) \, , \label{eq:C111}\\
C_{1,2}^{(1)}(\ep) &=& \frac{1}{8\ep}+\frac{\zeta_2}{8} \ep +{\cal O}(\ep^3) \, ,\\
C_{1,3}^{(1)}(\ep) &=& -\frac{1}{2\ep}-\frac{\zeta_2}{2} \ep+{\cal O}(\ep^3) \, ,\\
C_{2,1}^{(1)}(\ep) &=& \frac{1}{\ep^2}+\frac{1}{\ep}+\frac{3}{2}+\frac{5}{2} \ep-2 \zeta_3 \ep
 +\left(\frac{9}{2}-2 \zeta_3-\frac{6}{5} \zeta_2^2\right) \ep^2 +{\cal O}(\ep^3) \, ,\\
C_{2,2}^{(1)}(\ep) &=& -\frac{1}{8\ep}-\frac{3}{8}-\frac{7}{8} \ep+\left(-\frac{15}{8}+\frac{1}{4} \zeta_3\right) \ep^2+{\cal O}(\ep^3) \, , \\
C_{2,3}^{(1)}(\ep) &=& \frac{1}{2\ep}+\frac{3}{2}+\frac{7}{2} \ep+\left(\frac{15}{2}-\zeta_3\right) \ep^2+{\cal O}(\ep^3) \, \label{eq:C123} .
\eeqn
After accounting for the differing normalization, Eq.~\eqref{eq:normfactor}, these coefficients are again in agreement with those reported in ref.~\cite{Haindl:2022hcb}.
However, since $\Gamma_i[\widetilde M^{(1)}]$ contain $1/\ep^2$ factors, in Eqs.~\eqref{eq:C111}--\eqref{eq:C123} we have expanded the results up to ${\cal O}(\ep^2)$ in order to
capture all finite contributions.
 \section{Finite remainder}

\subsection{Catani formula for pole structure}
We write the result for the unrenormalized two-loop amplitude $M^{(2)}$ as,
\begin{equation}
M^{(2)} = H^{(2)} - H^{(2)}_{ct} \;,
\end{equation}
where $H^{(2)}$ is the result of the numerical integration of the locally-finite
integrand ${\cal H}^{(2)}$ given in Eq.~\eqref{eq:twoloopmaster} and
the integrated counterterms are,
\begin{equation}
H^{(2)}_{ct} = R_{UV} M^{(2)}
 - (1 + R_{UV}) F^{(2)} \left[ \mathbf P_1 \widetilde M^{(0)} \mathbf P_1] \right]
 - (1 + R_{UV}) F^{(1)} \left[ \mathbf P_1 \widetilde H^{(1)} \mathbf P_1] \right] \, .
\end{equation}
At this point we renormalize the amplitudes in the standard ${\overline {\rm MS}}$ 
scheme by replacing the unrenormalized coupling with the renormalized one
as follows~\cite{Catani:1998bh},
\beq
\as^u \;\mu_0^{2\ep} \;S_{\ep} = \as(\mu^2) \;\mu^{2\ep} 
\left[ 1 -  \as(\mu^2) \;\frac{\beta_0}{\ep} + {\cal O}(\as^2(\mu^2)) \right] \;\;,
\eeq 
where $\mu_0$ is the dimensional-regularization scale, $\beta_0$ is the
first coefficient of the QCD beta function,
\beq
\beta_0 = \frac{11 N - 4 T_R \NF}{12\pi} \;\;, \;\; \;\;\;\;
\eeq
and $S_{\ep} = (4\pi)^\ep e^{-\ep \gamma_E} \;\;$.
After renormalization of the strong coupling the renormalized amplitudes are
related to the unrenormalized ones by,
\beq
M^{(1, {\rm ren})} = \frac{M^{(1)}}{S_\ep} \,, \qquad
M^{(2, {\rm ren})} = \frac{M^{(2)}}{S_\ep^2}
  - \frac{1}{8\pi^2} \frac{1}{\ep}
  \left( \frac{11N}{6} - \frac{2 T_R \NF}{3} \right) \frac{M^{(1)}}{S_\ep} \,.
\eeq
We then find that the result for the renormalized two-loop amplitude is,
\begin{eqnarray}
M^{(2, {\rm ren})} &=& H^{(2)} - \frac{H^{(2)}_{ct}}{S_\ep^2} - \frac{1}{8\pi^2}
 \frac{1}{\ep} \left( \frac{11N}{6} - \frac{2 T_R \NF}{3} \right)
 \frac{M^{(1)}}{S_\ep} \\
 &=& H^{(2)} + \frac{1}{8\pi^2} \, {\bom I}^{(1)} M^{(1, {\rm ren})}
   + \left(\frac{1}{8\pi^2}\right)^2 {\bom I}^{(2)} M^{(0)}
+ M^{(2)}_{{\rm fin}} \;.
\end{eqnarray}
The poles are expressed in a form that immediately reproduces the formulae of Catani,
with the overall factors of $(8 \pi^2)$ resulting from our expansion
in powers of $g$ in Eq.~\eqref{eq:pertexp} rather than Catani's $\as/(2\pi)$.
The exact form of the insertion operators ${\bom I}^{(1)}$ and ${\bom I}^{(2)}$
are given in Appendix~\ref{sec:catani}.

It is instructive to see how the Catani pole structure emerges from the individual
contributions.  As an illustrative exercise, we will focus on the contributions proportional
to the insertion operator ${\bom I}^{(1)}$ and the one-loop matrix element $M^{(1)}$.
The first contribution arises from the single-UV term given in Eq.~\eqref{eq:singleuvM2}, from
which we find,
\beqn
- \frac{R_{UV} M^{(2)}}{S_\ep^2} &\supset& \frac{\widetilde{Z}_1^{(1)}}{C_F} 
 \Biggl[ C_F + \frac{(11 N-4 T_R \NF)}{3} + {\cal O}(\ep) 
   \Biggr] \frac{M^{(1)}}{S_\ep^2} \\
   &=& \frac{\SG}{S_\ep} \frac{1}{\ep} \left( -\frac{s}{\mu^2} \right)^{-\ep} 
 \Biggl[ C_F + \frac{(11 N-4 T_R \NF)}{3} + {\cal O}(\ep) 
   \Biggr] \frac{M^{(1,{\rm ren})}}{S_\ep}
\label{eq:M1cont1}
\eeqn
The second contribution comes from the iterated piece presented in Section~\ref{sec:intiterated}.
The combination of the $C^{(1)}_{i,j}$ coefficients for $j=2$ and $j=3$ leads ultimately to
poles proportional to $M^{(0)}$ and finite remainders (see Eq.~\eqref{eq:Gam23combo} below).
From the $C^{(1)}_{i,1}$ coefficients we find,
\beqn
\frac{(1 + R_{UV}) F^{(1)} \left[ \mathbf P_1 \widetilde H^{(1)} \mathbf P_1] \right] }{S_\ep^2}
 &\supset&
 - 2 C_F \SG  \Biggl[
 \left(\frac{\mUV^2}{\mu^2}\right)^{-\ep} \frac{1}{\ep}
+\left(-\frac{s}{\mu^2}\right)^{-\ep} \left(\frac{1}{\ep^2} + \frac{1}{\ep} \right)
  + {\cal O}(\ep^0) \Biggr] \frac{M^{(1)}}{S_\ep^2} \nn \\
 &=& - \frac{\SG}{S_\ep} \left(-\frac{s}{\mu^2}\right)^{-\ep} C_F \Biggl[
 \frac{2}{\ep^2} + \frac{4}{\ep} + {\cal O}(\ep^0) \Biggr] M^{(1,{\rm ren})}\, .
\label{eq:M1cont2}
\eeqn
Finally, the renormalization term contributes as,
\beq
 - \frac{1}{8\pi^2} \frac{1}{\ep} \left( \frac{11N}{6} - \frac{2 T_R \NF}{3} \right)
 \frac{M^{(1)}}{S_\ep}
= - \frac{\SG}{S_\ep} \frac{1}{\ep} \left( \frac{11N}{3} - \frac{4 T_R \NF}{3} \right)
 \frac{M^{(1)}}{S_\ep}  + {\cal O}(\ep^0)\, .
\label{eq:M1cont3}
\eeq
Adding these three contributions together, we see that the term proportional to $\beta_0$
cancels between Eqs.~\eqref{eq:M1cont1} and~\eqref{eq:M1cont3}, while the remaining term
in Eqs.~\eqref{eq:M1cont1} combines with Eq.~\eqref{eq:M1cont2} to yield the familiar form
of ${\bom I}^{(1)}$ given in Eq.~\eqref{eq:CataniIqq1},  
\beqn
&&- \frac{\SG}{S_\ep} \left(-\frac{s}{\mu^2}\right)^{-\ep} C_F \Biggl[
 \frac{2}{\ep^2} + \frac{3}{\ep} + {\cal O}(\ep^0) \Biggr] M^{(1,{\rm ren})} \nn \\
&=& \frac{1}{8\pi^2} \frac{e^{\ep \gamma_E}}{\Gamma(1-\ep)} \left(-\frac{s}{\mu^2}\right)^{-\ep} C_F \Biggl[
 -\frac{1}{\ep^2} - \frac{3}{2\ep} + {\cal O}(\ep^0) \Biggr] M^{(1,{\rm ren})}\, .
\eeqn

\subsection{Result for finite remainder}
In order to specify the finite remainder $M^{(2)}_{{\rm fin}}$ it is useful to
introduce a decomposition of the 1-loop amplitudes,
\begin{eqnarray}
\Gamma_1[M^{(1)}] &=& C_F S_\Gamma \left\{\left(
 -\frac{2}{\epsilon^2} - \frac{3}{\epsilon} \right) \left(-\frac{s}{\mu^2}\right)^{-\ep} 
 \, \Gamma_1[M^{(0)}] + \aone \right\},
\label{eq:Gam1}
 \\
\Gamma_2[M^{(1)}] - 4\Gamma_3[M^{(1)}] &=& C_F S_\Gamma \Biggl\{\left(
 -\frac{2}{\epsilon^2} - \frac{3}{\epsilon} \right) \left(-\frac{s}{\mu^2}\right)^{-\ep} 
 \, \left(\Gamma_2[M^{(0)}] - 4\Gamma_3[M^{(0)}]\right) \nn \\
 && \qquad \quad + \atwothree \Biggr\} \, .
\label{eq:Gam23combo}
\end{eqnarray} 
The finite contributions $\aone$ and $\atwothree$ are too lengthy to reproduce here but
are standard 1-loop contributions ($\aone$ is the finite term in the 
usual 1-loop matrix element).  We then decompose the finite remainder in terms
of color factors,
\begin{equation}
M^{(2)}_{{\rm fin}} = C_F S_\Gamma^2 \left[
  \left( \frac{11N}{6} - \frac{2 T_R \NF}{3} \right) M^{(2)}_{{\rm fin},\beta_0}
  + N \, M^{(2)}_{{\rm fin},N} + C_F \, M^{(2)}_{{\rm fin},C_F}
\right] \,.
\label{eq:M2fin}
\end{equation}
The various contributions are,
\begin{eqnarray}
M^{(2)}_{{\rm fin},\beta_0} &=&
   \ln^2\left(\frac{\mUV^2}{-s}\right) \left(2 \Gamma_1[M^{(0)}]-\Gamma_3[M^{(0)}]\right)
  -\ln\left(\frac{\mUV^2}{-s}\right) \left(2 \Gamma_1[M^{(0)}]+7 \Gamma_3[M^{(0)}]\right)
  \nn \\ &&
  -\ln\left(\frac{\mUV^2}{\mu^2}\right) 2 \aone
  -\Biggl[\left(\frac{1303}{108}-\frac{1}{3} \zeta_3+\frac{11}{9} \zeta_2+\frac{4}{9} \psi^\prime\left(\frac{1}{3}\right) \right) \Gamma_1[M^{(0)}]
  \nn \\ &&
    +\frac{2}{3} \aone
    +\left(\frac{29}{2}+\frac{10}{9} \zeta_2+\frac{2}{9} \psi^\prime\left(\frac{1}{3}\right)\right) \Gamma_3[M^{(0)}] \Biggr]\, ,
\\
M^{(2)}_{{\rm fin},N} &=&
  \ln\left(\frac{\mUV^2}{-s}\right) \left(-4 \left(2 \Gamma_1[M^{(0)}]-\Gamma_3[M^{(0)}]\right)\right)
  \nn \\ &&
  +\Biggl[\left(-\frac{4601}{108}+44 \zeta_3+\frac{23}{9} \zeta_2+\frac{93}{10} \zeta_2^2-\frac{8}{9} \psi^\prime\left(\frac{1}{3}\right)\right) \Gamma_1[M^{(0)}]
     +\frac{4}{3} \aone
  \nn \\ &&
   +\left(\frac{52}{3}-4 \zeta_3-\frac{82}{9} \zeta_2+\frac{16}{9} \psi^\prime\left(\frac{1}{3}\right)\right) \Gamma_3[M^{(0)}] \Biggr] \, ,
\\
M^{(2)}_{{\rm fin},C_F} &=&
   \ln\left(\frac{\mUV^2}{-s}\right) \left(18 \left(2 \Gamma_1[M^{(0)}]-\Gamma_3[M^{(0)}]\right)
               +\aone+\frac{1}{4}\atwothree \right)	     
  \nn \\ &&
  +\Biggl[\left(\frac{8351}{72}-70 \zeta_3-\frac{1049}{27} \zeta_2-\frac{44}{5} \zeta_2^2+\frac{296}{27} \psi^\prime\left(\frac{1}{3}\right)\right) \Gamma_1[M^{(0)}]
    -4 \aone
  \nn \\ &&
   -\left(\frac{199}{3}-20 \zeta_3-\frac{92}{3} \zeta_2+\frac{14}{3} \psi^\prime\left(\frac{1}{3}\right)\right) \Gamma_3[M^{(0)}]
    +\frac{3}{4} \atwothree \Biggr]\, .
\end{eqnarray}

 \section{Projection onto tensor structures}
In order to compare with the analytic calculation performed
in ref.~\cite{Gehrmann:2015ora} we perform the projection
onto the ten independent tensor structures presented in that paper.
Following ref.~\cite{Gehrmann:2015ora} we take the structures:
\begin{align}
&T_1^{\mu \nu} =  \bar{u}(p_2)\, \slsh{q}_1 u(p_1)\, p_1^\mu p_1^\nu\,, \qquad
T_2^{\mu \nu} =  \bar{u}(p_2)\, \slsh{q}_1 u(p_1)\, p_1^\mu p_2^\nu\,, \nonumber \\
&T_3^{\mu \nu} =  \bar{u}(p_2)\, \slsh{q}_1 u(p_1)\, p_2^\mu p_1^\nu\,, \qquad
T_4^{\mu \nu} =  \bar{u}(p_2)\, \slsh{q}_1 u(p_1)\, p_2^\mu p_2^\nu\,, \nonumber \\
&T_5^{\mu \nu} =  \bar{u}(p_2)\, \gamma^\mu u(p_1)\, p_1^\nu \,, \qquad \hspace{0.32cm}
T_6^{\mu \nu} =  \bar{u}(p_2)\, \gamma^\mu u(p_1)\, p_2^\nu\,,\nonumber \\
&T_7^{\mu \nu} =  \bar{u}(p_2)\, \gamma^\nu u(p_1)\, p_1^\mu \,, \qquad \hspace{0.32cm}
T_8^{\mu \nu} =  \bar{u}(p_2)\, \gamma^\nu u(p_1)\, p_2^\mu\,,\nonumber \\
&T_9^{\mu \nu}  = \bar{u}(p_2)\, \gamma^\mu \slsh{q}_1 \gamma^\nu u(p_1)\,, \qquad 
T_{10}^{\mu \nu}  = \bar{u}(p_2)\, \gamma^\nu \slsh{q}_1 \gamma^\mu u(p_1)\,. \label{tensors}
\end{align}
The lowest order cross section for the process,
\beq
q(p_1)+\bar{q}(p_2) \to \gamma^*(q_1) +\gamma^*(q_2)\, ,
\eeq
including also the crossed diagram is given by,
\beqn
M^{\mu\nu}_0&=& - i \Big[\frac{1}{t}\bar{v}(p_2)\gamma^\nu   (\slsh{p}_1-\slsh{q}_1) \gamma^\mu u(p_1)
                   -\frac{1}{u}\bar{v}(p_2) \gamma^\mu (\slsh{p}_2-\slsh{q}_1) \gamma^\nu  u(p_1)\Big] \\
&=& - i  \Big[ \frac{1}{t} \Big(2 \, T_7^{\mu \nu}-T_{10}^{\mu \nu}\Big)
                 -\frac{1}{u} \Big(2 \, T_8^{\mu \nu}-T_9^{\mu \nu}\Big)\Big] \,,
\eeqn
with $t=(p_1-q_1)^2,u=(p_2-q_1)^2$.

The amplitude at NLO and NNLO can similarly be expanded in terms of these tensors,
\begin{align}
M^{\mu\nu}(p_1,p_2,q_1) &= \sum_{j=1}^{10}\, A_{j}(s,t,q_1^2,q_2^2)\, T_j^{\mu \nu} \,. \label{tensorstr}
\end{align}
The projectors on to the basis Eq.~(\ref{tensors})
can similarly be expanded in the same tensorial basis,
\begin{align}
P_j^{\mu \nu} = \sum_{i=1}^{10} B_{ji}\, ( T_i^{\mu \nu} )^\dagger\,, \qquad j=1,10\,. \label{proj}
\end{align}
The coefficients $B_{ji}$ are functions of the Mandelstam variables $s,t,q_1^2,q_2^2$ and
of the dimension $d$.
They can be determined by inverting the equation,
\begin{equation}
\sum_{pol}\,P_j^{\mu_1 \mu_2}\,\left[  \epsilon_{1\mu_1}\,\epsilon_{2\,\mu_2}\,  
\epsilon_{1\nu_1}^*\,\epsilon_{2\,\nu_2}^*\, \right] M^{\nu_1 \nu_2} = A_j\,.
\end{equation}
Following ref~\cite{Gehrmann:2015ora} we also define,
\begin{align}
\tau_i = \sum_{pol} \, \left(T_{i}^{\mu_1 \mu_2}\right)^\dagger \,\left[  \epsilon_{1\mu_1}\,\epsilon_{2\,\mu_2}\,  
\epsilon_{1\nu_1}^*\,\epsilon_{2\,\nu_2}^*\, \right] M^{\nu_1 \nu_2}\,, \label{tauj}
\end{align}
which are related to the coefficients $A_j$ according to
\begin{equation}
A_j = \sum_{i=1}^{10} B_{ji}\, \tau_i\,, \label{ajintauj}
\end{equation}
with the same coefficients $B_{ji}$ as in~Eq.~(\ref{proj}).
 \subsection{Projection for the 2-loop finite remainder}
To provide a numerical value for the 2-loop finite remainder
it is useful to first generalize the procedure described above
by defining tree-level tensors for the spinor strings that we have
previously introduced,
\begin{equation}
\Gamma_i \left[ M^{(0)} \right] = \Gamma_i \left[ M^{(0),\mu\nu} \right]
\epsilon_{1\mu}^* \epsilon_{2\nu}^* \,.
\end{equation}
These admit a decomposition as above and we define,
\begin{align}
\tau_i^{(k)} = \sum_{pol} \, \left(T_{i}^{\mu_1 \mu_2}\right)^\dagger \,\left[  \epsilon_{1\mu_1}\,\epsilon_{2\,\mu_2}\,  
\epsilon_{1\nu_1}^*\,\epsilon_{2\,\nu_2}^*\, \right] \Gamma_k \left[ M^{(0),\nu_1\nu_2} \right] \,, \label{tauj2}
\end{align}
and the corresponding coefficients $A_j^{(k)}$,
\begin{equation}
A_j^{(k)} = \sum_{i=1}^{10} B_{ji}\, \tau_i^{(k)}\,.
\end{equation}
Since $\Gamma_1 \left[ M^{(0)} \right] = M^{(0)}$, the coefficients $A_j^{(1)}$
are simply the tree-level ones discussed above, except that
here we focus on a single ordering of the vector bosons, c.f.~Eq.(\ref{Tree_amp}).

The results for the non-zero coefficients are, 
\begin{eqnarray}
A^{(1)}_7 &=& -2i/t , \; 
A^{(1)}_{10} = i/t , \; \nonumber \\
A^{(2)}_7 &=& -8i/t , \; 
A^{(2)}_{10} = 4i/t , \; \nonumber \\
A^{(3)}_2 &=& -8i/(st) , \; 
A^{(3)}_3 = 8i/(st) , \; 
A^{(3)}_5 = -4i(q_1^2-u)/(st) , \; 
A^{(3)}_6 = 4i(q_1^2-t)/(st) , \; \nonumber \\
A^{(3)}_7 &=& -4i(q_2^2-t)/(st) , \; 
A^{(3)}_8 = -4i(q_1^2-t)/(st) , \; 
A^{(3)}_9 = 2i/t , \; \\
A^{(4)}_7 &=& -32i/t , \; 
A^{(4)}_{10} = 16i/t , \; \nonumber \\
A^{(5)}_2 &=& -32i/(st) , \; 
A^{(5)}_3 = 32i/(st) , \; 
A^{(5)}_5 = -16i(q_1^2-u)/(st) , \; 
A^{(5)}_6 = 16i(q_1^2-t)/(st) , \; \nonumber \\
A^{(5)}_7 &=& -16i(q_2^2-t)/(st) , \; 
A^{(5)}_8 = -16i(q_1^2-t)/(st) , \; 
A^{(5)}_9 = 8i/t \,. \nonumber
\end{eqnarray}

Projected contributions for the 1-loop finite contributions $\aone$, $\atwothree$ and the 2-loop finite
remainders are defined similarly.  Results for two of the projections, at a representative kinematic
point, are shown in Table~\ref{tab:projections}.  The 1-loop finite contributions have been
cross-checked against a numerical implementation of the results presented for them in
Ref.~\cite{Gehrmann:2015ora}.
Fortran code that can be used to compute the 1- and 2-loop finite contributions defined here is
provided in the ancillary files submitted with this manuscript.
\begin{table}
\centering
\renewcommand{\arraystretch}{1.2}
\begin{tabular}{|l|c|c|}
\hline
$X$ & $-i A_1^X$ & $-i A_7^X$ \\
\hline
$\aone$                       & $0.0886285157  -0.0574253760 i  $ & $ -5.2218834115  +0.5627712350 i$ \\
$\atwothree$                  & $-0.3545140628  +0.2297015042 i $ & $ -7.5653789248  -5.6126378959 i$ \\
$M^{(2)}_{{\rm fin},\beta_0}$ & $0.0637795344   -0.0413248910 i $ & $ -10.9304128736  -30.9930641588 i$ \\
$M^{(2)}_{{\rm fin},N}$       & $0.1181713543   -0.0765671681 i $ & $ 31.8048950093   -7.6272187628 i$ \\
$M^{(2)}_{{\rm fin},C_F}$     & $-0.6203996098  +0.4019776323 i $ & $ 13.7739316789  +11.4092613743 i$ \\
\hline
\end{tabular}
\renewcommand{\arraystretch}{1.0}
\caption{Projected results for various 1- and 2-loop contributions,
defined in Eqs.~\eqref{eq:Gam1}--\eqref{eq:M2fin}, at the kinematic
point $q_1^2=1$, $q_2^2=2$, $t=-3$, $u=-4$ with $\mUV^2=0.5$ and $\mu^2=1$.
\label{tab:projections}}
\end{table}
 \section{Conclusions}
\label{sec:conc}

In this paper we have presented an analysis of the process
$q\bar{q}\to \gamma^*\gamma^*$ in QCD
perturbation theory at one- and two-loop order using the local subtraction
method of Anastasiou and Sterman~\cite{Anastasiou:2022eym}.
This process provides all the necessary building blocks for producing
amplitudes for vector boson pair production. 
The method introduces local counterterms to render the integrand finite
in all infrared and ultraviolet limits, for which we have
provided explicit results in accompanying files.
A complete calculation using this method could be assembled by performing 
the numerical integration over the subtracted amplitude and 
combining with an analytic integration of the local terms.
We have taken the first steps in this direction by completing
this analytic integration, providing explicit
results and demonstrating that the divergent parts reproduce
Catani's formula~\cite{Catani:1998bh}. 
By applying a projection method onto tensor structures according
to Ref.~\cite{Gehrmann:2015ora} we have provided numerical results
for the integral of the local counterterm at specific phase-space
points.  Combining these results with a future numerical
integration over the subtracted amplitude would provide the complete two-loop
result for this process.
Similar numerical integrations have been performed for related processes
in Refs.~\cite{Kermanschah:2021wbk,Kermanschah:2024utt,Kermanschah:2025wlo,Kermanschah:2026dzb,Kermanschah:2026ptv}
and we expect that those techniques could be readily applied here.
The principal results of this work, the locally-finite integrand and the
finite remainder of the integrated counterterms, are provided as ancillary
files.
 \acknowledgments
We would like to thank Babis Anastasiou and George Sterman for useful discussions.
RKE acknowledges receipt of a Leverhulme Emeritus Fellowship from the
Leverhulme Trust and hospitality from the Fermilab Theoretical Physics Division during the drafting of this paper.
This manuscript has been authored by
FermiForward Discovery Group, LLC under Contract No. 89243024CSC000002 with the
U.S. Department of Energy, Office of Science, Office of High Energy Physics.
\appendix\appendix
\section{Master integral results expanded in $\ep$}
\label{Integralvalues}
For the one- and two-loop tadpole integrals we have,
\beqn
\frac{{\rm TadP}_1}{\mUV^2} &=&  i \SG \left(\frac{\mu^2}{\mUV^2}\right)^{\ep}
\big[\frac{1}{\ep}+1+\ep (1+\zeta_2)+\ep^2 (1+\zeta_2)+\Order(\ep^3)\big]\, ,
\label{eq:tadpole-1Lexpanded} \\
\frac{1}{\mUV^2} \TadP_2 &=&\SGsq \left(\frac{\mu^2}{\mUV^2}\right)^{2\ep}
\Big[-\frac{3}{2\ep^2}-\frac{9}{2\ep}-\frac{21}{2}-7\zeta_2+\psi^\prime\left(\frac{1}{3}\right)
  +\Order(\ep)\Big]\, ,
\label{eq:tadp2-expanded}
\eeqn
where $\psi^\prime(\frac{1}{3})=10.0956$.
Alternative forms for this integral exploit the relationships,
\beq
\psi^\prime(\frac{1}{3})=4 \zeta_2 +3 \sqrt{3}{\rm Cl}_2\left(\frac{2\pi}{3}\right),\;\;\;\;
2 {\rm Cl}_{2}\left(\frac{\pi}{3}\right)=3{\rm Cl}_{2}\left(\frac{2\pi}{3}\right)=2.02988\, ,
\eeq
where the Clausen function is
$\text{Cl}_{2}(\varphi )=-\int _{0}^{\varphi } \, dx \, \ln \left(\left|2\sin {\frac {x}{2}}\right|\right)$.

The integrals with no internal masses are given by, ($s = (p_1 + p_2)^2$),
\beqn
A_2 &=& i\SG \left(\frac{\mu^2}{-s-i \varepsilon}\right)^{\ep}\Big(\frac{1}{\ep}+2+4\ep +(8-2 \zeta_3)\ep^2 \nn\\
&+&\left(16-\frac{6}{5}\zeta_2^2-4\zeta_3\right)\ep^3+\Order(\ep^4)\Big)\, ,
\label{A2-expanded}\\
A^2_2 &=& \SGsq \left(\frac{\mu^2}{-s-i \varepsilon}\right)^{2\ep}\Big(-\frac{1}{\ep^2}-\frac{4}{\ep}-12+(4 \zeta_3-32)\ep^2+\Order(\ep^3)\Big) \, , \\
\label{A2sq-expanded}\\
\frac{1}{s} A_3 &=&  \SGsq \left(\frac{\mu^2}{-s-i \varepsilon}\right)^{2\ep}\Big(\frac{1}{4 \ep}+\frac{13}{8}-\frac{115}{16}\ep+
\left(\frac{5}{2}\zeta_3-\frac{865}{32}\right)\ep^2 \nn \\
&+&\left(\frac{288\zeta_2^2+3120\zeta_3-17913}{192}\right)\ep^3+\Order(\ep^4)\Big)\, ,
\label{A3-expanded}\\
A_4 &=& \SGsq \left(\frac{\mu^2}{-s-i \varepsilon}\right)^{2\ep} \Big(-\frac{1}{2 \ep^2}-\frac{5}{2 \ep}-\zeta_2-\frac{19}{2} \nn \\
&+&\left(4 \zeta_3-5 \zeta_2-\frac{65}{2}\right)\ep
+\left(20 \zeta_3-19 \zeta_2-\frac{211}{2}+\frac{6}{5} \zeta_2^2\right)\ep^2
+\Order(\ep^3)\Big)\, ,
\label{A4-expanded}\\
s^2 A_6 &=& \SGsq \left(\frac{\mu^2}{-s-i \varepsilon}\right)^{2\ep}
 \Big(-\frac{1}{\ep^4}+\frac{5 \zeta_2}{\ep^2}+\frac{27 \zeta_3}{\ep}+23 \zeta_2^2+\Order(\ep)\Big)\, .
\label{A6-expanded}
\eeqn
An exact expression for $A_6$ to all orders in $\ep$ is given in ref.~\cite{Gehrmann:2005pd},
but we have only quoted the expansion to the requisite order here.

 \section{Integrated Form-factor contributions}
In this appendix we detail the diagram by diagram results for the integrated form-factor counterterms.
The nomenclature for the diagrams follows the notation of Fig.~\ref{fig:formfac}, with the substitution 
${\cal F} \to F$, to indicate that the integral has been done. Some of these results have also been
presented in ref.~\cite{Haindl:2022hcb} in the context of the calculation of $e^+ e^- \to \gamma^*\gamma^*$
and where possible we have compared our results with those, see
table~\ref{doubleUVtable}. 

\begin{table}
\begin{center}
\begin{tabular}{|l|l|}
\hline
This paper & Ref.\cite{Haindl:2022hcb} \\
\hline
$F_1^{(2)}$, Eq.~(\ref{Fx1x2}) & I.8 \\
$F_3^{(2)}$, Eq.~(\ref{Fx3x2}) & I.7 \\
$F_5^{(2)}$, Eq.~(\ref{Fx5x2}) & I.5 \\
$F_8^{(2)}$, Eq.~(\ref{Fx8x2}) & I.6 \\
\hline
$\mathcal{R}_{\mathrm{UV}}^{\mathrm{double}}F^{(2)}_1$, Eq.~(\ref{doubleUVintFx1x2}) & I.57 \\
$\mathcal{R}_{\mathrm{UV}}^{\mathrm{double}}F^{(2)}_3$, Eq.~(\ref{doubleUVintFx3x2}) & I.56 \\
$\mathcal{R}_{\mathrm{UV}}^{\mathrm{double}}F^{(2)}_5$, Eq.~(\ref{doubleUVintFx5x2}) & I.34 \\
$\mathcal{R}_{\mathrm{UV}}^{\mathrm{double}}F^{(2)}_8$, Eq.~(\ref{doubleUVintFx8x2}) & I.35 \\
\hline
\end{tabular}
\caption{For diagrams which have a corresponding Abelian diagram we
present the equations of ref.~\cite{Haindl:2022hcb} with which our results
can be compared.}
\label{doubleUVtable}
\end{center}
\end{table}

\subsection{Results for integrated $F^{(2)}$ diagrams}
\label{sec:f2}

For the simplest diagrams we have,
\beqn
{F}_1^{(2)}[\boldT] &=& C_F^2 \Bigg\{
\left(\frac{4}{\ep^2}-\frac{10}{\ep}+6\right)\Gamma_1 [ \boldT ]\nn \\
&+&\left(-\frac{1}{2\ep}+\frac{1}{2}\right)\Gamma_2 [ \boldT ]
+\left(2-2\ep\right)\Gamma_3 [ \boldT ]+\Order(\ep^2) \Bigg\}
\,\sunsetons
\label{Fx1x2}\, , \\ 
{F}_3^{(2)}[\boldT] &=& -\frac{C_F}{2 N}
\Bigg\{\Bigg[\left(-\frac{4}{\ep^3}+\frac{3}{\ep}-15-16\ep+\Order(\ep^2)\right)\sunsetons \nn \\
&-&\left(\frac{2}{\ep^2}+\frac{1}{\ep}+1+2\ep+\Order(\ep^3)\right)\triangle\Bigg]\Gamma_1 [ \boldT ]
\nn\\
&+&\Bigg[\left(\frac{1}{\ep^2}+\frac{3}{2}+4\ep+\Order(\ep^2)\right)\sunsetons
+\left(\frac{1}{2\ep}+\frac{1}{2}+\frac{5}{4}\ep+\frac{15}{8}\ep^2+\Order(\ep^3) \right)\triangle\Bigg]\,\Gamma_2 [ \boldT ]
\nn\\
&-&\Bigg[\left(\frac{4}{\ep}+6\ep+\Order(\ep^2)\right)\sunsetons
+\left(2+2\ep+5\ep^2+\Order(\ep^3)\right)\triangle\Bigg]\,\Gamma_3 [ \boldT ]\Bigg\}\, ,
\label{Fx3x2}
\eeqn
which, after taking the Abelian limit and adjusting the overall
normalization are in complete agreement with Eqs.~(I.8) and~(I.7)
respectively of Ref.~\cite{Haindl:2022hcb}.
We also find agreement with Eq.~(I.5) of Ref.~\cite{Haindl:2022hcb} for the ladder diagram,
\beqn
{F}_5^{(2)}[\boldT]&=&C_F^2 \Bigg\{\Bigg[
\left(-\frac{16}{\ep^3}+\frac{56}{\ep^2}-\frac{16}{\ep}+16 + 32\ep + \Order(\ep^2)\right)\sunsetons
+\left(-\frac{4}{\ep^2} + \Order(\ep^3)\right) \balls\nn\\
&+&\left(-\frac{2}{\ep^2}+\frac{10}{\ep}+4+\Order(\ep^3)\right)\triangle\,\Bigg]\Gamma_1 [ \boldT ]\nn\\
&+&\Bigg[\left(\frac{1}{\ep}+1+\ep+\frac{3}{4}\ep^2+\Order(\ep^3)\right) \balls 
+\left(\frac{2}{\ep^2}-\frac{7}{\ep}-4-8\ep+\Order(\ep^2)\right)\sunsetons \nn\\
&-&\left(2+\frac{3}{2}\ep+\ep^2+\Order(\ep^3)\right)\triangle\,\Bigg]\Gamma_2 [ \boldT ] \nn\\
&+&\Bigg[\left(-\frac{4}{\ep}+14+12\ep+\Order(\ep^2)\right)\sunsetons
+\left(4\ep + 4\ep^2 + \Order(\ep^3)\right) \triangle \nn \\
&-&\left(2+2\ep+2\ep^2+\Order(\ep^3)\right)\balls\Bigg]\,\Gamma_3 [ \boldT ]
\nn\\
&+&\Bigg[\left(\frac{1}{8}+\frac{1}{4}\ep+\Order(\ep^2)\right)\sunsetons
+\left(\frac{1}{16}+\frac{3}{32}\ep+\frac{5}{64}\ep^2+\Order(\ep^3)\right) \triangle \nn\\
&-&\left(\frac{1}{16}+\frac{1}{8}\ep+\frac{3}{16}\ep^2+\Order(\ep^3)\right)\balls \Bigg]\Gamma_4 [ \boldT ]\nn\\
&+&\Bigg[ \left(\frac{1}{4}\ep+\frac{1}{2}\ep^2+\Order(\ep^3)\right)\balls
+\left(-\frac{\ep}{2}+\Order(\ep^2)\right) \sunsetons \nn\\
&-&\left(\frac{1}{4}\ep+\frac{3}{8}\ep^2+\Order(\ep^3)\right)\triangle \Bigg]\Gamma_5 [ \boldT ]\Bigg\}\, .
\label{Fx5x2}
\eeqn
On the other hand, for the crossed diagram we find that the
triangle term ($A_4$) proportional to $\Gamma_1 [ \boldT ]$ in (I.6) of Ref.~\cite{Haindl:2022hcb}
has the wrong sign,
\beqn
{F}_8^{(2)}[\boldT] &=&
-\frac{C_F}{2 N} \Bigg\{ \Bigg[\left(-\frac{12}{\ep^3}+\frac{28}{3\ep^2}-\frac{215}{9\ep}-\frac{3902}{27}-\frac{46820}{81}\ep+\Order(\ep^2)\right)\sunsetons\nn\\
&-&\left(\frac{4}{\ep^2}+\frac{17}{3\ep}+\frac{134}{9}+\frac{2138}{27}\ep+\frac{26885}{81}\ep^2+\Order(\ep^3)\right)\triangle\nn\\
&+&\left(-2-\frac{25}{3}\ep-\frac{301}{9}\ep^2-\frac{3607}{27}\ep^3-\frac{43264}{81}\ep^4+\Order(\ep^5)\right)\ssqcladder\Bigg]\,\Gamma_1 [ \boldT ]\nn\\
&+&\Bigg[\left(\frac{22}{3\ep^2}-\frac{65}{9\ep}+\frac{235}{27}+\frac{17287}{324}\ep+\Order(\ep^2)\right)\sunsetons\nn\\
&+&\left(\frac{7}{3\ep}+\frac{16}{9}+\frac{190}{27}\ep+\frac{21389}{648}\ep^2+\Order(\ep^3)\right)\triangle\nn\\
&+&\left(\frac{2}{3}\ep+\frac{61}{18}\ep^2+\frac{1541}{108}\ep^3+\frac{18719}{324}\ep^4+\Order(\ep^5)\right)\ssqcladder\Bigg]\,\Gamma_2 [ \boldT ]\nn\\
&-&\Bigg[\left(\frac{56}{3\ep}-\frac{202}{9}+\frac{533}{27}\ep+\Order(\ep^2)\right)\sunsetons
 + \left(\frac{20}{3}+\frac{23}{9}\ep+\frac{389}{27}\ep^2+\Order(\ep^3)\right)\triangle\nn\\
&+&\left(\frac{4}{3}\ep^2+\frac{61}{9}\ep^3+\frac{775}{27}\ep^4+\Order(\ep^5)\right)\ssqcladder\Bigg]\,\Gamma_3 [ \boldT ]\nn\\
&-&\Bigg[\left(\frac{5}{48\ep}+\frac{5}{36}+\frac{19}{54}\ep+\frac{1823}{1296}\ep^2+\Order(\ep^3)\right)\triangle\nn\\
&+&\left(\frac{7}{24\ep^2}-\frac{7}{144\ep}+\frac{5}{27}+\frac{1105}{648}\ep+\Order(\ep^2)\right)\sunsetons \nn\\
&+&\left(\frac{1}{48}\ep+\frac{19}{144}\ep^2+\frac{265}{432}\ep^3+\frac{3355}{1296}\ep^4+\Order(\ep^5)\right)\ssqcladder\Bigg]\,\Gamma_4 [ \boldT ]\nn\\
&+&\Bigg[\left(\frac{7}{6\ep}-\frac{7}{36}+\frac{20}{27}\ep+\Order(\ep^2)\right)\sunsetons
+\left(\frac{5}{12}+\frac{5}{9}\ep+\frac{38}{27}\ep^2+\Order(\ep^3)\right)\triangle \nn\\
&+&\left(\frac{1}{12}\ep^2+\frac{19}{36}\ep^3+\frac{265}{108}\ep^4+\Order(\ep^5)\right)\ssqcladder\Bigg]\,\Gamma_5 [ \boldT ] \Bigg\}\, .
\label{Fx8x2}
\eeqn

 \subsection{Double UV pieces of $F^{(2)}$}
\label{sec:doubleuvf2}

Here we present the integrated results for the double UV pieces, diagram-by-diagram,
where the naming convention for the diagrams follows from Figure~\ref{fig:formfac}.
Where a comparison can be made,
the majority of these results agree with ref.~\cite{Haindl:2022hcb} apart from overall sign,
\begin{align}
\label{doubleUVintFx1x2}
&\mathcal{R}_{\mathrm{UV}}^{\mathrm{double}}F^{(2)}_1[\boldT] \;=\; -C_F^2\left[
   \frac{(\epsilon-1)^3(3\epsilon-4)}{12(\epsilon-2)}\,\frac{\Tad{1}^2}{\mUV^4}
   +\frac{(\epsilon-1)^2(2\epsilon-1)}{18(\epsilon-2)}\,\frac{\Tad{2}}{\mUV^2}
   \right]\Gamma_2[\boldT] \, , \\[2ex]
\label{doubleUVintFx3x2}
&\mathcal{R}_{\mathrm{UV}}^{\mathrm{double}}F^{(2)}_3[\boldT] \;=\; \frac{C_F}{2N}\Bigg\{
   (\epsilon-3)(\epsilon-1) \left[\frac{4(\epsilon-1)^2}{9}\,\frac{\Tad{1}^2}{\mUV^4}
   -\frac{2(\epsilon-4)(2\epsilon-1)}{27}\,\frac{\Tad{2}}{\mUV^2}
   \right]\Gamma_1[\boldT] \notag\\
 &\quad -\left[
   \frac{(\epsilon-1)(2\epsilon-1)(21-11\epsilon+2\epsilon^2)}{54(\epsilon-2)}\,\frac{\Tad{2}}{\mUV^2}
   +\frac{(\epsilon-1)^3\,(12+\epsilon)}{36(\epsilon-2)}\,\frac{\Tad{1}^2}{\mUV^4}
   \right]\Gamma_2[\boldT] \Bigg\}\, , \\[2ex]
\label{doubleUVintFx5x2}
&\mathcal{R}_{\mathrm{UV}}^{\mathrm{double}}F^{(2)}_5[\boldT] \;=\; -C_F^2\Bigg\{
   \left[\frac{(\epsilon-4)(\epsilon-3)(2\epsilon-1)}{54}\,\frac{\Tad{2}}{\mUV^2}
   -\frac{(\epsilon-3)(\epsilon-1)^2}{9}\,\frac{\Tad{1}^2}{\mUV^4}
   \right]\Gamma_2[\boldT] \notag\\
 &\quad +\left[
   \frac{(\epsilon-1)^2(3\epsilon-4)}{48(\epsilon-2)}\,\frac{\Tad{1}^2}{\mUV^4}
   +\frac{(2\epsilon-1)(\epsilon-1)}{72(\epsilon-2)}\,\frac{\Tad{2}}{\mUV^2}
   \right]\Gamma_4[\boldT] \Bigg\} \, ,\\[2ex]
\label{doubleUVintFx6x2}
&\mathcal{R}_{\mathrm{UV}}^{\mathrm{double}}F^{(2)}_6[\boldT] \;=\; -C_F N \Bigg\{ \left[
   \frac{-2\epsilon(1-\epsilon)^3}{9}\,\frac{\Tad{1}^2}{\mUV^4}
   -\frac{\epsilon(\epsilon-1)(2\epsilon-1)(\epsilon-4)}{27}\,\frac{\Tad{2}}{\mUV^2}
   \right]\Gamma_1[\boldT] \notag\\
   &\quad + \left[
   \frac{(2\epsilon-1)(3+\epsilon-\epsilon^2)}{108(\epsilon-2)}\,\frac{\Tad{2}}{\mUV^2}
   -\frac{(\epsilon-1)^2\,(24-31\epsilon+9\epsilon^2)}{72(\epsilon-2)}\,\frac{\Tad{1}^2}{\mUV^4}
   \right]\Gamma_2[\boldT] \Bigg\} \, ,\\[2ex]
\label{doubleUVintFx8x2}
&\mathcal{R}_{\mathrm{UV}}^{\mathrm{double}}F^{(2)}_8[\boldT] \;=\; \frac{C_F}{2N}\Bigg\{
   (\epsilon-3) (\epsilon-1) \left[\frac{4(\epsilon-4)(1-2\epsilon)}{27}\,\frac{\Tad{2}}{\mUV^2}
   +\frac{8(\epsilon-1)^2}{9}\,\frac{\Tad{1}^2}{\mUV^4}
   \right]\Gamma_1[\boldT] \notag\\
 &\quad +\left[
   \frac{(\epsilon-4)(1-2\epsilon)(\epsilon^2-12\epsilon+15)}{27(\epsilon-2)}\,\frac{\Tad{2}}{\mUV^2}
   +\frac{2(\epsilon^2-12\epsilon+15)(\epsilon-1)^2}{9(\epsilon-2)}\,\frac{\Tad{1}^2}{\mUV^4}
   \right]\Gamma_2[\boldT] \notag\\
 &\quad -\left[
   \frac{(\epsilon-1)^2}{6(\epsilon-2)}\,\frac{\Tad{1}^2}{\mUV^4}
   +\frac{(\epsilon-4)(1-2\epsilon)}{36(\epsilon-2)}\,\frac{\Tad{2}}{\mUV^2}
   \right]\Gamma_4[\boldT] \Bigg\} \, , \\[2ex]
\label{doubleUVintFx9x2}
&\mathcal{R}_{\mathrm{UV}}^{\mathrm{double}}F^{(2)}_9[\boldT] \;=\; -C_F N\frac{(\epsilon-1)(3\epsilon-5)}{36}\nn \\
 & \quad \times \left[
   \frac{3(\epsilon-1) (3\epsilon-4)}{(\epsilon-2)(2\epsilon-3)}\,\frac{\Tad{1}^2}{\mUV^4}
   +\frac{2(2\epsilon-1)}{(\epsilon-2)(2\epsilon-3)}\,\frac{\Tad{2}}{\mUV^2}
   \right]\Gamma_2[\boldT] \, , \\[2ex]
\label{doubleUVintFx10x2}
&\mathcal{R}_{\mathrm{UV}}^{\mathrm{double}}F^{(2)}_{10}[\boldT]\;=\; -C_F \NF T_R\left[
   -\frac{(\epsilon-1)^3(3\epsilon-4)}{3(\epsilon-2)(2\epsilon-3)}\,\frac{\Tad{1}^2}{\mUV^4}
   -\frac{2(\epsilon-1)^2(2\epsilon-1)}{9(\epsilon-2)(2\epsilon-3)}\,\frac{\Tad{2}}{\mUV^2}
   \right]\Gamma_2[\boldT] \, .
\end{align}
Note that for the ladder diagram the term in Eq.~\eqref{doubleUVintFx5x2}
proportional to $\TadP_1^2 \, \Gamma_4[\boldT]$ differs from
Eq.~(I.34) of ref.~\cite{Haindl:2022hcb}.  The crossed ladder in Eq.~\eqref{doubleUVintFx8x2}
agrees with Eq.~(I.35) of ref.~\cite{Haindl:2022hcb}. Eq.~(I.56) of
ref.~\cite{Haindl:2022hcb} agrees with Eq.~\eqref{doubleUVintFx3x2}, up to an understood
overall factor of 2 due to the addition of the two
diagrams, related by symmetry.
Eq.~\eqref{doubleUVintFx1x2} also agrees with Eq.~(I.57) of ref.~\cite{Haindl:2022hcb} (up to the same overall factor of 2).
 \subsection{Single UV pieces of $F^{(2)}$}
\label{sec:singleuvf2}

Here we present the integrated results for the single UV pieces, diagram-by-diagram,
where the naming convention for the diagrams follows from Fig.~\ref{fig:formfac}.
\begin{eqnarray}
\mathcal{R}_{\mathrm{UV}}^{\mathrm{single}} F^{(2)}_{1}[\boldT]&=&
\Gamma_1\left[\boldT\right]  C_F^2 A_2\,\frac{\TadP_1}{\mUV^2}
\left(-4 + \frac{2}{\ep} + 2\ep \right) \nonumber\\
&+& \Gamma_2\left[\boldT\right]  C_F^2 A_2\,\frac{\TadP_1}{\mUV^2}
\left(-\frac{1}{4} + \frac{1}{4}\ep\right) \nonumber\\
&+& \Gamma_3\left[\boldT\right]  C_F^2 A_2\,\frac{\TadP_1}{\mUV^2}
\left(\frac{1}{2}\ep - \frac{1}{2}\ep^2\right) \, ,
\end{eqnarray}

\begin{eqnarray}
\mathcal{R}_{\mathrm{UV}}^{\mathrm{single}} F^{(2)}_{3}[\boldT]&=&
\Gamma_1\left[\boldT\right]  \frac{C_F}{N} A_2\,\frac{\TadP_1}{\mUV^2}
\left(-2 + \frac{1}{\ep} + \ep \right) \nonumber\\
&+& \Gamma_2\left[\boldT\right]  \frac{C_F}{N} A_2\,\frac{\TadP_1}{\mUV^2}
\left(-\frac{1}{8} + \frac{1}{8}\ep \right) \nonumber\\
&+& \Gamma_3\left[\boldT\right]  \frac{C_F}{N} A_2\,\frac{\TadP_1}{\mUV^2}
\left(\frac{1}{4}\ep - \frac{1}{4}\ep^2 \right)\, ,
\end{eqnarray}

\begin{eqnarray}
\mathcal{R}_{\mathrm{UV}}^{\mathrm{single}} F^{(2)}_{5}[\boldT]&=&
\Gamma_2\left[\boldT\right]  C_F^2 A_2\,\frac{\TadP_1}{\mUV^2}
\left(
\frac{1}{2} - \frac{1}{2\ep}
\right) \nonumber\\
&+& \Gamma_4\left[\boldT\right]  C_F^2 A_2\,\frac{\TadP_1}{\mUV^2}
\left(
\frac{1}{16}
\right) \nonumber\\
&+& \Gamma_5\left[\boldT\right]  C_F^2 A_2\,\frac{\TadP_1}{\mUV^2}
\left(
-\frac{1}{8}\ep
\right) \, ,
\end{eqnarray}

\begin{eqnarray}
\mathcal{R}_{\mathrm{UV}}^{\mathrm{single}} F^{(2)}_{6}[\boldT]&=&
\Gamma_1\left[\boldT\right]  C_F N A_2\,\frac{\TadP_1}{\mUV^2}
\left(
4 - \frac{3}{\ep} - \ep
\right) \nonumber\\
&+& \Gamma_2\left[\boldT\right]  C_F N A_2\,\frac{\TadP_1}{\mUV^2}
\left(
\frac{3}{8} - \frac{1}{8}\ep
\right) \nonumber\\
&+& \Gamma_3\left[\boldT\right]  C_F N A_2\,\frac{\TadP_1}{\mUV^2}
\left(
-\frac{3}{4}\ep + \frac{1}{4}\ep^2
\right)\, ,
\end{eqnarray}

\begin{eqnarray}
\mathcal{R}_{\mathrm{UV}}^{\mathrm{single}} F^{(2)}_{8}[\boldT] = 0 \, ,
\end{eqnarray}

\begin{eqnarray}
\mathcal{R}_{\mathrm{UV}}^{\mathrm{single}} F^{(2)}_{9}[\boldT]&=&
\Gamma_1\left[\boldT\right]  C_F N A_2\,\frac{\TadP_1}{\mUV^2}
\left(
3 - \frac{10}{3\ep} - \frac{1}{2\ep - 3}
\right) \nonumber\\
&+& \Gamma_2\left[\boldT\right]  C_F N A_2\,\frac{\TadP_1}{\mUV^2}
\left(
\frac{3}{8} - \frac{1}{8(2\ep - 3)}
\right) \nonumber\\
&+& \Gamma_3\left[\boldT\right]  C_F N A_2\,\frac{\TadP_1}{\mUV^2}
\left(
\frac{1}{8} + \frac{3}{8(2\ep - 3)} - \frac{3}{4}\ep
\right)\, ,
\end{eqnarray}
\begin{eqnarray}
\mathcal{R}_{\mathrm{UV}}^{\mathrm{single}} F^{(2)}_{10}[\boldT]&=&
\Gamma_1\left[\boldT\right]  C_F T_R \NF A_2\,\frac{\TadP_1}{\mUV^2}
\left(
-4 + \frac{8}{3\ep} - \frac{4}{3(2\ep - 3)}
\right) \nonumber\\
&+& \Gamma_2\left[\boldT\right]  C_F T_R \NF A_2\,\frac{\TadP_1}{\mUV^2}
\left(
-\frac{1}{2} - \frac{1}{2(2\ep - 3)}
\right) \nonumber\\
&+& \Gamma_3\left[\boldT\right]  C_F T_R \NF A_2\,\frac{\TadP_1}{\mUV^2}
\left(
\frac{1}{2} + \frac{3}{2(2\ep - 3)} + \ep
\right)\, .
\end{eqnarray}

\section{Catani formula for singular behaviour}
\label{sec:catani}
Catani~\cite{Catani:1998bh}
has given concise formulae for the singular structure of
dimensionally regularized, ($d=4-2\ep$), $\overline{\text{MS}}$ renormalized amplitudes through two-loop order.
Recalling our normalization for the perturbative expansion given in Eq.~\eqref{eq:pertexp},
the ${\overline {\rm MS}}$ renormalized amplitude has the expansion,
\beqn
M(\as(\mu^2),\mu^2,\{p\})&=& M^{(0)}(\mu^2,\{p\})
 + \frac{\as(\mu^2)}{4 \pi} M^{(1)}(\mu^2,\{p\}) \nn \\
 &+&  \left(\frac{\as(\mu^2)}{4 \pi}\right)^2 M^{(2)}(\mu^2,\{p\})+\Order\left(\as^3(\mu^2)\right)\,.
\eeqn

\subsection{One loop}
With this normalization, at one loop the subamplitude can be written as,
\label{sing1loop}
\beq
\label{ff1loop}
| M^{(1)}(\mu^2;\{p\}) \ra_{\RS} = 2 {\bom I}^{(1)}(\ep,\mu^2;\{p\}) 
\; | M^{(0)}(\mu^2;\{p\}) \ra_{\RS}
+ | M^{(1)\, {\rm fin}}(\mu^2;\{p\}) \ra_{\RS} \;\;.
\eeq
The contribution $M^{(1)\, {\rm fin}}$ on the right-hand side 
is finite for $\ep \to 0$ and, hence, in Eq.~(\ref{ff1loop})
all one-loop singularities are proportional to tree-level amplitude $M^{(0)}$.
For general multi-parton processes the insertion operators
and matrix elements are matrices in colour space,
but for the quark-antiquark process considered here they simplify considerably.
In this case the one-loop insertion operator becomes,
\beq
\label{iop2}
{\bom I}^{(1)}_{q\bar{q}}(\ep,\mu^2;p_1,p_2) = -{\cal V}_q^{{\rm sing}}(\ep)
\; \frac{e^{-\ep \psi(1)}}{\Gamma(1-\ep)}
\; \left( \frac{\mu^2 \phasot}{2 p_1\cdot p_2} \right)^{\ep} \,,
\eeq
where $\phase$ is the unitarity phase ($\lambda_{ij}=+1$ if $i$ and $j$
are both incoming or outgoing partons and $\lambda_{ij}=0$ otherwise) and,
\beq
\label{calvexp}
{\cal V}_q^{{\rm sing}}(\ep) = {\bom T}_{q}^2 \frac{1}{\ep^2}
+ \gamma_q \;\frac{1}{\ep} \;,\;\; {\bom T}_q^2 = C_F  \;\;,\gamma_q = \gamma_{\bar q} = \frac{3}{2} \,C_F \;\;,
\eeq
Hence for two incoming partons we have,
\beq
{\bom I}^{(1)}_{q\bar{q}}(\ep,\mu^2;p_1,p_2) = - C_F
 \left(\frac{1}{\ep^2} + \frac{3}{2\ep} \right)
\; \left( -\frac{\mu^2}{2 p_1\cdot p_2} \right)^{\ep}
\; \frac{e^{-\ep \psi(1)}}{\Gamma(1-\ep)} \,.
\label{eq:CataniIqq1}
\eeq

\subsection{Two loop}
At two loops we have,
\beqn
\label{ff2loop'}
| M^{(2)}(\mu^2; \{p\}) \ra_{\RS} &=& 2 {\bom I}^{(1)}(\ep, \mu^2; \{p\})
\; | M^{(1)}(\mu^2; \{p\}) \ra_{\RS} \nonumber \\ \label{ff2loop}
&+&
4 {\bom I}^{(2)}_{\RS}(\ep, \mu^2; \{p\}) \; | M^{(0)}(\mu^2; \{p\}) \ra_{\RS\
}
+ \; | M^{(2) {\rm fin}}(\mu^2; \{p\}) \ra_{\RS} \,.
\eeqn
The two-loop insertion operator ${\bom I}^{(2)}$ can be expressed in terms of
the one-loop insertion operator ${\bom I}^{(1)}$ as follows,
\beqn
{\bom I}^{(2)}_{\RS}(\ep,\mu^2;\{p\})
&=& - \frac{1}{2} {\bom I}^{(1)}(\ep,\mu^2;\{p\})
\left( {\bom I}^{(1)}(\ep,\mu^2;\{p\}) + 4 \pi \beta_0 \frac{1}{\ep} \right)
 \\
&+& \frac{e^{\ep \psi(1)} \Gamma(1-2\ep)}{\Gamma(1-\ep)}
\left(2 \pi \beta_0 \frac{1}{\ep} + K \right) {\bom I}^{(1)}(2\ep,\mu^2;\{p\})
\label{iop2loop}
+ {\bom H}^{(2)}_{\RS}(\ep,\mu^2;\{p\}) \nonumber \;\;,
\eeqn
where,
\beq
\label{kcoef}
K = \left( \frac{67}{18} - \frac{\pi^2}{6} \right) N - \frac{10}{9} T_R \NF \,.
\eeq
In the conventional dimensional regularization scheme, the remaining function
${\bom H}^{(2)}_{q{\bar q}}$ is,
\beeq
\label{H2qqbar}
{\bom H}^{(2)}_{q{\bar q}, \,\cdr}(\ep, \mu^2; p_1,p_2) &=& \frac{1}{4\ep}
\; \frac{e^{-\ep \psi(1)}}{\Gamma(1-\ep)}
\;\left( \frac{\mu^2 \phasot}{2 p_1\cdot p_2} \right)^{2\ep} \\
&&
\left[ \frac{1}{4} \;\gamma_{(1)} + 3 C_F K + 5 \zeta_2 \pi \beta_0
C_F -\frac{56}{9} \pi \beta_0 C_F - \left(\frac{16}{9} - 7 \zeta_3 \right)
C_F N \right] \;, \nonumber
\eeeq
where,
\beq
\gamma_{(1)} = (-3 +24 \zeta_2 - 48 \zeta_3) C_F^2
+ \left(-\frac{17}{3} - \frac{88}{3} \zeta_2 + 24 \zeta_3 \right) C_F N
+ \left(\frac{4}{3} + \frac{32}{3} \zeta_2 \right)C_F T_R \NF \;.
\eeq
  \bibliography{integral.bib}
\bibliographystyle{JHEP}
\end{document}